\documentclass[a4paper,11pt]{article}
\usepackage{tikz}
\usetikzlibrary{decorations.pathreplacing}
\tikzset{prop/.style={thick}, leg/.style={thick}}
\usepackage{jheppub} 
\usepackage[utf8]{inputenc}
\usepackage{physics}
\usepackage{slashed}
\usepackage{caption}
\usepackage{xcolor}
\usepackage{comment}
\usepackage{multirow}
\usepackage{graphics}
\usepackage{mathrsfs}
\usepackage{float}
\usepackage{cancel}
\usepackage{soul}
\usepackage{cases}
\usepackage{array}
\usepackage{mathtools}  
\usepackage{amsfonts}
\usepackage{hyperref}
\usepackage{amsmath}
\usepackage{amssymb}
\usepackage{dsfont} 
\usepackage{tcolorbox}
\usepackage{tikz}
\usepackage{booktabs}
\usepackage{graphicx}
\usetikzlibrary{decorations.pathmorphing,calc}

\usepackage{amsmath,amssymb,bbm}
\usetikzlibrary{arrows.meta}

\usepackage[table]{xcolor}
\usepackage{tcolorbox}
\tcbuselibrary{skins, breakable}
\usepackage{float}
\title{
Towards a Cosmological Parke–Taylor Formula -I}
 
\author{Aswini Bala, Sachin Jain}

\affiliation{Indian Institute of Science Education and Research,\\ Dr Homi Bhabha Road, Pashan, Pune, India}

\emailAdd{aswini.bala@students.iiserpune.ac.in}
\emailAdd{sachin.jain@iiserpune.ac.in}

\abstract{
We construct higher-point exchange correlators in the cosmological Grassmannian by sewing lower-point data. Beyond four points, factorization localizes on loci of codimension $(n_L-2)(n_R-2) > 1$—two at five points and at least three at six. This obstructs use of  the standard BCFW bridge at higher point. Starting with color-ordered scalars, we build the homogeneous exchange sector from products of maximal minors. We explicitly obtain five- and six-point correlators, an $n$-point caterpillar formula. We also identify a branch-dependence subtlety in six-point snowflake diagrams. Using these scalar blocks as anchors for the pole structure, we construct cut consistent five-point gluon, graviton, and spin-$s$ correlators. Using Grothendieck residues, the five-gluon Grassmannian correlator reproduces the momentum-space correlator's discontinuity in three external legs. The $\tau$ contour that gives this result is fixed by demanding that spurious poles cancel.  Interestingly, just like four point function, at five point also we can extend these gluon 5 point function to make it satisfy kinematic Jacobi and Kleiss–Kuijf relations and are related to   momentum-space all-leg discontinuity. We also show how to  recover the same correlator channel-by-channel from a two-parameter BCFW bridge. At six points, we obtain cut consistent and  a Jacobi- and flat-space-consistent MHV gluon correlator alongside a cut-consistent NMHV expression. The NMHV sector shares  the six-point branch obstruction and is not flat space limit consistent. Finally, we show spinning numerators arise as derivatives of a compact auxiliary potential whose Pfaffian form suggests an $n$-point generalization. We also use super-Grassmannian construction to  relate the five-gluon correlator to lower-spin external fields and perform  consistency checks on them as an independent check of 5 gluon correlator.}

\begin{document}

\maketitle

\section{Introduction}
Modern development in on-shell methods and geometrical picture of scattering amplitude has revealed that much of the simplicity of the quantum field theory is largely hidden by conventional perturbative Feynman approach. The Parke--Taylor formula for maximally helicity-violating gluon amplitudes~\cite{Parke:1986gb}, in which a large sum of Feynman diagrams collapses to a single ratio of spinor brackets, is the prototype of this hidden simplicity. For example BCFW recursion relations\cite{Britto:2004ap,Britto:2005fq} allow us to construct  higher-point amplitudes from lower-point on-shell data which otherwise is extremely complicated using traditional methods. This insight eventually led to more powerful on-shell techniques\cite{Elvang:2013cua} and to striking geometric formulations of scattering amplitudes, including Grassmannian constructions and positive geometries\cite{ArkaniHamed:2012nw}. These developments raise a natural question: does a comparable simplicity exist for observables in anti-de Sitter (AdS) and de Sitter (dS) spacetimes? In particular, for  boundary correlators, can there be an analogue of on-shell methods and  is there an underlying geometric structure?  Despite considerable progress in momentum-space and spinor-helicity
approaches~\cite{Maldacena:2011nz,Baumann:2020dch}, explicit expressions for boundary correlators can become
considerably involved already at four points, particularly for exchange processes involving spinning fields\cite{Raju:2012zs,Ghosh:2014kba,ArkaniHamed:2018kmz,Albayrak:2018tam,Albayrak:2019yve,Baumann:2019oyu,Baumann:2020dch,Armstrong:2022mfr,Bonifacio:2022vwa,Mei:2024sqz,Bzowski_2022,Abhishek:2025oki,Mei:2024abu,ansari2025ads4boundarywightmanfunctions,Gomez:2026yno,He:2026bwn,Pathak:2026nue,Nabavi:2026zyk,Gomez:2026wqt,He:2026aow}. This suggests that, as in flat-space scattering amplitudes, the appropriate choice of variables may be essential for uncovering a simpler organizing principle if at all it exists. The cosmological Grassmannian \cite{Arundine:2026cg,De:2026shn,Bala:2026hdm,Bala:2026bdx,Huang:2026tsh, Arundine:2026myr, Bala:2026lvw, Arundine:2026qqg, bala2026color, Bala:2026jsj,Bala:2026trw,S:2026qwn,XYZ:2026new4} offers a promising framework for exploring precisely this possibility. Recently, all-multiplicity results have been obtained in special helicity sectors directly in momentum space~\cite{He:2026sja,He:2026aow,Gomez:2026wqt}, and a diagrammatic expansion of tree-level gluon correlators at any multiplicity, whose building blocks are related to Grassmannian residues, was proposed in~\cite{Nabavi:2026zyk}.

In the cosmological Grassmannian formulation, an \(n\)-point correlator is represented on orthogonal Grassmannian \(\operatorname{OGr}(n,2n)\), with columns associated with each external
momentum. The momentum space correlator is given by  \cite{Arundine:2026cg}
\begin{equation}
  \mathcal \psi_n^{h_1h_2\cdots h_n}(\Lambda)=\int \frac{\mathrm d^{\,n\times 2n}C}
       {\operatorname{Vol}(\mathrm{GL}(n))}\, \delta^{\frac{n(n+1)}{2}} \!\left(CQ C^{T}\right) \delta^{2n}\!\left(C\cdot\Lambda\right)\, F^{h_1h_2\cdots h_n}(C),
  \label{eq:general-cosmological-grassmannian}
\end{equation}
where \(C\) is an \(n\times 2n\) matrix, \(Q\) is the split-signature
\(O(n,n)\) metric. The first
delta function restricts \(C\) to the orthogonal Grassmannian, while the second imposes the spinor form of momentum conservation. Orthogonal Grassmannians of the same type, $\operatorname{OGr}(k,2k)$, also govern the scattering amplitudes of $2k$ particles in three-dimensional $\mathcal{N}=6$ Chern--Simons-matter (ABJM) theory~\cite{Lee:2010du,Huang:2013owa,Huang:2014xza}.

The rational function \(F(C)\) contains the dynamical information of the
correlator. Its transformation under a row transformation
\(C\mapsto gC\), with \(g\in\mathrm{GL}(n)\), must compensate for the GL(n) weights of the measure and the delta functions \cite{Arundine:2026cg}, which requires
\begin{equation}
  F(gC)=(\det g)^{\,3-n}F(C).
  \label{eq:F-GL-weight}
\end{equation}
The homogeneity of \(F(C)\) under rescaling of Grassmannian (C) columns is fixed by the spins and helicities of the external operators. With $C = \{12\cdots i\cdots n \bar1 \bar2\cdots \bar i\cdots \bar n\}$, with the column rescaling $i \xrightarrow{}r_i ~i$ and $\bar i \xrightarrow{}\frac{1}{r_i} ~\bar i$, the Grassmannian correlator scales as \cite{Arundine:2026cg}, 
\begin{align}
    F^{h_1\cdots h_i\cdots h_n}(C) \xrightarrow[]{} \prod_{i=1}^{n}( r_i^{2h_i}) F^{h_1\cdots h_i\cdots h_n}(C).
\end{align}
Its pole structure must reproduce the required lower-point correlators on
factorization boundaries. These conditions determine the exchange part of the correlator, although contributions with vanishing exchange residues, such as contact terms, require additional physical input.

The purpose of this work is to construct five and higher point exchange correlators directly from lower-point Grassmannian data. For five points,\footnote{For n point function, the cut at the exchange leg, factorizes it into lower point correlators $n_L$ $\times$ $n_R$, where $n=n_L+n_R-2$. At the cut, the Grassmannian correlator lives on the co-dimension $(n_L-2)(n_R-2)$ hypersurface. For 5-point, with $n_L=3, n_R=4$, the no. of constraints is 2.} factorization happens on a codimension-2 locus on Grassmannian in contrast to co-dimension-1 locus for the case of 4 points. So, the usual BCFW bridge \cite{Bala:2026lvw}  does not readily apply. 
To circumvent this issue, we take the most direct route: we bootstrap the full  5 point correlator by gluing the lower point correlators, such that it is cut consistent for all the exchange channels as well as it produces correct flat space limit when applicable.  
A necessary first step is to identify the Grassmannian representatives of the factorization poles associated with the relevant exchange diagrams. We begin with scalar correlators, for which the absence of helicity dependence makes the factorization structure particularly transparent. This analysis identifies the channel-dependent pole location in the Grassmannian and provides the basic input for constructing higher-point spinning correlators. 
We then turn our attention to spinning correlators such as gluon, graviton or spin-s correlator for which we check cut consistency and, where applicable, the flat-space limit. For gluon five point function we also make a connection to momentum space correlators. Converting Grassmannian expressions to momentum space is in general laborious; we find that Grothendieck residues make it efficient. 

The first difficulty appears at six points, where snowflake diagrams appear in addition to caterpillars. For scalars we find a snowflake expression that is cut consistent and reproduces the expected momentum-space result, but it is supported on only one branch of the Grassmannian. We don't have a nice both right and left branch global answer. For six gluon, for MHV helicity configuration we have an expression which is both cut consistent and at the flat space limit produces MHV amplitude. However for NMHV sector, we have cut consistent answer but not yet flat space limit consistent answer. This is related to the same problem encountered for the scalar snowflakes diagrams. 

We then turn our attention to producing these spinning correlators starting from the scalar auxiliary potential introduced in \cite{Bala:2026jsj}. Written in Pfaffian variables, the five- and six-point auxiliary potentials take a simple form, which suggests an $n$-point conjecture.


The paper is organized as follows.
In \textit{Section~\ref{sec:facandglue}}, we explain how to construct a higher-point correlator by gluing two lower-point correlators on a cut. We also show how the gluing gives the constraints that define the cut in the Grassmannian. In \textit{Section~\ref{sec:scalarGrass}}, we construct the five- and six-point scalar correlators
with scalar exchange and give a general formula for the scalar caterpillar diagrams. We then use the $\tau$ parametrization and Grothendieck residues to relate the Grassmannian expressions to momentum space, and study the action of the Casimir at five points. In \textit{Section~\ref{sec:spinning5points}}, we use the same gluing procedure to construct the reduced, $\text{Disc}_{1,3,5}$ and KK five-gluon correlators. We introduce the auxiliary potential for gluon, graviton and spin-$s$ numerators, and discuss the
momentum-space result, a two-parameter bridge and examples from supersymmetry. In \textit{Section~\ref{sec:spinning6points}}, we construct the six-gluon correlator from lower points and obtain the numerators for the caterpillar and snowflake diagrams. In \textit{Section~\ref{sec:pfaffian-potential-npoint}}, we write the auxiliary potentials at four, five and six points in terms of Pfaffians and use this pattern to propose an $n$-point potential. In \textit{Section~\ref{sec:discussion}}, we discuss the open problems. Appendices A--G contain technical details.


\section{Factorization and Gluing}\label{sec:facandglue}
 In this section we discuss the cutting rule and gluing for $n$-point Grassmannian correlators with $n\geq4$. 
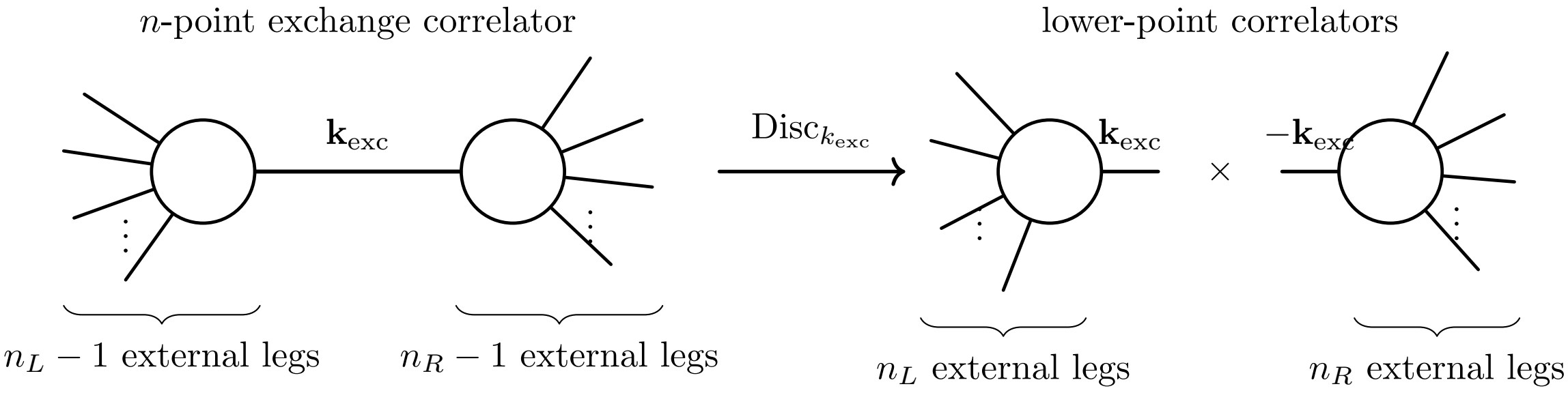
\begin{figure}[h]
\centering
\begin{tikzpicture}[
    scale=1.0,
    line cap=round,
    line join=round,
    blob/.style={
        circle,
        draw=black,
        fill=white,
        minimum size=10mm,
        inner sep=0pt,
        line width=0.9pt
    },
    ext/.style={line width=0.9pt},
    internal/.style={line width=1.1pt},
    cutleg/.style={line width=1.0pt},
    every node/.style={font=\small}
]


\node[blob] (L) at (-4.8,0) {};
\node[blob] (R) at (-1.8,0) {};

\draw[ext] (L) -- ++(-1.15, 0.75);
\draw[ext] (L) -- ++(-1.35, 0.20);
\draw[ext] (L) -- ++(-1.25,-0.45);
\draw[ext] (L) -- ++(-0.75,-1.05);

\node at (-5.55,-0.52) {$\vdots$};

\draw[ext] (R) -- ++(0.75, 1.10);
\draw[ext] (R) -- ++(1.25, 0.50);
\draw[ext] (R) -- ++(1.35,-0.15);
\draw[ext] (R) -- ++(0.95,-0.90);

\node at (-1.05,-0.43) {$\vdots$};

\draw[internal] (L) -- (R);

\node[above] at (-3.3,0.08)
    {$\mathbf{k}_{\mathrm{exc}}$};

\node[above=1.15cm] at (-3.3,0)
    {$n$-point exchange correlator};

\draw[
    decorate,
    decoration={brace,amplitude=5pt,mirror}
]
(-6.15,-1.30) -- (-4.25,-1.30)
node[midway,below=6pt]
    {$n_L-1$ external legs};

\draw[
    decorate,
    decoration={brace,amplitude=5pt,mirror}
]
(-2.35,-1.30) -- (-0.35,-1.30)
node[midway,below=6pt]
    {$n_R-1$ external legs};


\draw[->,line width=1.0pt]
    (0.2,0) -- (2.0,0);

\node[above] at (1.1,0.10)
    {$\operatorname{Disc}_{k_{\mathrm{exc}}}$};


\node[blob] (FL) at (3.4,0) {};
\node[blob] (FR) at (6.7,0) {};


\draw[ext] (FL) -- ++(-0.90, 0.95);
\draw[ext] (FL) -- ++(-1.15, 0.30);
\draw[ext] (FL) -- ++(-1.05,-0.55);
\draw[ext] (FL) -- ++(-0.45,-1.15);

\node at (2.72,-0.40) {$\vdots$};

\draw[cutleg] (FL) -- ++(1.05,0);

\node[above] at (4.18,0.08)
    {$\mathbf{k}_{\mathrm{exc}}$};

\draw[
    decorate,
    decoration={brace,amplitude=5pt,mirror}
]
(2.15,-1.42) -- (3.75,-1.42)
node[midway,below=6pt]
    {$n_L$ external legs};



\draw[ext] (FR) -- ++(0.55, 1.15);
\draw[ext] (FR) -- ++(1.10, 0.55);
\draw[ext] (FR) -- ++(1.20,-0.10);
\draw[ext] (FR) -- ++(0.85,-0.95);

\node at (7.34,-0.40) {$\vdots$};

\draw[cutleg] (FR) -- ++(-1.05,0);

\node[above] at (5.92,0.08)
    {$-\mathbf{k}_{\mathrm{exc}}$};

\draw[
    decorate,
    decoration={brace,amplitude=5pt,mirror}
]
(6.35,-1.42) -- (7.95,-1.42)
node[midway,below=6pt]
    {$n_R$ external legs};



\node[above=1.15cm] at (5.05,0)
    {lower-point correlators};

\node at (5.05,0) {$\times$};

\end{tikzpicture}

\caption{
Factorization of an \(n\)-point exchange correlator across the
\(k_{\mathrm{exc}}\) channel.
}
\label{fig:n-point-factorization}
\end{figure}
 At the tree level exchange diagram, the discontinuity of the exchange momenta  factorizes the correlator in terms of the product of the two lower-point correlators (Figure \ref{fig:n-point-factorization}), summed over the helicity of the exchange leg \cite{Goodhew:2020hob,Melville:2021lst,Goodhew:2021oqg,Meltzer:2021zin,Baumann:2021fxj,Arundine:2026cg}. For the n point correlator, the $\vec{k}_{exc}$ exchange cut is given by: 
\begin{align}\label{eq:Cuttinginmomenta}
  &Disc_{k_{exc}^2}\mathcal \psi_n \notag\\ 
  &= -\sum_{h=\pm}\int \frac{d^3k_{exc}}{2k_{exc}}  Disc_{k_{exc}^2}[\mathcal \psi_{3,L}^{(-h)}] \delta^3(\vec{k}_1+\cdots+\vec{k}_{n_L-1}+\vec{k}_s) Disc_{k_{exc}^2}[\mathcal \psi_{4,R}^{(+h)}] \delta^3(\vec{k}_{n_L+1}+\cdots+\vec{k}_{n_R-1}-\vec{k}_{exc}),
\end{align}
where $n_L+n_R-2=n$ that is $n_L,n_R$ are the total number of legs for left part of the cut diagram and right part of the cut diagram respectively.
Note that, for scalar exchange, the helicity sum is absent. The eq \eqref{eq:Cuttinginmomenta} of the cutting rule can be represented in the Grassmannian as
\begin{align}\label{eq:exchangespint}
    Disc_{k_{exc}^2} [\psi_n] &= \int \frac{d^2\lambda_{exc}d^2\bar\lambda_{exc}}{GL(1)} \sum_h F_{n_L}^{(-h)}(\Lambda_L) F_{n_R}^{(+h)}(\Lambda_R) \notag \\
    &= \int \frac{d^2\lambda_{exc}d^2\bar\lambda_{exc}}{GL(1)} \sum_h \int dC_{LR} \delta^{2(n_{L}+n_R)}(C_{LR}\cdot\Lambda_{LR}) F_{n_L}^{(-h)}(C_L) F_{n_R}^{(+h)}(C_R),
\end{align}
where \footnote{Note that for the lower point correlators, written in terms of Grassmannian, are either supported in the left or right branch depending on the helicity. So on the basis of that the Grassmannian, $C_L-C_R$ can either be left-left, right-right, left-right or right-left supported, leading to different types of gluing. For the case of interest of the external helicity for the 5-point and 6-point, we choose right-right and right-left gluing for the 5 and 6 point respectively. The details can be referred in Appendix \ref{app:GluinginOGr}.},
\begin{align}
  F_{n_L}^{(h)} = \int {d C_L}\,
  F_{n_L}^{(h)}(C_L)\,
  \delta^{2 n_L}(C_L\cdot\Lambda_L),
  \qquad
  \mathcal F_{n_R}^{(h)}= \int {d C_R}\,
  F_{n_R}^{(h)}(C_R)\,
  \delta^{2n_R}(C_R\cdot\Lambda_R), \notag  
\end{align}
\begin{align}
 C_{LR} = C_{L} \oplus C_{R} =
    \begin{pmatrix}
       C_{L,n_L \times 2n_L} & 0_{n_L \times 2n_R} \\  
       0_{n_R \times 2n_L} & C_{R,n_R \times 2n_R}
    \end{pmatrix}, \qquad (\Lambda_{LR})^T &= \{\lambda_1, \cdots,\lambda_{n_L}, \lambda_{exc},  \bar\lambda_1,\cdots,\bar\lambda_{n_L},  \bar\lambda_{exc}\} \notag \\ &\oplus \{\lambda_{n_L+1},\cdots,\lambda_{n_R}, \lambda_{exc},  \bar\lambda_{n_L+1},\cdots,\bar\lambda_{n_R}, -\bar\lambda_{exc}\}.
\end{align}
The minus sign in front of $\bar\lambda_{exc}$ in $\Lambda_{LR}$ is due to the conservation of momentum. The result of performing the exchange spinor integrals in the above equation is that it glues the two Grassmannians to form a larger Grassmannian matrix that satisfies the orthogonality condition $C\cdot Q\cdot C^T=0$. Performing the exchange integrals we get
\begin{align}
  Disc_{k_{exc}^2} [\psi_n] = \sum_h \int \frac{dC_{LR}}{GL(1)} ~J~\delta^{2(n_{L}+n_R-2)}(C_{glued}\cdot\Lambda_{ext}) F_{n_L}^{(-h)}(C_L) F_{n_R}^{(+h)}(C_R),
\end{align}
where, $\Lambda^T_{ext} = \{ \lambda_1, \lambda_2,\cdots,n,\bar\lambda_1, \bar\lambda_2,\cdots,\bar\lambda_n\}$ and  $C_{glued}$ is the larger Grassmannian matrix after performing the spinor integrals and is  represented in terms of the lower point Grassmannian variables. \( J \) is the inverse determinant coming from performing the two internal spinor integrals which is a function of the Grassmannian variables. We write the $C_{glued}$ in terms of the variables of a general gauged fixed n-point Grassmannian, by inserting an identity (see Appendix \ref{app:GluinginOGr}, eq \eqref{cstocijRR}), to get
\begin{align}\label{eq:cuttingruleinogr}
  Disc_{k_{exc}^2} [\psi_n] = \sum_h \int {dC_{n\times2n}} ~J~\delta^{2n}(C_{n}\cdot\Lambda_{n}) \delta(F_1)\delta(F_2)\cdots\delta(F_{(n_l-2)(n_r-2)}) F_{n_L}^{(-h)}(C_L) F_{n_R}^{(+h)}(C_R),
\end{align}
   where $F_i$ are the set of $n\times n$ minors, constraining the Grassmannian at the factorization. Note that the difference between the number of elements in the n-point and two lower point Grassmannians, gives the number of constraints on Grassmannian which is a direct consequence of factorization. The number of constraints is given by,
   \begin{align}\label{eq:factoconstraintsformula}
       \frac{n(n-1)}{2}-\bigg(\frac{n_L(n_L-1)}{2}+\frac{n_R(n_R-1)}{2}-1\bigg)= (n_L-2)(n_R-2),
   \end{align}
where, we have used $n=n_L+n_R-2$ and the $-1$ accounts for the GL(1) redundancy of the exchanged spinors.
For example n=4, with gluing the two three point Grassmannians, gives one constraint \cite{Arundine:2026cg} i.e. $\delta(S)$ for the s-channel and similarly for other channels (T, U). For 5 point with $3\times4$ gluing (see Appendix \ref{app:GluinginOGr} for details), we get two constraints $\delta(F_1)\delta(F_2)$, which makes it a co-dimension two locus in Grassmannian at the factorization. Similarly, for n=6 with $4\times4$ gluing gives four and $3\times5$ gluing gives 3 constraints.
     
    \paragraph{Obstruction with BCFW:} Having understood the data at the cut, our main aim is to go away from the factorization locus. Recursion relations for (A)dS correlators in momentum space were developed in~\cite{Raju:2010by,Raju:2012zr,Armstrong:2022mfr}. In our earlier works, we have introduced a BCFW-bridge deformation \cite{Bala:2026lvw} to uplift the 4 point correlators, away from the factorization by introducing a deformation parameter (z),
\begin{align}
    F_4^{h_1,h_2,h_3,h_4}(\Lambda(z=0))= -\sum_{h=\pm1} \int dC ~\delta(C\cdot\Lambda) \bigg(Res_{z=z_I} \frac{F^{h_1,h_2,h_3,h_4}_4(z)}{z} + B_{\infty}\bigg), 
\end{align}
where $z=z_I$ are the deformed factorization poles either S,T or U.

Similarly, for the case of five points with three points times four points, the number of constraints using \eqref{eq:factoconstraintsformula} is 2. So, one's first guess would be that we require two deformation parameters $z_1, z_2$, to go away from the factorization, such that all the Grassmannian constraints are satisfied. A two-parameter deformation can reach the poles locally, channel by channel, but we have not found a global deformation that captures all poles at once. In this paper, we constructed a BCFW bridge deformation for getting 5 point gluon correlator, channel by channel (refer to Section \ref{sec:BCFWbridge}), however a general understanding is still lacking. 

First, we begin with obtaining the scalar correlators for the 5 and 6 points, which play an important role in determining the poles for higher point Grassmannian correlators.
\section{Scalar Correlators}\label{sec:scalarGrass}
In this section we solve a prototype problem that sets the stage for computing spinning correlators. We consider the theory of conformally coupled colored scalar field ($\Delta=2$) with a \(Tr[\phi^3]\) interaction in $AdS_4$. The color stripped three-point correlator is normalized to
\begin{equation}
\langle\phi\phi\phi\rangle=1\,.
\end{equation}
In general the four-point function possesses branch cuts which can be observed by solving the conformal Casimir equation \cite{Arundine:2026myr} for conformally coupled scalars for the S-channel,
\begin{align}
    \big(-\mathcal{C}_{12}+\Delta(3-\Delta)\big) \frac{F(C)}{\Sigma}= \frac{1}{\Sigma},
\end{align}
where, $\mathcal{C}_{12}$ is given in eq \eqref{eq:C12-general-n} and $\Sigma= S+T+U$.
For $\Delta=2$, the homogeneous part of the Casimir equation has the solution,
\begin{align}
    F(S) = \frac{c_1+c_2 \text{log}(1-2S)}{2S}.
\end{align}
We focus only on the homogeneous part of the solution with $c_2$ set to zero. Similarly, evaluating for the T-channel, and adding them together, gives color ordered four point scalar homogeneous correlator,
\begin{equation}
\frac{1}{S}+\frac{1}{T}\,.
\end{equation}
We use this result as the input to construct the five-point scalar correlator.

The scalar five-point computation done in this section serves as a useful and simple enough starting point for more intricate correlators involving gluons, gravitons, or other spinning fields. While the underlying conceptual structure remains closely analogous to the scalar case, the technical implementation becomes somewhat  more involved. One of the most useful lessons that emerges from the scalar analysis is that we are able to  identify  the appropriate channel-dependent analogues of the Mandelstam variables that govern the higher-point functions.
\subsection{Five point scalar correlator}
\begin{figure}[ht]
    \centering

    \def\DiagramScale{0.9}

    \newif\ifshowcut
    \showcutfalse

    \begin{tikzpicture}[
        scale=\DiagramScale,
        transform shape,
        line width=1.1pt,
        external/.style={font=\large},
        cut/.style={
            red,
            line width=1.2pt,
            decorate,
            decoration={
                snake,
                amplitude=1.4pt,
                segment length=4pt
            }
        }
    ]
        \coordinate (vL) at (-1.5,0);
        \coordinate (vM) at (0,0);
        \coordinate (vR) at (1.5,0);

        \draw (vL) -- (vM) -- (vR);

        \draw (vL) -- (-2.55,-0.9)
              node[external,below left] {$O_1$};

        \draw (vL) -- (-2.55,0.9)
              node[external,above left] {$O_2$};

        \draw (vM) -- (0,1.4)
              node[external,above] {$O_3$};

        \draw (vR) -- (2.55,0.9)
              node[external,above right] {$O_4$};

        \draw (vR) -- (2.55,-0.9)
              node[external,below right] {$O_5$};

        \fill (vL) circle (1.4pt);
        \fill (vM) circle (1.4pt);
        \fill (vR) circle (1.4pt);

        \ifshowcut
            \draw[cut] (-0.75,-0.38) -- (-0.75,0.38);
        \fi
    \end{tikzpicture}

    \caption{\small{Five-point scalar diagram with the $12$ and $45$ exchanges.}}
    \label{fig:scalar5point-12-45-exchange}
\end{figure}
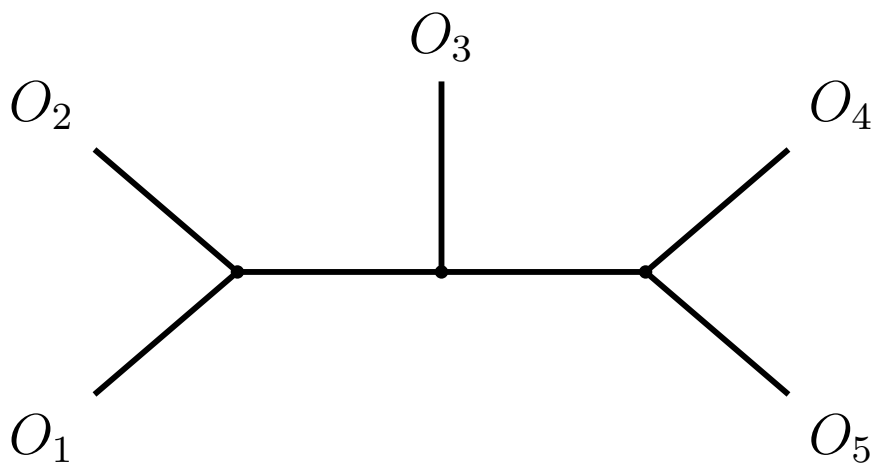
We present the scalar five point correlator with scalar exchange by uplifting the three point times four point correlators, supported in the right-right branch \footnote{For correlators with all external scalars, one can choose any type of gluing i.e. left-left, right-left or left-right. With all types of gluing, we should be following the correct ordering of gluing the lower point correlators i.e. example- F(1,2,s)F(3,4,5,s) at factorization, other wise there can be relative signs ambiguities, while taking the cut of the full correlator.}. The 5-point correlator is represented by diagram in Fig.\ref{fig:scalar5point-12-45-exchange} and 4 other cyclic permutations. At the $(12|345)$ cut, the integral eq \eqref{eq:cuttingruleinogr} can be written as (see Appendix \ref{app:GluinginOGr}),
\begin{align}\label{eq:upliftintegralinnormalcoorRRmaintext}
 \boxed{Disc_{k_{12}^2}[\psi_5]=
 \int{\dd q\,\dd x\cdots\dd\sigma\,\dd\tau\,\dd v}~
 \delta(\nu_{12})\delta(\mu_{12})
 \delta^{10}(C_{5,RR}\cdot\Lambda_5)~J_{norm} F(C_{RR}),}
\end{align}
where $J_{norm}$ = $\frac{1}{x^2}$ is the Jacobian resulting from going to normal coordinates, in the Grassmannian variables and $C_{5,RR}$ is the Grassmannian matrix formed after gluing,
\begin{align}
    C_{5,RR}=
 \begin{pmatrix}
1&0&c_{13}&c_{14}&c_{15}&0&c_{12}&0&0&0\\
 0&1&c_{23}&c_{24}&c_{25}&-c_{12}&0&0&0&0\\
 0&0&0&-c_{34}&-c_{35}&-c_{13}&-c_{23}&1&0&0\\
 0&0&c_{34}&0&-c_{45}&-c_{14}&-c_{24}&0&1&0\\
 0&0&c_{35}&c_{45}&0&-c_{15}&-c_{25}&0&0&1
 \end{pmatrix}.
\end{align}
The normal coordinates \eqref{eq:cijtonormal12|345} around the $12|345$ cut is defined as,
\begin{equation}\label{eq:cijtonormal12|345maintext}
 \begin{gathered}
 c_{12}=q,\quad c_{13}=x,\quad c_{14}=a,\quad c_{15}=b,
 \quad c_{23}=t,\\
 c_{24}=\frac{at}{x}+\nu_{12},\qquad
 c_{25}=\frac{bt}{x}+\mu_{12},\qquad
 c_{34}=\sigma,\quad c_{35}=\tau,\quad c_{45}=v.
 \end{gathered}
\end{equation}
\subsection*{$GL(1,R)$ invariant blocks:}The computation of the  five point functions require us to understand GL(1,R) blocks very carefully. For five points, we require at least the product of two $5\times5$ minors to form GL(1,R) rescaling invariant, for example:$(\bar1\bar212\bar3)(\bar1\bar2123)$. We find that there are 126 GL(1,R) invariant blocks, but if we stick to the color ordered correlators, only 5 cyclically labeled minors will be useful and contribute to the diagrams. The 5 adjacent GL(1,R) blocks are given by, 
\begin{align}\label{eq:adjacentGL1Rblocks}
    D_{12}&=\Phi_1^{(12)}\Phi_2^{(12)}= (\bar1\,\bar2\,1\,2\,3)(\bar1\,\bar2\,1\,2\,\bar3)=-(\bar4 \bar5453)(\bar4 \bar545\bar3) \notag\\
    D_{23}&=\Phi_1^{(23)}\Phi_2^{(23)}= (\bar2\,\bar3\,2\,3\,4)(\bar2\,\bar3\,2\,3\,\bar4)=-(\bar5 \bar1514)(\bar5 \bar151\bar4) \notag\\
    D_{34}&=\Phi_1^{(34)}\Phi_2^{(34)}= (\bar3\,\bar4\,3\,4\,5)(\bar3\,\bar4\,3\,4\,\bar5)=-(\bar1 \bar2125)(\bar1 \bar212\bar5) \notag\\
    D_{45}&=\Phi_1^{(45)}\Phi_2^{(45)}= (\bar4\,\bar5\,4\,5\,1)(\bar4\,\bar5\,4\,5\,\bar1)=-(\bar2 \bar3231)(\bar2 \bar323\bar1) \notag\\
    D_{51}&=\Phi_1^{(51)}\Phi_2^{(51)}= (\bar5\,\bar1\,5\,1\,2)(\bar5\,\bar1\,5\,1\,\bar2)=-(\bar3 \bar4342)(\bar3 \bar434\bar2).
\end{align}
It is interesting to note that at the factorization, exactly two of the in-equivalent adjacent GL(1) blocks in eq \eqref{eq:adjacentGL1Rblocks}, simultaneously go to zero. This can be clearly noticed by going into the normal coordinates \eqref{eq:cijtonormal12|345maintext} for the right-right gluing for the 5 point,
\begin{align}\label{eq:D12D34zeroat12|345}
  D_{12}&=\Phi_1^{(12)}\Phi_2^{(12)}= (\bar1\,\bar2\,1\,2\,3)(\bar1\,\bar2\,1\,2\,\bar3)=-x(\tau\nu-\mu\sigma)(b\nu-a \mu)|_{\mu=0, \nu=0}=0 , \notag \\
  D_{34}&=\Phi_1^{(34)}\Phi_2^{(34)}=(\bar3\,\bar4\,3\,4\,5)(\bar3\,\bar4\,3\,4\,\bar5)=(-b\tau\nu+(a\tau-xv)\mu)(x\nu)|_{\mu=0, \nu=0}=0.
\end{align}
The other blocks \(D_{23},D_{45},D_{51}\) are non-zero. 
Therefore, the $(12|345)$ cut detects the only two exchange diagrams at the support of this factorization channel.

\begin{figure}[ht]
    \centering

    \def\DiagramScale{0.9}
    \def\DiagramSeparation{6.8}

    \newif\ifshowcut
    \showcuttrue

    \begin{tikzpicture}[
        scale=\DiagramScale,
        transform shape,
        line width=1.1pt,
        external/.style={font=\large},
        diagramlabel/.style={font=\large},
        cut/.style={
            red,
            line width=1.2pt,
            decorate,
            decoration={
                snake,
                amplitude=1.4pt,
                segment length=4pt
            }
        }
    ]

        \begin{scope}[xshift=-0.5*\DiagramSeparation cm]
            \coordinate (vL) at (-1.5,0);
            \coordinate (vM) at (0,0);
            \coordinate (vR) at (1.5,0);

            \draw (vL) -- (vM) -- (vR);

            \draw (vL) -- (-2.55,-0.9)
                  node[external,below left] {$O_1$};

            \draw (vL) -- (-2.55,0.9)
                  node[external,above left] {$O_2$};

            \draw (vM) -- (0,1.4)
                  node[external,above] {$O_3$};

            \draw (vR) -- (2.55,0.9)
                  node[external,above right] {$O_4$};

            \draw (vR) -- (2.55,-0.9)
                  node[external,below right] {$O_5$};

            \fill (vL) circle (1.4pt);
            \fill (vM) circle (1.4pt);
            \fill (vR) circle (1.4pt);

            \ifshowcut
                \draw[cut] (-0.75,-0.38) -- (-0.75,0.38);
            \fi

        \end{scope}

        \begin{scope}[xshift=0.5*\DiagramSeparation cm]
            \coordinate (wL) at (-1.5,0);
            \coordinate (wM) at (0,0);
            \coordinate (wR) at (1.5,0);

            \draw (wL) -- (wM) -- (wR);

            \draw (wL) -- (-2.55,-0.9)
                  node[external,below left] {$O_1$};

            \draw (wL) -- (-2.55,0.9)
                  node[external,above left] {$O_2$};

            \draw (wM) -- (0,-1.4)
                  node[external,below] {$O_5$};

            \draw (wR) -- (2.55,0.9)
                  node[external,above right] {$O_3$};

            \draw (wR) -- (2.55,-0.9)
                  node[external,below right] {$O_4$};

            \fill (wL) circle (1.4pt);
            \fill (wM) circle (1.4pt);
            \fill (wR) circle (1.4pt);

            \ifshowcut
                \draw[cut] (-0.75,-0.38) -- (-0.75,0.38);
            \fi

        \end{scope}
    \end{tikzpicture}
    \caption{Five-point scalar exchange diagrams with cuts.}
    \label{fig:5pointscalarwith12cut}
\end{figure}
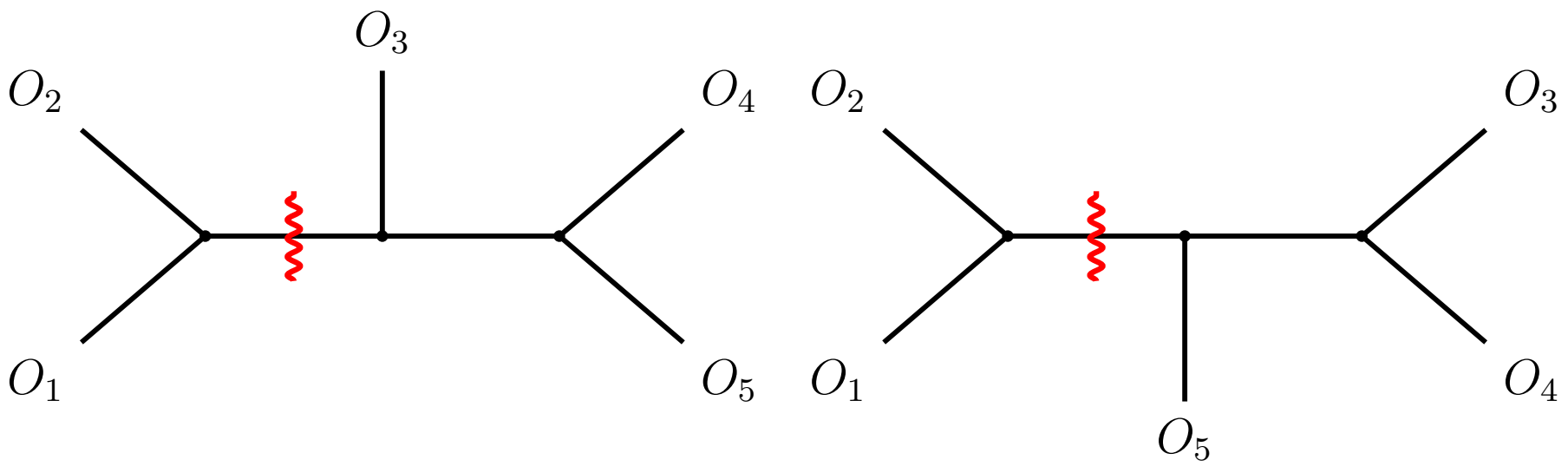
Please note that, actually there is one more GL(1) block $(\bar1\bar2\bar412)(\bar1\bar2412)=-(\bar3\bar4\bar535)(\bar3\bar5345)$, which goes to zero at the 12-cut but that refers to the U-channel at the cut, and hence doesn't contribute at this color ordering. Similarly, the GL(1,$\mathbb R$) block representing all the other 10 remaining orderings possible are listed as, 
\begin{align}\label{eq:otherorderDij}
D_{(24)1(35)}&=(\bar2\,\bar4\,2\,4\,1)(\bar2\,\bar4\,2\,4\,\bar1), 
~~D_{(25)1(34)}=(\bar2\,\bar5\,2\,5\,1)(\bar2\,\bar5\,2\,5\,\bar1),\notag \\
D_{(13)2(45)}&=(\bar1\,\bar3\,1\,3\,2)(\bar1\,\bar3\,1\,3\,\bar2),~~D_{(14)2(35)}=(\bar1\,\bar4\,1\,4\,2)(\bar1\,\bar4\,1\,4\,\bar2),\notag\\
D_{(14)3(25)}&=(\bar1\,\bar4\,1\,4\,3)(\bar1\,\bar4\,1\,4\,\bar3),~~D_{(15)3(24)}=(\bar1\,\bar5\,1\,5\,3)(\bar1\,\bar5\,1\,5\,\bar3),\notag\\
D_{(12)4(35)}&=(\bar1\,\bar2\,1\,2\,4)(\bar1\,\bar2\,1\,2\,\bar4),~~
D_{(13)4(25)}=(\bar1\,\bar3\,1\,3\,4)(\bar1\,\bar3\,1\,3\,\bar4),\notag \\
D_{(13)5(24)}&=(\bar1\,\bar3\,1\,3\,5)(\bar1\,\bar3\,1\,3\,\bar5),~~
D_{(14)5(23)}=(\bar1\,\bar4\,1\,4\,5)(\bar1\,\bar4\,1\,4\,\bar5).
\end{align}

\subsection*{Five point scalar correlator}
  At the factorization point (Figure~\ref{fig:5pointscalarwith12cut}), the lower point correlators are given by: 
\begin{align}
    F_{3,\text{scalar}}{(1,2,s)}=1,\qquad F_{4,\text{scalar}}{(3,4,5,s)}= \frac{1}{(3 s\bar3\bar s)}= \frac{1}{T_{12}}.
\end{align}
In the normal coordinates \eqref{eq:cijtonormal12|345maintext} we obtain
\begin{align}\label{eq:Factorised5pointscalarD12}
F(C_{5,RR})\bigg|_{\mu=0, \nu=0}&= J~ F_{3} ~ F_{4}= J~ 1 \frac{1}{(3 s \bar3\bar s)} = \frac{J}{c_{35}c_{4\bar s}-c_{34}c_{5\bar s}} = 
\frac{-1}{x(b \sigma-a \tau)},
\end{align}
where $F(C_{5,RR})$ denotes the five-point scalar correlator in the chart obtained from right--right gluing. Also let us note, 
$J=1/x^2$ is the Jacobian arising from gluing in the normal coordinates, as can be referred to the eq \eqref{eq:upliftintegralinnormalcoorRR}.
We propose an ansatz that the uplifted 5 point correlator for this diagram is \begin{equation}
\frac{1}{D_{12}}= \frac{1}{\Phi_1^{(12)}\Phi_2^{(12)}}.\end{equation}
We can check the validity of the claim by taking the residue and checking whether we are getting the correct factorized answer at the cut. In order to do that, we have to take the ordered Grothendieck residue, which involves looking for poles in the $\mu$ and $\nu$ planes and taking the residue about the poles in a particular order i.e.,
  \begin{align}
      Res_{\Phi_1^{(12)}=0, \Phi_2^{(12)}=0} \frac{1}{D_{12}}&= Res_{\Phi_1^{(12)}=0, \Phi_2^{(12)}=0} \frac{1}{- x (\tau \nu-\mu\sigma)(b\nu-a\mu)} \notag \\ &=Res_{\nu=0}Res_{ \mu=\frac{b\nu}{a}} \frac{1}{- x (\tau \nu-\mu\sigma)(b\nu-a\mu)} = \frac{-1}{x (b\sigma-a\tau)}
  \end{align}
which matches exactly with the factorized answer obtained above. Hence, the scalar five point at $(12|345)$, \(T\)-channel diagram uplifts as
\begin{equation}\label{eq:scalarD12uplift}
 F_{5,\phi}^{(12,T)}
  =
  \frac{1}{D_{12}}
  =
  \frac{1}{\Phi_1^{(12)}\Phi_2^{(12)}}.
\end{equation}
Note that there could be \(1/S= {1}/{(\bar3\bar434)}\) term, as an input at the cut $(12|345)$ for the same color ordering see Figure \eqref{fig:5pointscalarwith12cut}, which is treated analogously and uplifts to the \({1}/{D_{34}}\). 

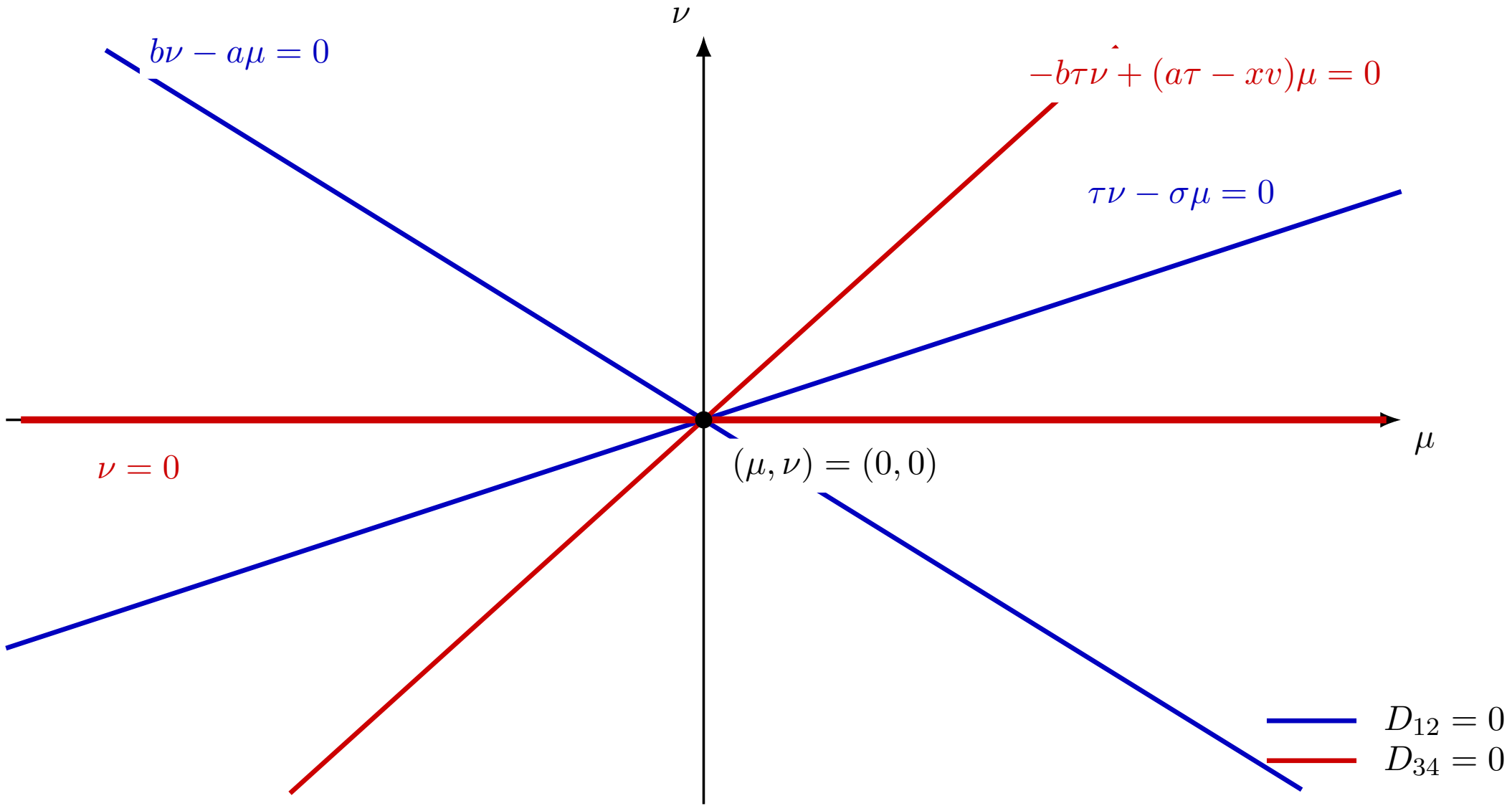
\begin{figure}[t]
\centering

\resizebox{0.90\textwidth}{!}{%
\begin{tikzpicture}[
    x=1.1cm,
    y=0.8cm,
    >=Latex,
    bluecurve/.style={
        blue!75!black,
        line width=1.5pt
    },
    redcurve/.style={
        red!80!black,
        line width=1.5pt
    },
    eqlabel/.style={
        fill=white,
        inner sep=3pt,
        rounded corners=1pt
    }
]

\path[use as bounding box]
    (-7.4,-5.7) rectangle (7.4,5.7);

\draw[-{Latex},thick]
    (-7,0) -- (7,0)
    node[below right] {$\mu$};

\draw[-{Latex},thick]
    (0,-5.3) -- (0,5.3)
    node[above left] {$\nu$};


\draw[bluecurve]
    (-7,-3.15) -- (7,3.15);

\node[
    eqlabel,
    text=blue!75!black,
    anchor=west
] at (3.75,3.1)
{$\tau\nu-\sigma\mu=0$};

\draw[bluecurve]
    (-6,5.1) -- (6,-5.1);

\node[
    eqlabel,
    text=blue!75!black,
    anchor=east
] at (-3.65,5.05)
{$b\nu-a\mu=0$};

%

\draw[redcurve,line width=2.2pt]
    (-6.85,0) -- (6.85,0);

\node[
    eqlabel,
    text=red!80!black,
    anchor=east
] at (-5.15,-0.65)
{$\nu=0$};

\draw[redcurve]
    (-4.15,-5.15) -- (4.15,5.15);

\node[
    eqlabel,
    text=red!80!black,
    anchor=west
] at (3.15,4.75)
{$-b\tau\nu+(a\tau-xv)\mu=0$};

\fill[black]
    (0,0) circle (2.7pt);

\node[
    eqlabel,
    anchor=north west
] at (0.18,-0.25)
{$(\mu,\nu)=(0,0)$};

\draw[bluecurve]
    (5.65,-4.15) -- (6.55,-4.15);

\node[anchor=west]
    at (6.7,-4.15)
{$D_{12}=0$};

\draw[redcurve]
    (5.65,-4.7) -- (6.55,-4.7);

\node[anchor=west]
    at (6.7,-4.7)
{$D_{34}=0$};

\end{tikzpicture}%
}

\caption{The two divisors $D_{12}, D_{34},$ intersects at
the factorization point $(\mu,\nu)=(0,0)$.}
\label{fig:D12-D34-divisors}

\end{figure}

However, $D_{12}$ and $D_{34}$ are zero at the $\{\mu,\nu\}=\{0,0\}$, they vanish along two different directions through the origin Figure \eqref{fig:D12-D34-divisors} and hence they both have a non-trivial uplift away from the factorization locus. 

Repeating the same construction for all the color ordered scalar 5 point scalar correlators finally gives,
\begin{equation}\label{eq:scalar5poinuplift}
  \boxed{\mathcal F_{5}^{\phi\phi\phi\phi\phi} =  \frac{1}{D_{12}}+\frac{1}{D_{23}}+\frac{1}{D_{34}}+\frac{1}{D_{45}}+\frac{1}{D_{51}}}.
\end{equation}
\subsection{Geometry}
\makebox[\textwidth][c]{
\begin{tikzpicture}[scale=0.95,
  transform shape,
  vertex/.style={circle,fill=black,inner sep=1.8pt},
  edge label/.style={font=\small,fill=white,inner sep=1.2pt},
  vertex label/.style={font=\small,align=center}
]

  \coordinate (D12) at (0,2.2);
  \coordinate (D45) at (1.9,0.65);
  \coordinate (D23) at (1.2,-1.6);
  \coordinate (D51) at (-1.2,-1.6);
  \coordinate (D34) at (-1.9,0.65);

  \draw[thick] (D12)--(D45)--(D23)--(D51)--(D34)--cycle;

  \foreach \v in {D12,D45,D23,D51,D34}
    \node[vertex] at (\v) {};

  \node[vertex label,above=5pt] at (D12)
    {$D_{12}$\\$(12)-3-(45)$};
  \node[vertex label,anchor=west] at ([xshift=7pt]D45)
    {$D_{45}$\\$(45)-1-(23)$};
  \node[vertex label,anchor=west] at ([xshift=7pt]D23)
    {$D_{23}$\\$(23)-4-(51)$};
  \node[vertex label,anchor=east] at ([xshift=-7pt]D51)
    {$D_{51}$\\$(51)-2-(34)$};
  \node[vertex label,anchor=east] at ([xshift=-7pt]D34)
    {$D_{34}$\\$(34)-5-(12)$};

  \node[edge label] at (-1.02,1.52) {$S_{12}$};
  \node[edge label] at ( 1.02,1.52) {$S_{45}$};
  \node[edge label] at ( 1.63,-0.48) {$S_{23}$};
  \node[edge label] at ( 0,-1.82) {$S_{51}$};
  \node[edge label] at (-1.63,-0.48) {$S_{34}$};
\end{tikzpicture}}

The five-point scalar Grassmannian result  admits a natural interpretation in terms of the pentagon diagram as shown above. The five vertices corresponds to the five planar cubic diagrams where as  its edges represent the five cyclic factorization channels \(S_{i,i+1}\). This pentagon is the two-dimensional associahedron; in flat space it appears as the kinematic associahedron of bi-adjoint $\phi^3$ theory~\cite{Arkani-Hamed:2017mur}.

If we represent a vertex  by  \((ab)-c-(de)\), the two incident channels are \(S_{ab}\) and \(S_{de}\). The two maximal minors are represented by  \(I_2=(a,b)\subset I_3=(a,b,c)\) in the following way
\[
\Phi_1=(\bar a\,\bar b\,a\,b\,c),
\qquad
\Phi_2=(\bar a\,\bar b\,a\,b\,\bar c).
\]
The corresponding vertex is given by
\[
D_{(ab)c(de)}^{-1}=(\Phi_1\Phi_2)^{-1},
\]
and the full integrand is obtained by summing over the five vertices of the pentagon.

Each vertex term is geometrically associated with the two adjacent factorization channels which implies  the two neighboring vertex terms develop the required co dimension-two residues. These residues reproduce the corresponding three-point times four-point factorization.
Let us note that we are not discussing canonical form of the pentagon or claim that the pentagon is a positive geometry in OGr. What we are claiming is that  the pentagon's incidence structure is realized by pairs of maximal minors whose common-zero loci encode adjacent factorization channels. 
\subsection{Six point scalar correlators}
\label{sec:six-point-scalar}
We now discuss 6 point colored correlator with three distinct classes of diagrams that we have to take care of. These are given by the caterpillars diagrams of type-A, B and snowflakes diagrams.
\subsection*{A type}
First we consider the six-point A-type caterpillar diagram with endpoint cherries
$(1,2)$ and $(5,6)$ and ordered middle legs $(3,4)$. 
\begin{figure}[h]
  \centering
  \begin{tikzpicture}[line width=0.8pt,scale=0.8]
    \coordinate (v1) at (0,0);
    \coordinate (v2) at (2,0);
    \coordinate (v3) at (4,0);
    \coordinate (v4) at (6,0);

    \draw (v1)--(v2)--(v3)--(v4);
    \draw (v1)--++(-1,0.8) node[left] {$1$};
    \draw (v1)--++(-1,-0.8) node[left] {$2$};
    \draw (v2)--++(0,1.2) node[above] {$3$};
    \draw (v3)--++(0,1.2) node[above] {$4$};
    \draw (v4)--++(1,0.8) node[right] {$5$};
    \draw (v4)--++(1,-0.8) node[right] {$6$};

  \end{tikzpicture}
  \caption{Six-point scalar caterpillar type-A with 12-cut.}
  \label{fig:scalar-six-point-caterpillarA}
\end{figure}
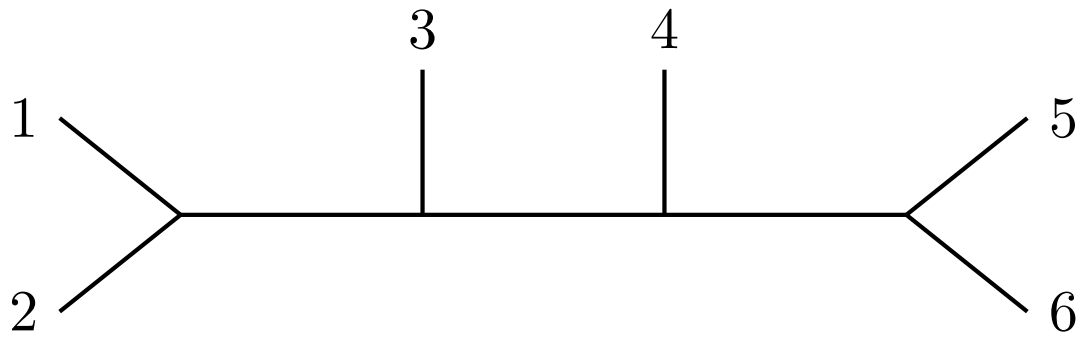
We follow the same procedure as in 5 point scalar but taking the convention of left-right gluing, for this caterpillar diagram shown in fig \eqref{fig:scalar-six-point-caterpillarA}, the ansatz that we take is,
\begin{equation}
F_{6,\phi}^{(12)-3-4-(56)}
=
\frac{1}{
(\bar1\,\bar2\,1\,2\,\bar3\,4)
(\bar1\,\bar2\,1\,2\,3\,\bar4)
(\bar1\,\bar2\,\bar3\,1\,2\,3)}.
\label{eq:six-scalar-Atypeseed}
\end{equation}
The factorization checks of the above eq \eqref{eq:six-scalar-Atypeseed} is shown in the Appendix \ref{app:6pointfactorcheck} in detail.
The remaining caterpillar contributions follow by changing the endpoint cherry and the ordering of the two middle legs, results to sum of all the A-type caterpillar diagrams, 
\begin{align}
F_6^{\rm(A)}\notag\\
={}&
\frac{1}{
(\bar1\,\bar2\,1\,2\,\bar3\,4)
(\bar1\,\bar2\,1\,2\,3\,\bar4)
(\bar1\,\bar2\,\bar3\,1\,2\,3)}+\frac{1}{
(\bar2\,\bar3\,2\,3\,\bar4\,5)
(\bar2\,\bar3\,2\,3\,4\,\bar5)
(\bar2\,\bar3\,\bar4\,2\,3\,4)}+\frac{1}{
(\bar3\,\bar4\,3\,4\,\bar5\,6)
(\bar3\,\bar4\,3\,4\,5\,\bar6)
(\bar3\,\bar4\,\bar5\,3\,4\,5)}
\notag\\
+&\frac{1}{
(\bar4\,\bar5\,4\,5\,\bar6\,1)
(\bar4\,\bar5\,4\,5\,6\,\bar1)
(\bar4\,\bar5\,\bar6\,4\,5\,6)}+\frac{1}{
(\bar5\,\bar6\,5\,6\,\bar1\,2)
(\bar5\,\bar6\,5\,6\,1\,\bar2)
(\bar5\,\bar6\,\bar1\,5\,6\,1)}+\frac{1}{
(\bar6\,\bar1\,6\,1\,\bar2\,3)
(\bar6\,\bar1\,6\,1\,2\,\bar3)
(\bar6\,\bar1\,\bar2\,6\,1\,2)}.
\label{eq:A-type6Ogr}
\end{align}

\subsection*{B type}
\begin{figure}[h]
  \centering
  \begin{tikzpicture}[line width=0.8pt,scale=0.8]
    \coordinate (v1) at (0,0);
    \coordinate (v2) at (2,0);
    \coordinate (v3) at (4,0);
    \coordinate (v4) at (6,0);

    \draw (v1)--(v2)--(v3)--(v4);
    \draw (v1)--++(-1,0.8) node[left] {$2$};
    \draw (v1)--++(-1,-0.8) node[left] {$1$};
    \draw (v2)--++(0,1.2) node[above] {$3$};
    \draw (v3)--++(0,-1.2) node[below] {$6$};
    \draw (v4)--++(1,0.8) node[right] {$4$};
    \draw (v4)--++(1,-0.8) node[right] {$5$};

  \end{tikzpicture}
  \caption{Six-point scalar caterpillar type-B with 12-cut.}
  \label{fig:scalar-six-point-caterpillarB}
\end{figure}
For the B-type the answer is given by 
\begin{align}
F_6^{(B)}\notag\\
={}&
\frac{1}{
(\bar1\,\bar2\,1\,2\,\bar3\,\bar6)
(\bar1\,\bar2\,1\,2\,6\,3)}
\left[
\frac{1}{(\bar1\,\bar2\,\bar3\,1\,2\,3)}
+
\frac{1}{(\bar6\,\bar1\,\bar2\,6\,1\,2)}
\right]+
\frac{1}{
(\bar2\,\bar3\,2\,3\,\bar4\,\bar1)
(\bar2\,\bar3\,2\,3\,1\,4)}
\left[
\frac{1}{(\bar2\,\bar3\,\bar4\,2\,3\,4)}
+
\frac{1}{(\bar1\,\bar2\,\bar3\,1\,2\,3)}
\right]
\notag\\
&\qquad\qquad\qquad\qquad\qquad\qquad+
\frac{1}{
(\bar3\,\bar4\,3\,4\,\bar5\,\bar2)
(\bar3\,\bar4\,3\,4\,2\,5)}
\left[
\frac{1}{(\bar3\,\bar4\,\bar5\,3\,4\,5)}
+
\frac{1}{(\bar2\,\bar3\,\bar4\,2\,3\,4)}
\right].
\label{eq:B-type6Ogr}
\end{align}
which produces the correct lower point correlators at different cuts, using the Appendix \ref{app:GluinginOGr}.

\subsection*{Snowflakes type}      
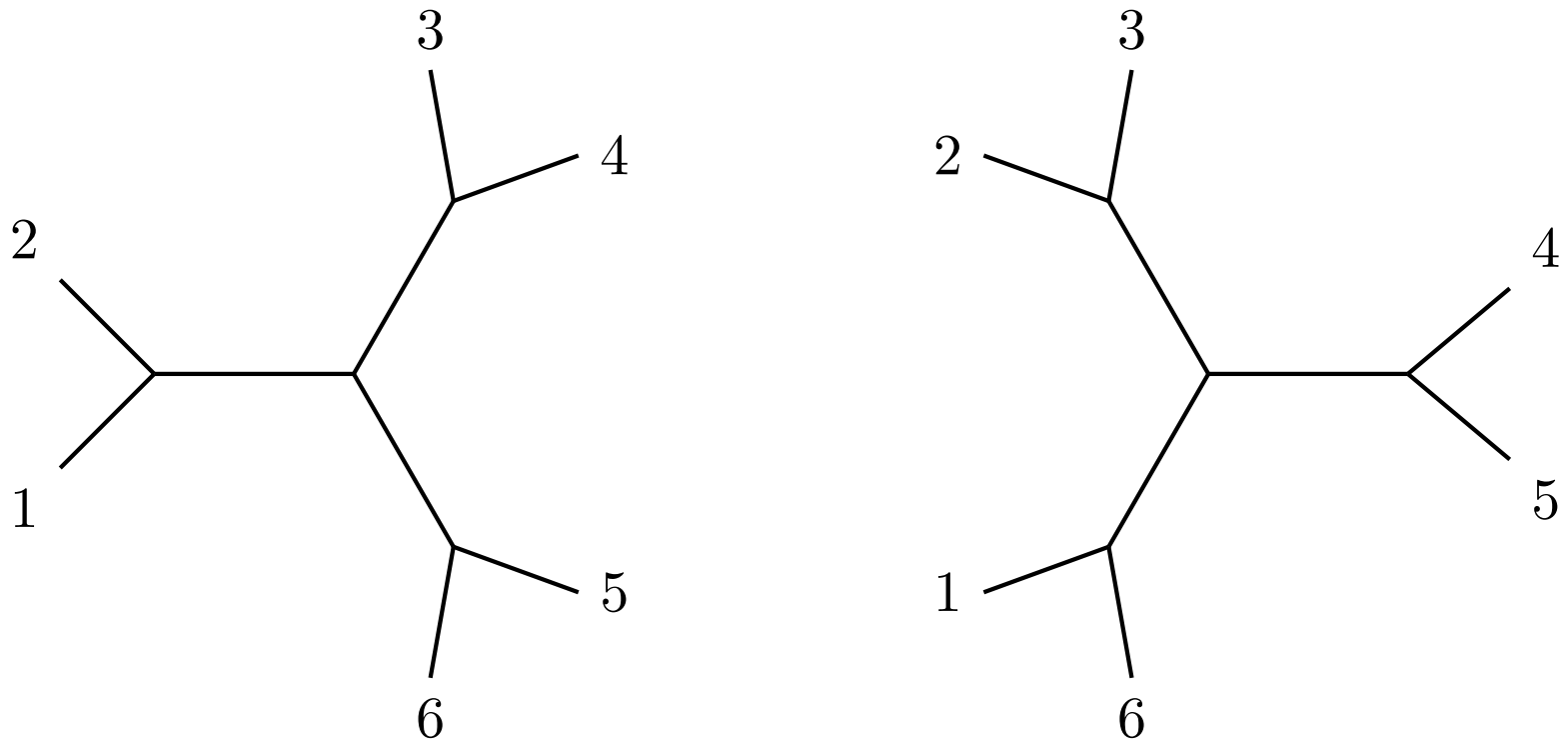
\begin{center}
\begin{tikzpicture}[scale=1.1]
  \coordinate (O) at (0,0);
  \coordinate (V1) at (180:1.2);
  \coordinate (V2) at (60:1.2);
  \coordinate (V3) at (300:1.2);
  \draw[prop] (O) -- (V1) node[midway,above=2pt,black]{};
  \draw[prop] (O) -- (V2) node[midway,left=3pt,black]{};
  \draw[prop] (O) -- (V3) node[midway,left=3pt,black]{};
  \draw[leg] (V1) -- ++(225:0.8) node[below left]{$1$};
  \draw[leg] (V1) -- ++(135:0.8) node[above left]{$2$};
  \draw[leg] (V2) -- ++(100:0.8) node[above]{$3$};
  \draw[leg] (V2) -- ++(20:0.8)  node[right]{$4$};
  \draw[leg] (V3) -- ++(340:0.8) node[right]{$5$};
  \draw[leg] (V3) -- ++(260:0.8) node[below]{$6$};
\end{tikzpicture}
\hspace{1.5cm}
\begin{tikzpicture}[scale=1.1]
  \coordinate (O) at (0,0);
  \coordinate (V1) at (120:1.2);
  \coordinate (V2) at (0:1.2);
  \coordinate (V3) at (240:1.2);
  \draw[prop] (O) -- (V1) node[midway,right=3pt,black]{};
  \draw[prop] (O) -- (V2) node[midway,below=2pt,black]{};
  \draw[prop] (O) -- (V3) node[midway,right=3pt,black]{};
  \draw[leg] (V1) -- ++(160:0.8) node[left]{$2$};
  \draw[leg] (V1) -- ++(80:0.8)  node[above]{$3$};
  \draw[leg] (V2) -- ++(40:0.8)  node[above right]{$4$};
  \draw[leg] (V2) -- ++(320:0.8) node[below right]{$5$};
  \draw[leg] (V3) -- ++(280:0.8) node[below]{$6$};
  \draw[leg] (V3) -- ++(200:0.8) node[left]{$1$};
\end{tikzpicture}
\end{center}
Getting the Grassmannian correlator for the snowflakes diagram is complicated. We get to the result following the process below,
\begin{itemize}
    \item If we try to develop a search algorithm to find a product of 3-minor GL(1,R) block, where each of the factors goes to zero at all the $12|3456$, $34|5612$ and $56|1234$ cuts, results to no such existence of solution.
    \item So, the next obvious step is to allow for more than 3 minors in the denominator, with compensating minors in the numerators, to satisfy the properties of Grassmannian correlators. Allowing for this gave us a solution.
\end{itemize}
Hence, relaxing the condition and allowing for more minors in the denominator gave,

\begin{align}
&F_{6,\text{scalar}}^{(12)-(34)-(56)}\notag\\
&=
\frac{(\bar1\,\bar2\,\bar3\,\bar4\,\bar5\,\bar6)^2}{
(\bar3\,\bar4\,\bar5\,\bar6\,4\,3)
(\bar3\,\bar4\,\bar5\,\bar6\,5\,6)
(\bar1\,\bar2\,\bar5\,\bar6\,5\,6)
\big((\bar1\,\bar2\,\bar3\,\bar4\,\bar5\,\bar6)
\big[
(\bar1\,\bar2\,\bar3\,1\,2\,3)
+
(\bar1\,\bar2\,\bar4\,1\,2\,4)
\big]
-2(\bar1\,\bar2\,\bar4\,\bar5\,\bar6\,4)
  (\bar3\,\bar4\,\bar5\,\bar6\,5\,6)\big)}.
\label{eq:snowflake1OGr}
\end{align}

\begin{align}
&F_{6,\text{scalar}}^{(23)-(45)-(61)}
\notag\\ &=
\frac{(\bar2\,\bar3\,\bar4\,\bar5\,\bar6\,\bar1)^2}{
(\bar4\,\bar5\,\bar6\,\bar1\,5\,4)
(\bar4\,\bar5\,\bar6\,\bar1\,6\,1)
(\bar2\,\bar3\,\bar6\,\bar1\,6\,1)\big((\bar2\,\bar3\,\bar4\,\bar5\,\bar6\,\bar1)
\Big[ (\bar2\,\bar3\,\bar4\,2\,3\,4) + (\bar2\,\bar3\,\bar5\,2\,3\,5)\Big]-2(\bar2\,\bar3\,\bar5\,\bar6\,\bar1\,5)(\bar4\,\bar5\,\bar6\,\bar1\,6\,1)\big)}.
\label{eq:snowflake2OGr}
\end{align}
Although the proposed snowflake expression is built from maximal minors and is rescaling invariant, it is supported only on the right branch of the Grassmannian. This fact can be clearly observed from the numerator as $(\bar1\bar2\bar3\bar4\bar5\bar6)$ is supported in the right branch and is zero in the left branch. We do expect a branch independent expression which we leave for further investigation. 

One can check that, at the cut $(12|3456)$, the first snowflake diagram produces the correct lower point correlators,
  \begin{align}
     F_{3,\text{scalar}}({1,2,s})=1, \qquad F_{5,\text{scalar}}({3,4,5,6,s}) = \frac{1}{(\bar5 \bar656s)(\bar5 \bar656\bar s)}.   
  \end{align}
Similarly, it can be checked for other cuts and also for the second snowflake diagram.

The final six point answer is given by $F_6=F_A+F_B+ F_{\rm{Snowflake}}.$
\subsection{Scalar \texorpdfstring{$n$}{n}-point caterpillars}
\label{sec:scalar-n-point-caterpillars}
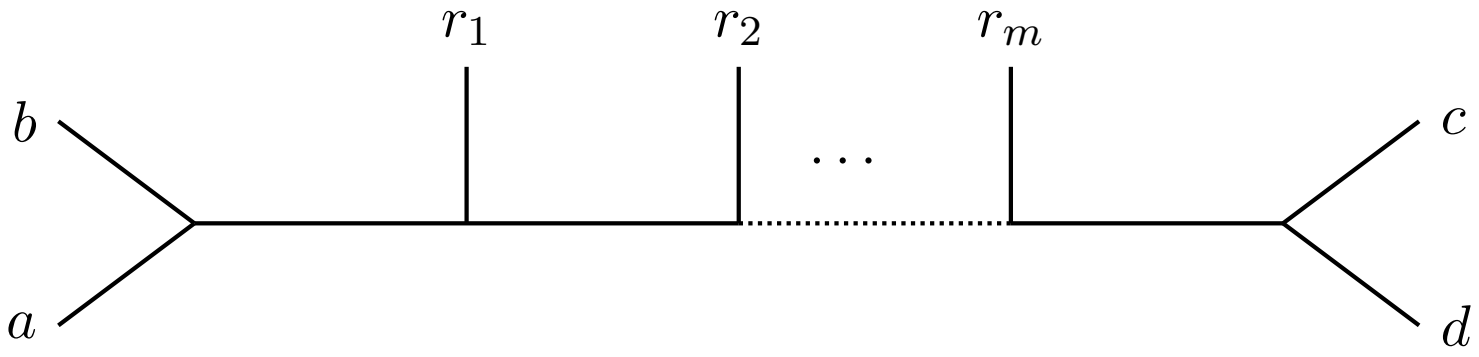
\begin{figure}[h]
  \centering
  \begin{tikzpicture}[line width=0.8pt,scale=0.9]
    \coordinate (v0) at (0,0);
    \coordinate (v1) at (2,0);
    \coordinate (v2) at (4,0);
    \coordinate (v3) at (6,0);
    \coordinate (v4) at (8,0);

    \draw (v0)--(v1)--(v2);
    \draw[densely dotted] (v2)--(v3);
    \draw (v3)--(v4);

    \draw (v0)--++(-1,0.75) node[left] {$b$};
    \draw (v0)--++(-1,-0.75) node[left] {$a$};
    \draw (v1)--++(0,1.15) node[above] {$r_1$};
    \draw (v2)--++(0,+1.15) node[above] {$r_2$};
    \draw (v3)--++(0,1.15) node[above] {$r_{m}$};
    \draw (v4)--++(1,0.75) node[right] {$c$};
    \draw (v4)--++(1,-0.75) node[right] {$d$};
    \node at (4.8,0.45) {$\cdots$};
  \end{tikzpicture}
  \caption{A type caterpillar with ordered spine $(r_1,\ldots,r_{m})$.}
  \label{fig:general-scalar-caterpillar}
\end{figure}
The four-, five-, and six-point ordered scalar caterpillar diagrams display a simple
staircase pattern for the A-type diagrams. A n-point ordered caterpillar diagram\footnote{ The number of in-equivalent color-ordered
caterpillars is
\begin{align*}
  N_n^{\mathrm{cat}}
  =
  n\,2^{\,n-5},
  \qquad n\geq5.
\end{align*}} Figure \ref{fig:general-scalar-caterpillar}, is specified by two endpoint $(ab)$, $(cd)$ and an ordered list of the single legs attached along its spine:
\begin{equation}
  \Gamma=(a,b)-r_1-\ldots-r_m-(e,f),
  \qquad m=n-4 .
  \label{eq:n-caterpillar-descriptor}
\end{equation}
Diagrammatically, the observed sequence of the A-types denominator $GL(1,\mathbb{R})$ blocks for the four, five and six point\footnote{For the 6 point caterpillar, one can write many equivalent pole structure which gives the same answer after converting to the momentum space. In eq \eqref{eq:six-scalar-Atypeseed}, we have used a particular representation of the scalar correlators, such that it is consistent with all the cuts with consistent orientation in Grothendieck residue way. For generalization of the correlator to n-point, we stick to an equivalent definition of the $D_6$ which is easily generalized.} are,
\begin{align}
  D_4^{(ab)-(ef)}
  &=(\bar a\,\bar b\,a\,b), \notag\\
  D_5^{(ab)-r_1-(ef)}
  &=(\bar a\,\bar b\,a\,b\,r_1)
    (\bar a\,\bar b\,a\,b\,\bar r_1), \notag\\
  D_6^{(ab)-r_1-r_2-(ef)}
  &=(\bar a\,\bar b\,a\,b\,r_1\,r_2)
    (\bar a\,\bar b\,a\,b\,r_1\,\bar r_1)
    (\bar a\,\bar b\,a\,b\,\bar r_1\,\bar r_2).
  \label{eq:caterpillar-low-point-pattern}
\end{align}
The $GL(1,\mathbb{R})$ representing each n-point is written as a product of $n\times n$ minors. For a given diagram, at each successive factors, one unbarred label is replaced by a barred label in a particular order from 1 to m. This observation gives the general rule,
For $k=0,\ldots,m$, define the $n\times n$ minor
\begin{equation}
  \Phi_k(\Gamma)
  =\big(
  \bar a\,\bar b\,a\,b\,
  r_1\cdots r_{m-k}\,
  \bar r_1\cdots\bar r_k
  \big),
  \qquad m=n-4.
  \label{eq:general-caterpillar-minor}
\end{equation}
The Grassmannian $GL(1,\mathbb{R})$ block, representing each of the A-type ordered n-point caterpillar scalar diagram ($\Gamma$) is given by,
\begin{equation}
  \boxed{
  \qquad
  F_{\Gamma,\text{scalar}}^{(n)}(C)
  =
  \frac{1}{D_\Gamma^{(n)}},~ \text{where}~~ D_\Gamma^{(n)}
  =
  \prod_{k=0}^{n-4}\Phi_k(\Gamma).
  }
  \label{eq:general-scalar-caterpillar}
\end{equation}



\subsection{Grassmannian to momentum space}
In this section we convert the scalar Grassmanian correlators to momentum space. In general it is very tedious and challenging task but we show that for the scalar case we can do this exercise very cleanly. For the 5 point function we need to perform three Grassmannian integrations as compared to four point where only one integration had to be done \cite{Arundine:2026cg}. For six points, we have to perform 6 Grassmannian integrations.  

We use complex analysis to perform the integration by making contour choices. In general for 5 and higher point functions, there will be complex roots and branch cuts. However, for the scalar case we show that if we employ the rule that we are going to only include the simple poles without introducing any branch cuts in Grassmannian variables, the momentum space results comes out to be correct. Before doing the Grassmannian integrals, one can use the $\tau$ parametrization of the Grassmannian variables as discussed below, see \cite{Arundine:2026cg, Arkani-Hamed:2009ljj} for four point analogue.

\subsubsection{Tau parametrization for the 5 and 6 point function}
\paragraph{5 point:}
On the right branch, write \(C_5=(I_5\mid -c)\), with \(c_{ji}=-c_{ij}\), orthogonality is automatic, and the cell is parameterized by the ten independent entries
\begin{equation}
 \{c_{12},c_{13},c_{14},c_{15},c_{23},
   c_{24},c_{25},c_{34},c_{35},c_{45}\}.
\end{equation}
The Grassmannian constraint \eqref{eq:general-cosmological-grassmannian},  \(C_5\cdot\Lambda=0\) contain 10 scalar conditions. The number of independent $c_{ij}$ integrals left after doing the Grassmannian integral \cite{Arundine:2026cg} is \large{$\frac{(n-2)(n-3)}{2}$}, which for five points gives 3 and six point gives 6.  
One can ask whether can we find a parametrization that trivializes the constraint equation. For 5-point, the constraint equation is given by, 
\begin{align}
    C_5\cdot\Lambda &=0 \notag \\ \implies \lambda_i &= c_{ij}\bar\lambda_j.
\end{align}
  A general right-branch solution, that trivializes\footnote{One can show it from using the momentum conservation and spinor helicity identities.} the above constraint is 
\begin{equation}\label{eq:taupararightbr}
 c_{ij}(\tau)
 =
 \frac{\langle ij\rangle}{E}
 +\frac12\epsilon_{ijklm}\tau_k
  \langle\bar l\bar m\rangle,
\end{equation}
where $E=\sum_{a=1}^{5}k_a$, $\epsilon$ is the 5-point levicivita symbol. Although the above equation contains five \(\tau_i\), it can be checked to be invariant under 2-parameter $(\alpha_{\dot a})$ gauge transformations,
\begin{equation}
\tau_i\longrightarrow\tau_i+\alpha_{\dot a}\bar\lambda_i^{\dot a},
 \qquad \dot a=1,2.
\end{equation}
The Schouten identity makes these two directions invisible in \(c_{ij}\).
Hence the five $\tau$ parameters contain \(5-2=3\) physical variables.

On the patch \(\langle\bar4\bar5\rangle\neq0\), the gauge redundancy may be fixed by
\(\tau_4=\tau_5=0\). With this choice of $\tau$ parametrization, the Grassmannian integrals finally take the form,
\begin{equation}\label{eq:5pointtauintegral}
\psi_5(\Lambda)=\int dC~ \delta(C_5\cdot\Lambda) F(C_5)=J_{5,R}\,\delta^3(\sum_{i=1}^5 \mathbf{p}_i)
\int\dd\tau_1\,\dd\tau_2\,\dd\tau_3 F(C_5(\tau)),
\end{equation}
where we do the first 7 integrals out of 10 Grassmannian elements, using the $\delta$ function constraints. We do get the 3-d momentum conserving delta function along with a factor ${1}/{\langle\bar1\bar2\rangle^2}$. Now, we switch to the $\tau$ parametrization, from the c-variables leading to Jacobian $\langle\bar1\bar2\rangle^2 \langle\bar4\bar5\rangle$. Finally, leading to the Jacobian, $J_{5,R}=\langle\bar4\bar5\rangle$
which gives
\begin{equation}\label{eq:5pointtauintegral-1}
\psi_5(\Lambda)=\int dC~ \delta(C_5\cdot\Lambda) F(C_5)=\langle\bar4\bar5\rangle\,\delta^3(\sum_{i=1}^5 \mathbf{p}_i)
\int\dd\tau_1\,\dd\tau_2\,\dd\tau_3 F(C_5(\tau)),
\end{equation}

Similarly, the $\tau$ parametrization in the left branch is:
\begin{equation}\label{eq:tauparaleftbr}
 c_{ij}(\tau)
 =
 \frac{\langle\bar i\bar j\rangle}{E}
+\frac12\epsilon_{ijklm}\tau_k\langle lm\rangle,
 \qquad \text{with}~
 J_{5,L}=\langle45\rangle.
\end{equation}
\paragraph{6-point:} One can obtain the $\tau$ parametrization for the 6 point, in the right branch $C_6=\{I_6 | -c_6\}$, with $c_{ji}=-c_{ij}$, 
     \begin{equation}\label{eq:taupara6}
 c_{ij}(\tau)
 =
 \frac{\langle i j\rangle}{E}
+\frac14\epsilon_{ijklmn}\tau_{kl}\langle\bar m\bar n\rangle,
 \qquad \text{with Jacobian}~
 J_{6,R}=\langle\bar5\bar6\rangle^3.
\end{equation}
 $\tau_{kl}$ is a $6\times6$ antisymmetric matrix, with gauge redundancy, 
  \begin{align}
      \tau_{kl}\xrightarrow{} \tau_{kl} + \alpha_k^{\dot a}\lambda_{l, \dot a} -\alpha_l^{\dot a}\lambda_{k, \dot a},
  \end{align}
with $\alpha_l^{\dot a}$ themselves posses a 3-parameter redundancy, 
    \begin{align}
        \alpha_l^{\dot a}\xrightarrow[]{}\alpha_l^{\dot a}+S^{\dot a \dot b} \bar\lambda_{l\dot b}.
    \end{align}
So, the total number of $\tau$ parameters are 15 - 9 = 6. We can gauge fix 9 of the parameters, to set $\tau_{ij}=0, \forall~ i,j \neq\{1,2,3,4\}$. 

In the rest of this section we evaluate the $\tau_i$ integration explicitly. These $\tau_i$ integrals may be performed sequentially by considering each as a single complex-plane contour integral. The idea is to do one complex integral at a time, with enclosing a single simple pole and avoid any closure of poles, which introduces branch cuts in the next $\tau$ plane integration. The details of this calculation has been done for 5 point and 6 point scalar in the Appendix \ref{sec:scalar-momentum-space-direct-tau-integral}. However, we show below that a more efficient computation based on the Grothendieck residue yields the final result without the complicated intermediate steps given in Appendix \ref{sec:scalar-momentum-space-direct-tau-integral}.
\subsubsection{5-point and 6-point scalar to Momentum-space using the Grothendieck Residue}
\label{sec:scalar-momentum-space-summary2}
\paragraph{\large{5 point:}} We now apply the $\tau$ parametrization to the scalar exchange term associated with the ($D_{12}$) channel eq \eqref{eq:scalarD12uplift}. So, the Grassmannian integral \eqref{eq:5pointtauintegral-1} for scalar 5 point representing Figure \eqref{fig:scalar5point-12-45-exchange} is given by,
\begin{equation}\label{eq:5pointscalartauint}
 \psi_5^{(12)}(\Lambda) = \delta^3(\sum_{i=1}^5 \mathbf{p}_i) \oint_{\Gamma}
 {\dd\tau_1\,\dd\tau_2\,\dd\tau_3}\,
 \frac{\langle\bar4\bar5\rangle}
 {D_{12}(c(\tau))}.
\end{equation}
$\Gamma$ is the contour choice in the three dimensional tau plane. The entries of c($\tau$) are those in eq \eqref{eq:taupararightbr}. Consequently,
$D_{12}(c(\tau))$ is a polynomial in the three  integration
variables. The integral is most efficiently evaluated as Grothendieck residue, see Appendix \ref{app:Grothendieck} for a discussion. To evaluate that, we need to find the  intersections of the hypersurfaces. The hypersurfaces in question are defined by the vanishing of the denominators appearing in the integrand, and hence are the loci of its poles. Since, $D_{12}$ = $\phi_1^{(12)}(\tau)\phi_2^{(12)}(\tau),$ it represents two hypersurfaces in the $\tau_i$ plane. We first take the Grothendieck residue of the intersection of two surfaces about a line $(\tau_1^*(\tau_3),\tau_2^*(\tau_3))$ and then do the remaining $\tau_3$ integral by a residue integral,
\begin{align}
 \psi_5^{(12)}(\Lambda) &= \oint d\tau_3 \oint_{|\phi_1^{(12)}|=\epsilon_1,|\phi_2^{(12)}|=\epsilon_2}{\dd\tau_1\,\dd\tau_2}\,
 \frac{\langle\bar4\bar5\rangle}
 {\phi_1^{(12)}(\tau_i)\phi_2^{(12)}(\tau_i)}\notag \\
 &= \oint d\tau_3
 \frac{\langle\bar4\bar5\rangle}
{Det[\frac{\partial(\phi_1^{(12)},\phi_2^{(12)})}{\partial(\tau_1,\tau_2)}]}\bigg|_{\tau_1=\tau_1^*(\tau_3),\tau_2=\tau_2^*(\tau_3)} \notag \\
& = \frac{-1}{4p_{12}p_{45}}.
\end{align}
In stepping from first line to second we used the definition of the Grothendieck residue \eqref{eq:grothendieckresnz} about the line of intersection of the two surfaces and second line to third line is obtained by enclosing one of the poles in the $\tau_3$ plane.

Similarly, after doing the $c_{ij}$ integrals, eq \eqref{eq:scalar5poinuplift} gives 
   \begin{align}
    \boxed{\psi_5^{OOOOO}= \frac{-1}{4}\bigg(\frac{1}{p_{12}p_{45}}+\frac{1}{p_{23}p_{51}}+\frac{1}{p_{34}p_{12}}+\frac{1}{p_{45}p_{23}}+\frac{1}{p_{51}p_{34}}\bigg) \delta^{3}(\sum_{i=1}^{5} \vec{p}_{i})}.
   \end{align}

\paragraph{\large{6-point:}} Here we perform the $\tau$ integrals for the 6-point snowflake diagram \eqref{eq:snowflake2OGr} and similarly can be performed for the caterpillars diagrams. The Grassmannian integral in the $\tau$ variables using eq \eqref{eq:taupara6} is given by,
    \begin{align}
        \int dC~ \delta(C_6\cdot\Lambda) F_{6,\phi}^{(12)-3-4-(56)}(C_6)=  \delta^3(\sum_{i=1}^6 \mathbf p_i)\oint_{\Gamma} \tau_{12}\tau_{13}\tau_{14}\tau_{23}\tau_{24}\tau_{34} \langle\bar5\bar6 \rangle^3F_{6,\phi}^{(12)-(34)-(56)}(\tau_{ij}).
    \end{align}
The procedure of doing the integral is same as the 5-point. So, we do first the three integrals around the intersection $\{\tau^*_{13},\tau^*_{14},\tau^*_{34}\}$ of three hypersurfaces. Next, we do the two integrals about the intersection $\{\tau^*_{23},\tau^*_{24}\}$ of two hypersurfaces and the last integral $\{\tau_{12}^*\}$ is done by simple pole residue calculation. Hence, the integrals are done by,
\begin{align}
    \tilde\psi_6^{(12)-(34)-(56)}(\Lambda)&=\oint d\tau_{12}d\tau_{23}d\tau_{24}\oint_{|\phi_1|=\epsilon_1,|\phi_2|=\epsilon_2,|\phi_3|=\epsilon_3} d\tau_{13}d\tau_{14}d\tau_{34} \frac{\langle\bar5\bar6\rangle^3}{\phi_1(\tau)\phi_2(\tau)\phi_3(\tau)\phi_4(\tau)} \notag \\
    &=\oint d\tau_{12}d\tau_{23}d\tau_{24} {(-1)^3\langle\bar5\bar6\rangle^3}/\bigg({\text{Det}\bigg[\frac{\partial(\phi_1,\phi_2,\phi_3)}{\partial(\tau_{13},\tau_{14},\tau_{34})}\bigg]\phi_4(\tau_i)}\bigg)\bigg|_{\tau_{13}=\tau_{13}^*,\tau_{14}=\tau_{14}^*,\tau_{34}=\tau_{34}^*} \notag \\
&=\oint d\tau_{12}\oint_{|\gamma_1|=\epsilon_1,|\gamma_3|=\epsilon_3}d\tau_{23}d\tau_{24} \frac{\langle\bar5\bar6\rangle^3}{\gamma_1(\tau) \gamma_2(\tau) \gamma_3(\tau) \gamma_4(\tau)} \notag \\
&=\oint d\tau_{12} {(-1)^2\langle\bar5\bar6\rangle^3}/\bigg({\text{Det}\bigg[\frac{\partial(\gamma_1,\gamma_3)}{\partial(\tau_{23},\tau_{24})}\bigg] \gamma_2(\tau) \gamma_4(\tau)\bigg)} \bigg|_{\tau_{23}=\tau_{23}^*,\tau_{24}=\tau_{24}^*} \notag \\
&=\oint d\tau_{12} \frac{(-1)\langle\bar5\bar6\rangle^3}{g_1(\tau_{12}) g_2(\tau_{12}) g_3(\tau_{12})} = \frac{-1}{8 p_{12} p_{34} p_{56}}.
\end{align}
The last $\tau_{12}$ has been performed by enclosing one of the poles of the quadratic polynomial $g_1(\tau_{12})$ and the other polynomials $g_2$ and $g_3$ are of quartic order. After doing the integral and simplifying the expression using the spinor helicity identities gave $\frac{-1}{8 p_{12}p_{34}p_{56}}.$

Similarly, the full scalar 6 point correlator after doing the $\tau$ parameter integrals of the Grassmannian correlator of Caterpillar A-type \eqref{eq:A-type6Ogr}, B-type \eqref{eq:B-type6Ogr} and snowflakes \eqref{eq:snowflake1OGr}, \eqref{eq:snowflake2OGr}, gives- 
\begin{align}
    \psi_6^{OOOOOO} = &-\frac{1}{8}\bigg(\frac{1}{p_{12} p_{56} p_{123}}+\frac{1}{p_{16} p_{45}p_{126}}+\frac{1}{p_{34} p_{56}p_{156}}+\frac{1}{p_{23} p_{45}p_{456}}+\frac{1}{p_{12} p_{34}p_{126}}+\frac{1}{p_{16} p_{23}p_{156}}  \bigg) \notag \\
    &-\frac{1}{8}\bigg(\frac{1}{p_{12} p_{45} p_{126}}+\frac{1}{p_{16} p_{34}p_{156}}+\frac{1}{p_{23} p_{56}p_{123}}+\frac{1}{p_{12} p_{45}p_{123}}+\frac{1}{p_{16} p_{34}p_{126}}+\frac{1}{p_{23} p_{56}p_{156}}  \bigg) \notag \\
    &-\frac{1}{8}\bigg(\frac{1}{p_{12} p_{34}p_{56}}+\frac{1}{p_{23} p_{45}p_{16}}\bigg).
\end{align}
For the momentum-space wavefunction coefficients of conformally coupled $\phi^3$ theory, whose singularities are organized by cosmological polytopes and the cosmological cutting rules, see~\cite{Arkani-Hamed:2017fdk,Benincasa:2022gtd,Melville:2021lst}. We believe that the similar process of the $\tau$ integrals has to be followed to get any of the scalar n-point correlators. 
\subsection{Action of Casimir on the scalar 5 point}
  We show that the five-point scalar correlator is a homogeneous solution of the quadratic Casimir equation. The general structure of the quadratic Casimir \cite{Arundine:2026myr} at the $(12|345)$ cut, exchanging an operator $O_{\Delta,J}$ in the Grassmannian is given by,
  \begin{align}
      [-\mathcal C_{12}^{(5)} + (\Delta(3-\Delta)-J(J+1))] F_{5,(12)}^{\Delta,J}(C) = F^J_{5,c}(C),
  \end{align}
where, $\mathcal{C}_{12}^{(5)}$ is given in Appendix \ref{app:Caismir}, eq \eqref{eq:C12-general-n} for n=5.
$\Delta, J$ are the scaling dimension and spin of the exchange operator, and $F_{5,c}^J$ is the 5 point correlator involving the contact interaction.

The action of the LHS of the above equation on the scalar 5 point correlator with the 12 exchange is given by,
\begin{align}
  [-\mathcal C_{12} + 2] \frac{1}{D_{12}}=0, ~\text{and}~[-\mathcal C_{12} + 2]\frac{1}{D_{34}}=0 
\end{align}
for $\Delta=1, J=0$, the result is  zero, which confirms that it is the correct uplift, representing the correct diagrams with 12 exchange channels and has homogeneous support for the Casimir equation i.e. the contact term in the the RHS is absent.




\section{Spinning Five Points}\label{sec:spinning5points}
In the previous section, we used the scalar correlators to find the
exchange poles in the five-point Grassmannian. We now use the same
poles to construct the five-gluon correlator. The new part is to find
the numerator by gluing the three- and four-point gluon correlators
and summing over the helicity of the exchanged gluon.

We first use the reduced four-point correlator as the input and then
repeat the construction with the KK four-point correlator. The KK
result leads to an auxiliary potential, which we also use to construct
candidates for the graviton and spin-$s$ numerators.

\subsection{Reduced Gluon Correlator}\label{5-gluon}
\newcommand{\gluonfigwidth}{0.58\textwidth}

\begin{figure}[ht]
\centering

\resizebox{\gluonfigwidth}{!}{%
\begin{tikzpicture}[
    gluon/.style={
        thick,
        decorate,
        decoration={
            coil,
            amplitude=2.1pt,
            segment length=4.2pt
        }
    },
    vertex/.style={
        circle,
        fill=black,
        inner sep=1.6pt
    }
]

\coordinate (vL) at (0,0);
\coordinate (vM) at (2.1,0);
\coordinate (vR) at (4.2,0);

\coordinate (p1) at (-1.15,-1.25);
\coordinate (p2) at (-1.15, 1.25);
\coordinate (p3) at ( 2.10, 1.55);
\coordinate (p4) at ( 5.35, 1.25);
\coordinate (p5) at ( 5.35,-1.25);

\draw[gluon] (p1) -- (vL);
\draw[gluon] (p2) -- (vL);
\draw[gluon] (p3) -- (vM);
\draw[gluon] (vR) -- (p4);
\draw[gluon] (vR) -- (p5);

\draw[gluon] (vL) -- (vM);
\draw[gluon] (vM) -- (vR);

\node[vertex] at (vL) {};
\node[vertex] at (vM) {};
\node[vertex] at (vR) {};

\node[left=4pt]  at (p1) {$J^-_{1}$};
\node[left=4pt]  at (p2) {$J^+_{2}$};
\node[above=4pt] at (p3) {$J^-_{3}$};
\node[right=4pt] at (p4) {$J^+_{4}$};
\node[right=4pt] at (p5) {$J^-_{5}$};

\end{tikzpicture}%
}

\caption{A five-gluon contribution with helicity configuration
$J^-_1J^+_2J^-_3J^+_4J^-_5$.}
\label{fig:five-gluon-exchange}
\end{figure}
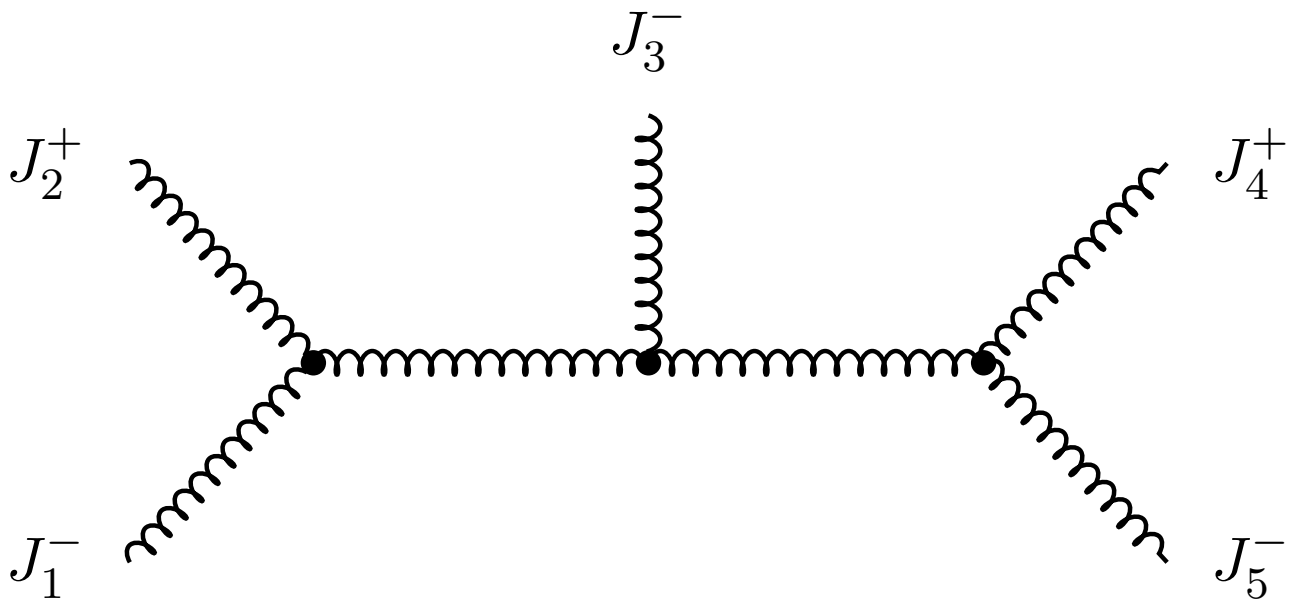

We construct the color-ordered component $J^-_1J^+_2J^-_3J^+_4J^-_5$ with $(12|345)$ gluing, with right-right gluing \footnote{Here one can choose one type of gluing out of right-right, right-left, left-right or left-left, depending on the external helicity. Choosing any type of gluing will lead to same gluon correlator expression. Also note that, we should follow the same ordering for the lower point correlators as that of the gluing or it may result in ambiguities of sign difference in the cuts of the full correlator.} which covers two of the diagrams, of which our focus is the one shown in the Figure \ref{fig:five-gluon-exchange}. There is another diagram with the S-channel at the cut.

The lower point gluon correlators in Grassmannian required for gluing are given by,
\begin{equation}
  F_{3,gluon}(1^-,2^+,s^-) = \frac{(1\,\bar2\,s)^2}
  {(1\,\bar1\,2)(\bar2\,s\,\bar s)},
  \qquad
  F_{3,gluon}(1^-,2^+,s^+) =\frac{(1\,\bar2\,\bar s)^2}
  {(1\,\bar1\,2)(\bar2\,s\,\bar s)} ,
\end{equation}
and
\begin{equation}
  F_{4,gluon}(3^-,4^+,5^-,s^\pm) = \frac{H_{4,\pm}^2}
  {(S+T+U)(S+T-U)}
  \left(\frac{1}{T}
  \right),
\end{equation}
where,
\begin{equation}
  H_{4,+}=(3~\bar4~ 5~ \bar s),~ H_{4,-}=(3~\bar4~ 5~ s),~ S=(\bar3\,\bar4\,3\,4),~
  T=(\bar3\,\bar s\,3\,s),
  ~ U=(\bar3\,\bar5\,3\,5).
\end{equation}
Hence, the gluon five point at the factorization cut is given by,
\begin{align}
    F_5^{g,-+-+-}\bigg|_{\mu=0,\nu=0}& = J\big( F_3^g(1^-,2^+,s^-) F_4^g(3^-,4^+,5^-, s^{+}) +F_3^g(1^-,2^+,s^+) F_4^g(3^-,4^+,5^-, s^{-})\big)\notag \\
    &= J\bigg(\frac{(1\,\bar2\,s)^2}
  {(1\,\bar1\,2)(\bar2\,s\,\bar s)} \frac{(3\bar45\bar s)^2}{[(\bar5\bar s5s)+(\bar3\bar s3s)+(\bar4\bar s4s)][(\bar5\bar s5s)+(\bar3\bar s3s)-(\bar4\bar s4s)](\bar3\bar s3 s)} \notag \\ &~~~+ \frac{(1\,\bar2\,\bar s)^2}
  {(1\,\bar1\,2)(\bar2\,s\,\bar s)} \frac{(3\bar45 s)^2}{[(\bar5\bar s5s)+(\bar3\bar s3s)+(\bar4\bar s4s)][(\bar5\bar s5s)+(\bar3\bar s3s)-(\bar4\bar s4s)](\bar3\bar s3 s)} \bigg) \notag \\
  &= \frac{J}{(\bar3 \bar s3s)} \frac{(1\bar2 3 \bar4 5)^2}{[(1\bar12\bar55)+(1\bar12\bar33)+(1\bar12\bar44)][(1\bar1\bar2\bar55)+(1\bar1\bar2\bar33)-(1\bar1\bar2\bar44)]}\bigg|_{\mu=0,\nu=0} \notag \\
  &= \frac{J}{(\bar3 \bar s3s)} \frac{(1\bar23\bar45)^2}{4(1 2 3 \bar2 5)(\bar1 \bar2 \bar3 2 \bar5)}\bigg|_{\mu=0,\nu=0}
\end{align}
Note that the second term with the exchange of helicity +- is zero because of the gluing of the matrices of the right-right branches of Grassmannian. The identities used to uplift in the above expression 
, 
\begin{align}
    (1\bar2s)(3\bar45\bar s)|_{\mu=0,\nu=0} &= (1\bar23\bar45), \notag \\
    (1 \bar1 2)[(\bar5\bar s5s)+(\bar3\bar s3s)+(\bar4\bar s4s)]|_{\mu=0,\nu=0} &= (1\bar12\bar55)+(1\bar12\bar33)+(1\bar12\bar44), \notag \\
    (\bar2 s \bar s)[(\bar5\bar s5s)+(\bar3\bar s3s)-(\bar4\bar s4s)]|_{\mu=0,\nu=0}&= (1\bar1\bar2\bar55)+(1\bar1\bar2\bar33)-(1\bar1\bar2\bar44), \notag \\
    ((1\bar1\bar2\bar55)+(1\bar1\bar2\bar33)+(1\bar1\bar2\bar44))~~~~~~~~~~& \notag \\ ((1\bar12\bar55)+(1\bar12\bar33)-(1\bar12\bar44))|_{\mu=0,\nu=0} &= 4 (123\bar25)(\bar1\bar2\bar32\bar5).
\end{align}
It is very interesting that the above factorized correlator contains the same factor of $\frac{J}{(\bar 3 \bar s 3 s)}$ as in the case of the scalar five point eq \eqref{eq:Factorised5pointscalarD12}. So the guess for the uplift of the gluon correlator away from the factorization, for the Figure \ref{fig:five-gluon-exchange} is,
    \begin{align}
        \boxed{F_{5,g}^{(12,T),-+-+-} = \frac{1}{D_{12}} \frac{(1\bar23\bar45)^2}{4 W_{24}},}
    \end{align}
where, $D_{12} = (\bar1\bar2123) (\bar1\bar212\bar3)$, $W_{24} = (123\bar25)(\bar1\bar2\bar32\bar5)$. 


The other diagrams are obtained by applying the same approach to gluing and uplifting at different cuts of the exchange channels and then rewriting the answer in the common five-point chart:
\begin{equation}\label{eq:Grassgluon5point}
  F_{5,g}^{-+-+-}=
  \frac{(1\bar23\bar45)^2}{4}
  \bigg(\frac{1}{D_{12} W_{24}}+\frac{1}{D_{23} W_{35}}+\frac{1}{D_{34} W_{41}}+\frac{1}{D_{45} W_{52}}+\frac{1}{D_{51} W_{13}}  \bigg),
\end{equation}
where, 
\begin{align}\label{eq:DEAdef}
    &D_{i,i+1}&&=
(\bar i\,\overline{i+1}\,i\,i+1\,i{+}2)
(\bar i\,\overline{i+1}\,i\,i+1\,\overline{i{+}2})\notag \\
&W_{i+1,i+3}
&&=(i\,i+1\,i+2\,\overline{i+1}\,i+4)\,
   (\bar i\,\overline{i+1}\,\overline{i+2}\,i+1\,\overline{i+4}).
\end{align}
The gluon correlator eq \eqref{eq:Grassgluon5point}, is represented in terms of $5\times5$ minors, but this might not be the complete uplift. So, we can extend the above obtained expression to produce the correct flat space limit. The gluon correlator with demanding the correct flat space limit is given by,
  \begin{align}\label{eq:5-gluongrassflatextended}
      \boxed{F_{5,gluon}^{-+-+-} = \frac{(1\bar23\bar45)^2}{20} \sum_{i=1}^{5}
\frac{1}{D_{i,i+1}}
\left(
\frac{3}{W_{i+1,i+3}}
+\frac{2~W_{i,i+4}}{W_{i,i+3}\,W_{i+1,i+4}}
\right),}
  \end{align}
where definitions of the $D$, $W$ are given in eq \eqref{eq:Grassgluon5point}. The extra term added for a particular exchange pole, gives the same product of lower point correlators at the cut as that of the first term. The relative factor of 3 and 2 in the two terms is a requirement for the correct flat space limit. 

{Note that the final gluon correlator obtained above can be shown to be consistent with all other cuts, giving the correct lower point correlators. The helicity flipping for the gluon 5 point correlator works by just flipping the helicity minor and not flipping the GL(1,R) blocks, which is shown to be consistent with all possible cuts. Refer to Appendix \ref{app:helicity flippingandfactorization} for more details of these checks.}

Now we show the flat space limit of the gluon correlator, directly doing the $\tau$ integrals, by enclosing the poles in the $\tau$ plane. We also have checked the flat space limit directly in Grassmannian with the details discussed in Appendix \ref{app:gluonflatcheck}.
\paragraph{\large{Flat space limit by $\tau$ plane integral:}} The coefficient of the leading total-energy singularity of a wavefunction coefficient is the corresponding flat-space amplitude~\cite{Maldacena:2011nz,Raju:2012zr}. Here we take out the flat space limit by enclosing the $\tau_i=0$ in \eqref{eq:5pointtauintegral} similar to the case done for the 4 point correlator \cite{Arundine:2026cg}. We use the left-branch \(\tau\) parametrization in \eqref{eq:tauparaleftbr}, since the five-point gluon correlator in \eqref{eq:5-gluongrassflatextended} with helicity configuration \((- + - + -)\) is supported on this branch. Since, the expression for the gluon 5 point correlator in $\tau$-plane is multi-variable function, we look for the three hypersurfaces whose intersection is $\tau_i=0$, which will ensure the existence of flat space limit. Let us consider the $D_{12}$ pole of the gluon correlator \eqref{eq:5-gluongrassflatextended}, with the left branch tau parametrization \eqref{eq:tauparaleftbr}. With the definitions,
\begin{align} D_{12}(\tau) = \phi_1^{(12)}(\tau)\phi_2^{(12)}(\tau),~ W_{24}(\tau)= E_{12}(\tau) F_{12}(\tau)~ \text{and}~ \chi_{12}(\tau) = ({W_{24}W_{15}})/({W_{14}W_{25}}),
\end{align}
the first term in \eqref{eq:5-gluongrassflatextended} looks like,
\begin{align}
    \frac{H_5^2(3+2~\chi_{12}(\tau))}{\phi_{1}^{(12)}(\tau)\phi_{2}^{(12)}(\tau) \mathbb E_{12}(\tau) \mathbb F_{12}(\tau)}.
\end{align}
After simplifying using spinor identities, we find $\mathbb E_{12}$, $\mathbb F_{12}$ and $\phi_2^{(12)}$ can be written respectively as,
\begin{align}\label{tausur}
   \mathbb E_{12}(\tau)= \Sigma^{(12)}_1&= a_1 \tau_1 +a_2 \tau_2 + a_3 \tau_3, \notag \\
    \mathbb F_{12}(\tau)=\Sigma^{(12)}_2&= b_1 \tau_1 +b_2 \tau_2 + b_3 \tau_3+b_4 \tau_1\tau_2+b_5 \tau_2\tau_3+b_6 \tau_1\tau_3 + b_7 \tau_2^2, \notag \\
    \mathbb \phi_{2}^{(12)}(\tau)=\Sigma^{(12)}_3&= c_1 \tau_1 +c_2 \tau_2 + c_3 \tau_3+c_4 \tau_1\tau_2+c_5 \tau_2\tau_3+c_6 \tau_1\tau_3 + c_7 \tau_1^2,
\end{align}
where, $a_i$, $b_i$ and $c_i$ are functions of spinor brackets which are quite straightforward to obtain but very cumbersome. It is interesting to note that $\phi_1^{12}(\tau)$ does not have a zero \footnote{$\phi_1^{(12)}(\tau)$= $d_1 +d_2 \tau_1+d_3 \tau_2 + d_4 \tau_3+d_5 \tau_3^2+d_6 \tau_1 \tau_3 +d_7 \tau_2 \tau_3$, where $d_i$ has non-trivial dependence on spinor brackets. At $\tau_i$=0, $\phi_1^{(12)}(0)= d_1= -\langle\bar1\bar5 \rangle \langle\bar2\bar4 \rangle +\langle\bar1\bar4 \rangle \langle\bar2\bar5 \rangle$.    } at $\tau_i=0.$ The eq \eqref{tausur} indicates that the $\Sigma_i$ surfaces are homogeneous polynomial in $\tau_i$ and hence has a intersection point at $\tau_i=0$. A similar story holds for four other pole terms $D_{ij}$ in \eqref{eq:5pointtauintegral} for five gluon correlator. So, Grothendieck residue \footnote{Note that it is very important to stick to the same ordering of choosing the hypersurfaces from all the five terms of the gluon, so that the orientation of enclosing the origin is same and we don't pick up any relative sign between each terms. So, the orientation is fixed by choosing the surface $\Sigma_1^{(ij)},\Sigma_2^{(ij)}$ and $\Sigma_3^{(ij)}$ from $\mathbb E_{ij}, \mathbb F_{ij}$ and $\phi_{2}^{(ij)}$ respectively for all the terms. }\eqref{eq:grothendieckresnz} of the full gluon correlator \eqref{eq:5-gluongrassflatextended} about the origin is given by eq \eqref{eq:5pointtauintegral} with $J_{5,L}= \langle 45\rangle$, 
\begin{align}
    \psi_{5,gluon}^{-+-+-}|_{\tau=0} &= \oint_{\tau_i=0} d\tau_1d\tau_2d\tau_3 ~\langle45\rangle ~F_{5,\text{gluon}}^{-+-+-}(\tau) \notag \\ &= (-1)^3\frac{\langle45\rangle}{20}\sum_{\{ij\}\in cyclic} \bigg(\frac{H_5(\tau)^2 (3+2 \chi_{ij}(\tau))}{\phi_1^{(ij)}(\tau)Det[\frac{\partial(\Sigma^{(ij)}_1,\Sigma^{(ij)}_2,\Sigma^{(ij)}_3)}{\partial(\tau_1,\tau_2,\tau_3)}]}\bigg)\bigg|_{\tau_1=0,\tau_2=0,\tau_3=0} \notag\\&= \frac{E^3 \langle45\rangle \langle\bar2\bar4\rangle^3 (2 \langle\bar2\bar5\rangle\langle\bar3\bar4\rangle+3\langle\bar2\bar4\rangle\langle\bar3\bar5\rangle)}{20 \langle\bar2 \bar5\rangle\langle\bar3\bar5\rangle \cdots\cdots \#} + \text{4 terms}     \notag \\
    &= \frac{1}{4 E} \frac{\langle\bar2\bar4\rangle^4}{\langle\bar1\bar2\rangle \langle\bar2\bar3\rangle \langle\bar3\bar4\rangle \langle\bar4\bar5\rangle \langle\bar5\bar1\rangle},
\end{align}
    where, $\#$ represents very long complicated spinor brackets expressions. However $\chi_{ij}(\tau)$ is defined as the ratio of minors, which introduces $\tau$ dependent factors in the denominator but it doesn't contribute to intersection at $\tau=0$. After evaluating the residue about $\tau=0$, it gives a very complicated  expression in terms of the spinor brackets, which on simplification using the spinor helicity identities gives the leading singularity in E. So with the flat space limit, $E\xrightarrow{}0$,
\begin{align}
   E~ \psi_{5,gluon}^{-+-+-}|_{E\xrightarrow{}0} = \frac{1}{4}\frac{[\bar2\bar4]^4}{[\bar1\bar2] [\bar2\bar3] [\bar3\bar4] [\bar4\bar5] [\bar5\bar1]}.
\end{align}
This matches the Parke--Taylor formula for the five-gluon amplitude~\cite{Parke:1986gb}.

\subsection{$\mathrm{Disc}_{135}$ Gluon Correlator}
\label{sec:five-gluon-reduced-disc135}

We now repeat the construction of Section~\ref{5-gluon} with a different four-point input. With $\Sigma=S+T+U$ and $\Delta_I=\Sigma-2I$ $(I=S,T,U)$, the reduced and the KK-consistent four-gluon correlators of \cite{Arundine:2026cg} are
\begin{align}
F_{4,g}^{\mathrm{reduced}}
&= \frac{4H_4^2}{\Sigma}
   \left(\frac{1}{S\Delta_U}+\frac{1}{T\Delta_U}\right),
   \label{eq:G4-reduced}\\
F_{4,g}^{\mathrm{KK}}
&= \frac{2H_4^2}{\Sigma}
   \left[
   \frac{1}{S}\left(\frac{1}{\Delta_U}-\frac{1}{\Delta_T}\right)
   +\frac{1}{T}\left(\frac{1}{\Delta_U}-\frac{1}{\Delta_S}\right)
   \right],
   \label{eq:G4-KK}
\end{align}
where $H_4$ is the helicity numerator. Here we glue using the KK gluon 4 point as the input at the factorization cut. For example, at the $12|345$ cut,
 \begin{align}
     F_{5,g}^{KK,(-+-+-)}|_{12|345} = F_{3,g}(1^-,2^+,s^-) F^{KK}_{4,g}(3^-,4^+,5^-,s^+) +F_{3,g}(1^-,2^+,s^+) F^{KK}_{4,g}(3^-,4^+,5^-,s^-). 
 \end{align}
Following the similar procedure at Section \ref{5-gluon}, we do the uplifting procedure and present here directly the result below.

\paragraph{Minor products:} We introduce some notations which will be used in rest of the sections. Introduce $U_n=(123\ldots n)$ and $\bar U_n=(\bar1\bar2\ldots\bar n)$  which are maximal minors of $C\in\mathrm{OG}(5,10)$ and define, 
\begin{equation}
 W_{ab}^{(n)}=X_{ab}^{(n)}Y_{ab}^{(n)}=\bigl(U_n[b\mapsto\bar a]\bigr)\bigl(\bar U_n[\bar b\mapsto a]\bigr),
 \label{eq:five-gluon-blocks}
\end{equation}
where X and Y define U and $\bar U$ respectively. Replacement is put for example  $\bar a$ in column $b$ in $U_n$ and in $\bar U_n$ put $a$ in column $\bar b$ in $U_n$. 
For example at five points, $W_{12}=(1\,\bar1\,3\,4\,5)(\bar1\,1\,\bar3\,\bar4\,\bar5)$. So, all the ten W's are given as,
\begin{equation}
 \begin{alignedat}{2}
 W_{12}&=(1\,\bar1\,3\,4\,5)(\bar1\,1\,\bar3\,\bar4\,\bar5), &\qquad
 W_{24}&=(1\,2\,3\,\bar2\,5)(\bar1\,\bar2\,\bar3\,2\,\bar5),\\
 W_{13}&=(1\,2\,\bar1\,4\,5)(\bar1\,\bar2\,1\,\bar4\,\bar5), &
 W_{25}&=(1\,2\,3\,4\,\bar2)(\bar1\,\bar2\,\bar3\,\bar4\,2),\\
 W_{14}&=(1\,2\,3\,\bar1\,5)(\bar1\,\bar2\,\bar3\,1\,\bar5), &
 W_{34}&=(1\,2\,3\,\bar3\,5)(\bar1\,\bar2\,\bar3\,3\,\bar5),\\
 W_{15}&=(1\,2\,3\,4\,\bar1)(\bar1\,\bar2\,\bar3\,\bar4\,1), &
 W_{35}&=(1\,2\,3\,4\,\bar3)(\bar1\,\bar2\,\bar3\,\bar4\,3),\\
 W_{23}&=(1\,2\,\bar2\,4\,5)(\bar1\,\bar2\,2\,\bar4\,\bar5), &
 W_{45}&=(1\,2\,3\,4\,\bar4)(\bar1\,\bar2\,\bar3\,\bar4\,4),
 \end{alignedat}
 \label{eq:five-gluon-explicit-products}
\end{equation}
with $W_{ba}=-W_{ab}$ for a reversed pair.

\paragraph{Sewing the KK seed:}
Gluing directly with the lower point correlators at five points, similar to Section~\ref{5-gluon} gives,
\begin{equation}
\begin{aligned}
F_{5,g}^{-+-+-}
=\frac{(1\,\bar 2\,3\,\bar 4\,5)^2}{2}
\Bigg[&
 \frac{1}{D_{12}}\left(\frac{1}{W_{41}}+\frac{1}{W_{52}}\right)
+\frac{1}{D_{23}}\left(\frac{1}{W_{52}}+\frac{1}{W_{13}}\right)
+\frac{1}{D_{34}}\left(\frac{1}{W_{13}}+\frac{1}{W_{24}}\right)\\
&+\frac{1}{D_{45}}\left(\frac{1}{W_{24}}+\frac{1}{W_{35}}\right)
+\frac{1}{D_{51}}\left(\frac{1}{W_{35}}+\frac{1}{W_{41}}\right)
\Bigg],
\end{aligned}
\label{five-gluon-2W}
\end{equation}
with $D_{i,i+1}$ the scalar blocks \eqref{eq:adjacentGL1Rblocks}.
 One can check that the above obtained expression \eqref{five-gluon-2W} is consistent at different cuts but it does not produce correct flat space limit. So, it is not yet the proper uplifted answer away from the cut.

\subsection*{Contact term}: We do extend the eq \eqref{five-gluon-2W} by keeping the two $W$'s of each exchange pole as they are, and add a contact term. A contact term does not contain any scalar exchange block $D_{i,i+1}$, so it does not contribute at any cut. We fix it by demanding the correct flat space limit.

Defining the minors $U_5=(12345)$, $X_{ab}$, $Y_{ab}$ of \eqref{eq:five-gluon-blocks} and $H_5=(1\,\bar2\,3\,\bar4\,5)$, the contact term is given by,
\begin{equation}
 F^{\rm cont}_{5,g}=A_{12}+A_{45}-A_{24},
 \label{eq:reduced5-contact}
\end{equation}
where,
\begin{equation}
\begin{aligned}
 A_{12}&=-\frac{H_5^2\,U_5}{2\,X_{34}X_{45}X_{15}\,(1\,5\,\bar1\,\bar2\,\bar3)\,Y_{34}},\qquad
 A_{45}=\frac{H_5^2\,U_5}{2\,X_{23}X_{34}X_{15}\,(3\,4\,\bar1\,\bar2\,\bar4)\,Y_{12}},\\[4pt]
 A_{24}&=\frac{H_5^2\,U_5\,X_{24}}{2\,X_{23}X_{34}X_{45}X_{15}\,(3\,5\,\bar1\,\bar2\,\bar3)\,Y_{13}}.
\end{aligned}
\label{eq:reduced5-contact-blocks}
\end{equation}
So, the extended five-gluon correlator is then given by adding a contact term to the \eqref{five-gluon-2W},
\begin{equation}
 \boxed{\;F^{ext}_{5,g}=F^{-+-+-}_{5,g}+F_{5,g}^{cont}.\;}
 \label{eq:extendedgluon5}
\end{equation}
Every exchange term still contains exactly one scalar exchange block, and none of the contact blocks contains one. So \eqref{eq:extendedgluon5} gives the same cuts as \eqref{five-gluon-2W}: at every channel it gives the three point gluon correlator times the KK four point correlator \eqref{eq:G4-KK}. The contact term fixes the flat space limit, and after converting to momentum space the result reproduces the discontinuity $\mathrm{Disc}_{k_1^2,k_3^2,k_5^2}$ of the five-gluon correlator, (see Section~\ref{sec:disc135-momentum}).

\subsection{KK Gluon Correlator}
\label{sec:five-gluon-kk}

In this section we extend the eq \eqref{five-gluon-2W} using the exchange symmetry of the external legs. We start with the observation of the $D_{12}$ term in \eqref{five-gluon-2W} that it is symmetric under $1\leftrightarrow2$ and $4\leftrightarrow5$ exchange, performed simultaneously. So, we will respect this symmetry to extend the numerator. 

Therefore, we choose to introduce $W_{24}$ and $W_{15}$ to write the numerator as,
\begin{equation}
  n_{(12)3(45)}
  = \frac14\left(
      \frac{1}{W_{24}}-\frac{1}{W_{14}}
      -\frac{1}{W_{25}}+\frac{1}{W_{15}}
    \right)
  = \frac14\left[\left(\frac{1}{W_{41}}+\frac{1}{W_{52}}\right)
      +\left(\frac{1}{W_{24}}+\frac{1}{W_{15}}\right)\right]
  \label{eq:five-gluon-projection}
\end{equation}
which is odd under $1\leftrightarrow 2$ and $4\leftrightarrow 5$ exchange but symmetric under both the exchanges simultaneously and thus preserving the symmetry of the initial expression. Similarly, we can perform the extension to all the exchange poles and get the gluon correlator which is both flat space and cut consistent.

\paragraph{Five-gluon integrand.}
Doing the same in every channel, for the helicity configuration 
$(1^-,2^+,3^-,4^+,5^-)$ in the ordering $12345$ is  we have 
\begin{equation}
 \boxed{\displaystyle
 F_5=\frac{(1\,\bar2\,3\,\bar4\,5)^2}{4}
 \left[
 \begin{aligned}
 &\frac{\dfrac1{W_{24}}-\dfrac1{W_{14}}-\dfrac1{W_{25}}+\dfrac1{W_{15}}}
       {(\bar1\,\bar2\,1\,2\,3)(\bar1\,\bar2\,1\,2\,\bar3)}+\frac{\dfrac1{W_{35}}-\dfrac1{W_{25}}+\dfrac1{W_{13}}-\dfrac1{W_{12}}}
       {(\bar2\,\bar3\,2\,3\,4)(\bar2\,\bar3\,2\,3\,\bar4)}
 \\[4pt]
 {}+{}&\frac{-\dfrac1{W_{14}}+\dfrac1{W_{13}}+\dfrac1{W_{24}}-\dfrac1{W_{23}}}
       {(\bar3\,\bar4\,3\,4\,5)(\bar3\,\bar4\,3\,4\,\bar5)}+\frac{-\dfrac1{W_{25}}+\dfrac1{W_{24}}+\dfrac1{W_{35}}-\dfrac1{W_{34}}}
       {(\bar4\,\bar5\,4\,5\,1)(\bar4\,\bar5\,4\,5\,\bar1)}
 \\[4pt]
 &\qquad\qquad\qquad+\frac{\dfrac1{W_{13}}+\dfrac1{W_{35}}-\dfrac1{W_{14}}-\dfrac1{W_{45}}}
       {(\bar5\,\bar1\,5\,1\,2)(\bar5\,\bar1\,5\,1\,\bar2)}
 \end{aligned}
 \right].}
 \label{eq:five-gluon-integrand}
\end{equation}
Compactly, write $H_5=(1\,\bar2\,3\,\bar4\,5)$ and, for a cubic graph
$g=(ab)c(de)$ with end pairs $(ab)$, $(de)$ and middle leg $c$,
\begin{align}
 D_g=(\bar a\,\bar b\,a\,b\,c)(\bar a\,\bar b\,a\,b\,\bar c),\qquad
 n_g&=\frac14\left(\frac1{W_{bd}}-\frac1{W_{ad}}
                         -\frac1{W_{be}}+\frac1{W_{ae}}\right) \notag \\
    &=\frac14\left[\left(\frac1{W_{da}}+\frac1{W_{eb}}\right)
                 +\left(\frac1{W_{bd}}+\frac1{W_{ae}}\right)\right].
 \label{eq:five-gluon-graph-data}
\end{align}
Then \eqref{eq:five-gluon-integrand} is the cyclic sum
\begin{equation} F_5=H_5^2\!\sum_{(a,b,c,d,e)\in\mathrm{cyc}(1,2,3,4,5)}
               \frac{n_{(ab)c(de)}}{D_{(ab)c(de)}} .
 \label{eq:five-gluon-cyclic-sum}
\end{equation}

\paragraph{Contact term:} It turnout that demanding  appropriate symmetry that under  $1\leftrightarrow2$ and $4\leftrightarrow5$ exchange as discussed above, the contact term drops out in the KK consistent gluon five point function.
\paragraph{Kinematic Jacobi.}
The five-point analogue of the flat-space kinematic Jacobi identity $n_s+n_t+n_u=0$~\cite{Bern:2008qj,Bern:2019prr} holds with one end pair $(ab)$
fixed:
\begin{equation}\label{colorkinemetic5}
n_{(ab)m(de)}+n_{(ab)d(em)}+n_{(ab)e(md)}=0 .
\end{equation}
It follows directly from \eqref{eq:five-gluon-graph-data}: the twelve
reciprocal $W$'s cancel in pairs. Color--kinematics duality for (A)dS boundary correlators in momentum space has been studied in~\cite{Armstrong:2020woi,Albayrak:2020fyp,Herderschee:2022ntr,Jain:2021qcl}, and for cosmological correlators in~\cite{bala2026color}; see~\cite{CarrilloGonzalez:2026phk} for a review. For the pair $(12)$,
\begin{equation}
n_{(12)3(45)}+n_{(12)4(53)}+n_{(12)5(34)}=0.
\end{equation}

\paragraph{Five-point Kleiss--Kuijf relations}
\label{sec:kk5-signed-denominators}
In flat space the Kleiss--Kuijf (KK) relations~\cite{Kleiss:1988ne,DelDuca:1999rs} hold for the full partial amplitudes. For the five point function in \eqref{eq:five-gluon-cyclic-sum} this is no longer true. Exchanging the two end pairs, $(ab)c(de)\to(de)c(ab)$, flips the sign of the numerator $n_g$ in \eqref{eq:five-gluon-graph-data}, since $W_{ba}=-W_{ab}$. It also flips the
sign of the pole, $D_{(de)c(ab)}=-D_{(ab)c(de)}$, unlike flat space where propagator $1/s_{ab}$ does not depend on how the graph is oriented. The KK relations therefore hold only
for the numerators.

The numerators $n_g$ satisfy the same KK relations as flat-space partial
amplitudes. For example,
$n_g(12354)+n_g(12345)+n_g(12435)+n_g(14235)=0$.

\subsection{Auxiliary potential: gluons, gravitons and spin-\texorpdfstring{$s$}{s}}
\label{sec:five-gluon-potential}
In  \cite{Bala:2026jsj}, we showed that for  four point function, a single scalar potential $\Phi_4$ generates exchange
numerators for any spin-s correlator. The first derivative of the potential gives the gluon numerator, Hessian gives the graviton numerator, and its $s$-th derivative the spin-$s$ numerator. Aim of this section is to construct the five-point analogue. As will be shown below, the first derivative reproduces the five-gluon integrand of Section~\ref{sec:five-gluon-kk}. Higher derivatives produce cut-consistent five-point numerators. For gravitons the Hessian passes the cuts but not the flat-space test. However with a little modification, we can also get the flat space limit working. 

\subsubsection{The potential and its geometry}
\label{sec:five-gluon-geometry}

At five point, we propose the potential to be given by logarithm of the product of all
ten $W_{ab}$ of \eqref{eq:five-gluon-blocks}:
\begin{equation}
 \boxed{\displaystyle
 \Phi_5=-\frac14\log\bigl|
 W_{12}W_{13}W_{14}W_{15}W_{23}W_{24}W_{25}W_{34}W_{35}W_{45}
 \bigr| .}
 \label{eq:five-gluon-potential}
\end{equation}

\paragraph{Constraints on the $W_{ab}$:}
The ten $W_{ab}$ are not independent. One can show that\footnote{These identities are easiest to show in the chart $C=(c\,|\,I_5)$ with
$c^{\mathsf T}=-c$.}
\begin{equation}
 W_{ba}=-W_{ab},\qquad
 R_a=\sum_{b\ne a}W_{ab}=0 .
 \label{eq:five-gluon-flow-balance}
\end{equation}
 The second relation\footnote{ Second relation is similar to Kirchhoff's law for a graph if we think about $W$ as current.}
holds for each $a$ separately. This  gives four independent conditions which implies 
$W_{ab}$ span a six-dimensional space.

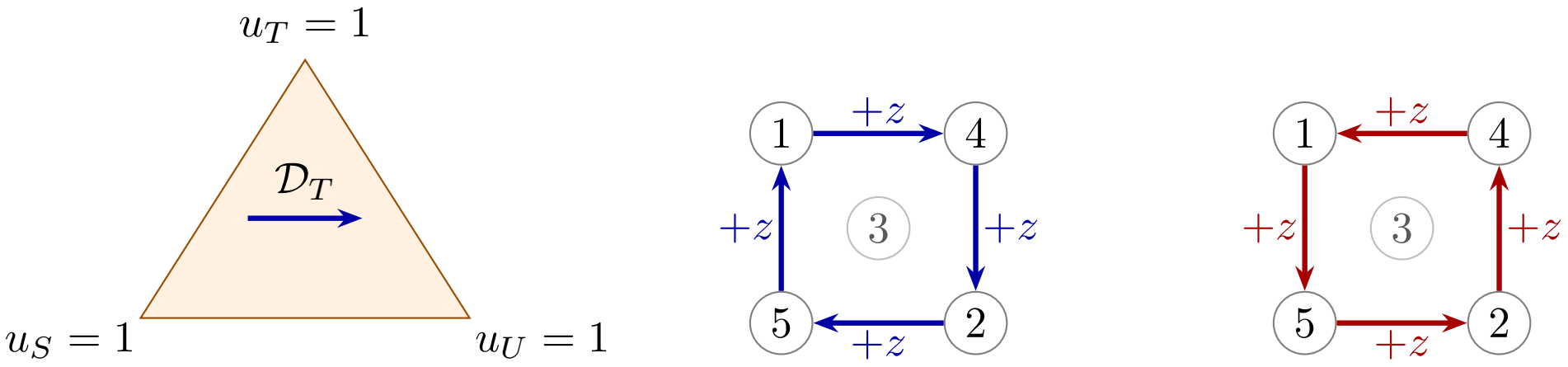
\begin{figure}[htbp]
 \centering
 \begin{tikzpicture}[
   font=\small, >={Stealth[length=2mm]},
   leg/.style={circle,draw=black!50,fill=white,inner sep=1.5pt,minimum size=5mm},
   move/.style={draw=blue!65!black,very thick,->},
   back/.style={draw=red!65!black,very thick,->},
   move label/.style={font=\small,text=blue!65!black,inner sep=1pt},
   back label/.style={font=\small,text=red!65!black,inner sep=1pt}
 ]
 \begin{scope}
   \coordinate (u) at (0,1.45);
   \coordinate (v) at (-1.32,-.62);
   \coordinate (w) at (1.32,-.62);
   \draw[fill=orange!12,draw=orange!60!black] (u)--(v)--(w)--cycle;
   \draw[move] (-.46,.18)--(.46,.18) node[midway,above] {$\mathcal D_T$};
   \node[above] at (u) {$u_T=1$};
   \node[below left,inner sep=1pt] at (v) {$u_S=1$};
   \node[below right,inner sep=1pt] at (w) {$u_U=1$};
   \node at (0,-1.65) {(a) Four points};
 \end{scope}
 \begin{scope}[xshift=4.6cm]
   \node[leg] (l1) at (-.78,.86) {$1$};
   \node[leg] (l4) at (.78,.86) {$4$};
   \node[leg] (l2) at (.78,-.66) {$2$};
   \node[leg] (l5) at (-.78,-.66) {$5$};
   \node[leg,draw=black!25,text=black!65] at (0,.10) {$3$};
   \draw[move] (l1)--(l4) node[midway,above,move label] {$+z$};
   \draw[move] (l4)--(l2) node[midway,right,move label] {$+z$};
   \draw[move] (l2)--(l5) node[midway,below,move label] {$+z$};
   \draw[move] (l5)--(l1) node[midway,left,move label] {$+z$};
   \node at (0,-1.65) {(b) $(12)3(45)$};
 \end{scope}
 \begin{scope}[xshift=8.8cm]
   \node[leg] (m1) at (-.78,.86) {$1$};
   \node[leg] (m4) at (.78,.86) {$4$};
   \node[leg] (m2) at (.78,-.66) {$2$};
   \node[leg] (m5) at (-.78,-.66) {$5$};
   \node[leg,draw=black!25,text=black!65] at (0,.10) {$3$};
   \draw[back] (m4)--(m1) node[midway,above,back label] {$+z$};
   \draw[back] (m1)--(m5) node[midway,left,back label] {$+z$};
   \draw[back] (m5)--(m2) node[midway,below,back label] {$+z$};
   \draw[back] (m2)--(m4) node[midway,right,back label] {$+z$};
   \node at (0,-1.65) {(c) $(45)3(12)$};
 \end{scope}
 \end{tikzpicture}
 \caption{(a) At four points the channel direction $\mathcal D_T$ moves
 along an edge of the projective triangle. (b) At five points the graph
 $(12)3(45)$ sends a current around $1\to4\to2\to5\to1$, leaving leg $3$
 untouched. (c) Reading the same graph from the other end, $(45)3(12)$,
 gives the same loop with the current reversed, $V\to-V$.}
 \label{fig:five-gluon-geometry}
\end{figure}

\paragraph{Each graph is a loop:} The form of $\Phi_5$ in \eqref{eq:five-gluon-potential} is not unique as  $W_{ab}$ obey \eqref{eq:five-gluon-flow-balance}. Just like in \cite{Bala:2026jsj}, gauge field correlator can be obtained by taking appropriate directional derivatives. One should be careful  because directional derivative should be consistent with the \eqref{eq:five-gluon-flow-balance}. 
As an example, consider
\begin{equation}
 W_{14}\to W_{14}+z,\qquad W_{24}\to W_{24}-z,\qquad
 W_{25}\to W_{25}+z,\qquad W_{15}\to W_{15}-z,
 \label{eq:loop-example}
\end{equation}
with all other $W_{ab}$ fixed. Let us check the  sum $\sum_{b}W_{ab}$ at each leg:
\begin{itemize}
\item leg 1: $W_{14}$ and $W_{15}$ change by $+z$ and $-z$, so the sum is
unchanged;
\item leg 2: $W_{24}$ and $W_{25}$ change by $-z$ and $+z$;
\item leg 4: $W_{41}=-W_{14}$ and $W_{42}=-W_{24}$ change by $-z$ and $+z$;
\item leg 5: $W_{51}$ and $W_{52}$ change by $+z$ and $-z$;
\item leg 3 is untouched.
\end{itemize}
So we have demonstrated that \eqref{eq:loop-example} preserves all the relations. Pictorially, it adds
$z$ around the closed loop $1\to4\to2\to5\to1$
(Fig.~\ref{fig:five-gluon-geometry}b). One intuitive way to think about the defromation is that each leg on the loop has one
incoming and one outgoing edge, which implies that the sum does not change.

One can generalise above discussion. For a  cubic graph of the form, $g=(ij)m(kl)$ a invariant loop would look like
$i\to k\to j\to l\to i$, which joins its two end pairs and avoids the
middle leg $m$. For $g=(12)3(45)$ this is exactly
\eqref{eq:loop-example}. Along the loop only $W_{ik},W_{il},W_{jk},W_{jl}$
change. We call this direction $V_g$ and write $\partial_{V_g}$ for the
derivative along it.

\paragraph{Gluon numerator as a slope:} It is straightforward to evaluate the  slope of $\Phi_5$ along the loop of $g.$ This immediately gives the gluon numerator
\eqref{eq:five-gluon-graph-data}:
\begin{equation}
 \partial_{V_g}\Phi_5
 =\frac14\left(\frac1{W_{jk}}-\frac1{W_{ik}}
                       -\frac1{W_{jl}}+\frac1{W_{il}}\right)=n_g .
 \label{eq:five-gluon-slope}
\end{equation}
Higher derivatives can also  be computed easily. With $w_{pr}=1/W_{pr}$,
\begin{equation}
 n^{(s)}_g\equiv\frac{1}{(s-1)!}\,\partial^s_{V_g}\Phi_5
 =\frac14\Bigl[w_{jk}^s+w_{il}^s+(-1)^s\bigl(w_{ik}^s+w_{jl}^s\bigr)\Bigr],
 \label{eq:spin-s-numerator}
\end{equation}
which reduces to $n_g$ at $s=1$.

\paragraph{Colour relations from loops:}Since $n_g$ is linear in the shifts \eqref{eq:five-gluon-slope}, any
combination of loops that leaves all $W_{ab}$ unchanged gives a relation
among numerators.
For the pair $(12)$, consider the three graphs shifts
\begin{equation}
\begin{array}{lcl}
 (12)3(45): & 1\to4\to2\to5\to1: & W_{14}{+}z,\ W_{24}{-}z,\ W_{25}{+}z,\ W_{15}{-}z,\\
 (12)4(53): & 1\to5\to2\to3\to1: & W_{15}{+}z,\ W_{25}{-}z,\ W_{23}{+}z,\ W_{13}{-}z,\\
 (12)5(34): & 1\to3\to2\to4\to1: & W_{13}{+}z,\ W_{23}{-}z,\ W_{24}{+}z,\ W_{14}{-}z.
\end{array}
\label{eq:five-gluon-kinematic-jacobi}
\end{equation}
 Together these shifts cancel, for example for $W_{14}$ total shift is zero. Adding the three lines, every $W_{ab}$ is shifted once by $+z$ and once by
$-z$, so the combination of these shifts
 leaves $\Phi_5$ unchanged. This implies
$n_{(12)3(45)}+n_{(12)4(53)}+n_{(12)5(34)}=0$, which is \eqref{colorkinemetic5}.

\subsubsection{Cuts: reduction to four points} We now show how $\Phi_5$ reduces to lower point scalar potential at the cut.
Let us consider the  cut $12|345.$ At the cut minors obey $W_{2x}=-W_{1x}$, and the potential
splits as
\begin{equation}
 \left.\Phi_5\right|_{12\,|\,345}
 =\Phi_4-\frac74\log|W_{12}|-\frac14\log|W_{34}W_{35}W_{45}|,
 \qquad
 (u_S,u_T,u_U)=-\frac{(W_{15},W_{13},W_{14})}{W_{12}},
 \label{eq:five-gluon-sewn-potential}
\end{equation}
where $\Phi_4=-\frac12\log|u_Su_Tu_U|$ is the potential of the 
four-point correlator\footnote{In the sewing variables of App.~\ref{app:GluinginOGr}, one finds
$\log W_{12}\propto \log \Phi_3-2\log \Sigma_4$, where $\Phi_3$ three-point potential  and $\Sigma_4$ is $S+T+U$ for the 
four-point correlator at the cut.} \cite{Bala:2026jsj}. The extra terms contain only
minors on one side of the cut. The loop of $(12)3(45)$ does not touch them,
so they drop out of every derivative.

\subsubsection{Gravitons}
In this subsection we construct graviton 5 point function directly using auxiliary scalar potential. 

\paragraph{Hessian:}
As at four points, it is natural to investigate whether   the second derivative of
the potential along each loop produces graviton  correlator? Taking two derivatives and taking into account appropriate helicity dependent factors, we get  
\begin{equation}
F^{\mathrm{Hess}}_h=H_h^4\sum_g\frac{\partial^2_{V_g}\Phi_5}{D_g},\qquad
 \partial^2_{V_g}\Phi_5=\frac14\sum_a w_a^2 .
 \label{eq:graviton-hessian}
\end{equation}
One can check that \eqref{eq:graviton-hessian} passes all cuts and reproduces $J\,F_3F_4$ with the four-graviton input
of \cite{Bala:2026lvw}. However it turns out,   flat-space limit,  is not
proportional to the five-graviton amplitude.

\paragraph{Cross terms:}
As should be obvious, one can write down many more terms for graviton five point function which are cut consistent. For example,  for $g=(ij)m(kl)$ consider
$\sum_a w_a=w_{ik}+w_{il}+w_{jk}+w_{jl}$. On the cut $(ij|mkl)$ one has
$w_{jk}=-w_{ik}$ and $w_{jl}=-w_{il}$, and on the other  cut $ijm|kl$ we have 
$w_{il}=-w_{ik}$ and $w_{jl}=-w_{jk}$. As a consequence,  in both the cuts we have  $\sum_a w_a=0$. This implies, if we add $\rho(\sum_a w_a)^2$ to the numerator of the five graviton result in \eqref{eq:graviton-hessian} it leaves all residues unchanged. Further demanding  the numerator to be
quadratic in the $w_a$ and symmetric under $i\leftrightarrow j$,
$k\leftrightarrow l$ we have 
\begin{equation}
 N_g(\rho)=\frac14\sum_a w_a^2+\rho\Bigl(\sum_a w_a\Bigr)^2,
 \qquad
 N_g(\rho)\big|_{ij|mkl}=\frac12\bigl(w_{ik}^2+w_{il}^2\bigr).
\end{equation}
The flat-space limit fixes $\rho=-\frac14$, which removes all squares:
\begin{equation}
 \boxed{\displaystyle
 F^{\mathrm{GR}}_h=H_h^4\sum_g\frac{N_g}{D_g},\qquad
 N_g=\partial^2_{V_g}\Phi_5-\frac14\Bigl(\sum_a w_a\Bigr)^2
    =-\frac12\sum_{a<b}w_a w_b .}
 \label{eq:graviton-five-point}
\end{equation}
This function passes all ten cuts as well as flat space limit test\footnote{The modified  numerator can also be written in terms of the potential
\begin{equation}
 N_g=-\frac14\,e^{4\Phi_5}\,\partial^2_{\sigma_g}\,e^{-4\Phi_5},\qquad
 \sigma_g=(e_i+e_j)\wedge(e_k+e_l),
\end{equation}
where $\sigma_g$ shifts all four cross $W_a$ by $+z$. Unlike earlier case, this 
shift is not a loop.}. For five  graviton, the sum runs over all fifteen cubic graphs. The poles expression (D) for each graphs is given in eq \eqref{eq:adjacentGL1Rblocks} and eq \eqref{eq:otherorderDij}.
\subsubsection{Spin-\texorpdfstring{$s$}{s}}

The same construction gives a five-point function for equal spin-$s$
fields with spin-$s$ exchange:
\begin{equation}
 \boxed{\displaystyle
 F^{(s)}_h=H_h^{2s}\sum_g\frac{n^{(s)}_g}{D_g},\qquad
 n^{(s)}_g=\frac{\partial^s_{V_g}\Phi_5}{(s-1)!},}
 \label{eq:spin-s-five-point}
\end{equation}
with $n^{(s)}_g$ given explicitly in \eqref{eq:spin-s-numerator}. For odd
$s$ the numerators obey kinematic Jacobi and are dressed with colour
factors as for gluons. For even $s$ the sum runs over all fifteen graphs. The result for spin-s is cut consistent. More detailed checks are left for future work.

\subsection{Conversion of the KK gluon 5 point to momentum space}\label{sec:KKgluon5pointtomomentum}
 We sketch the steps to convert the gluon correlator in Grassmannian variables to spinor helicity variables. Residues of the cosmological Grassmannian compute discontinuities of the wavefunction coefficients rather than the coefficients themselves~\cite{Arundine:2026cg,Huang:2026tsh,Nabavi:2026zyk}. We have verified that the thus obtained  gluon correlator in spinor helicity variables is related to the  all leg discontinuity of  momentum space gluon 5 point expression \cite{Albayrak:2018tam, He:2026bwn}. A complementary representation of the full five-point gluon correlator, organized by disc diagrams, was given in~\cite{Nabavi:2026zyk}. We have done an analytic check of doing the tau integrals using the mixture of Grothendieck residue and iterated residue\footnote{We have also  verified the tau integrals numerically.}. We provide the details of the $\tau$ integrals of the $1^{st}$ term of the 5 point KK below. 
 \paragraph{\large Five-point KK correlator: the first term.}
We show the details of the conversion to the momentum space for the first term of the gluon correlator \eqref{eq:five-gluon-integrand}, 
\begin{align}
  F^{gluon}_{D_{12}^{(1)}}&=\frac{(1\bar 23\bar45)^2}{4D_{12}}\bigg(\frac{1}{W_{24}}\bigg) =\frac{(1\bar 23\bar45)^2}{4(\bar1\bar2123)(\bar1\bar212\bar3)}\bigg(\frac{1}{(123\bar25)(\bar1\bar2\bar32\bar5)}\bigg).    
\end{align}
With the support of the gluon correlator at the left branch, we use the left-branch $\tau$ parametrization \eqref{eq:tauparaleftbr}. Including the Jacobian
$J_{5,L}=\langle45\rangle$, the tau integrals \eqref{eq:5pointtauintegral} is given by,
\begin{equation}\label{eq:KK5-D121-tau}
 \psi_{gluon, D_{12}^{(1)}}^{(1^-2^+)3^-(4^+5^-)}(\Lambda)
={\delta^3\!\left(\sum_{i=1}^{5}\mathbf p_i\right)}\langle45\rangle
 \oint
 d\tau_1\,d\tau_2\,d\tau_3\,
 F^{gluon}_{D_{12}^{(1)}}(\tau),
\end{equation}
where $ F(\tau)={E^6\langle45\rangle N_0(\tau)^3}/({f_1(\tau)g_1(\tau)\ell_2(\tau)\ell_4(\tau)})$, $E=\sum_{i=1}^{5}p_i$ and
\begin{align}
 N_0(\tau)
 &=-\langle \bar2\bar4\rangle+E\langle35\rangle\tau_1
             -E\langle15\rangle\tau_3, \notag\\
 \ell_2(\tau)
 &=E^2\left(
 \langle2\bar1\rangle\tau_1
 +(E-2p_2)\tau_2
 +\langle2\bar3\rangle\tau_3\right), \notag\\
 \ell_4(\tau)
 &=-E^2\left(
 \langle4\bar1\rangle\tau_1
 +\langle4\bar2\rangle\tau_2
 +\langle4\bar3\rangle\tau_3\right),\notag \\
 f_1(\tau)&= -\langle\bar1\bar2\rangle \langle\bar4\bar5\rangle+E\bigl(E\langle3\bar1\rangle-\langle23\rangle\langle\bar1\bar2\rangle\bigr)\tau_1 +E\bigl(E\langle3\bar2\rangle+\langle13\rangle\langle\bar1\bar2\rangle\bigr)\tau_2 \notag \\
 &~~~+E\bigl(E(E-2p_3)-\langle12\rangle\langle\bar1\bar2\rangle-\langle45\rangle\langle\bar4\bar5\rangle\bigr)\tau_3+E^2\langle45\rangle\,\tau_3 (-\langle23\rangle\tau_1
+\langle13\rangle\tau_2
-\langle12\rangle\tau_3), \notag\\
 g_1(\tau)&= E^2\big(
 \bigl(\langle2\bar1\rangle\langle\bar2\bar3\rangle+(E-2p_1)\langle\bar1\bar3\rangle\bigr)\tau_1+ \bigl(\langle1\bar2\rangle\langle\bar1\bar3\rangle+(E-2p_2)\langle\bar2\bar3\rangle\bigr)\tau_2+\bigl(\langle1\bar3\rangle\langle\bar1\bar3\rangle +\langle2\bar3\rangle\langle\bar2\bar3\rangle\bigr)\tau_3\big)\notag\\
&~~~+E^3\langle45\rangle\Big[
 \langle2\bar1\rangle\tau_1^2
 +2(p_1-p_2)\tau_1\tau_2
 -\langle1\bar2\rangle\tau_2^2 +\langle2\bar3\rangle\tau_1\tau_3
 -\langle1\bar3\rangle\tau_2\tau_3
 \Big].
\end{align}

\noindent\textbf{Origin of the poles.}
The four factors in the denominator of $F(\tau)$ come directly from
$F^{gluon}_{D_{12}^{(1)}}$: $f_1$ and $g_1$ are the two minors of $D_{12}$,
and $\ell_2$ and $\ell_4$ comes from $W_{24}$, each written after
the $\tau$ substitution and with its kinematic prefactor pulled out.
Since there are three integration variables, a pole of the integral is a point where three of the four factors vanish at the same time. The possible
triples are
\begin{equation}
 \{f_1,g_1,\ell_2\},\qquad
 \{f_1,g_1,\ell_4\},\qquad
 \{g_1,\ell_2,\ell_4\},\qquad
 \{f_1,\ell_2,\ell_4\}.
\end{equation}
The first two lie on the $D_{12}$ cut $f_1=g_1=0$. The last two lie off it.
We treat the two groups separately.

\medskip\noindent\textbf{(a) Poles on the $D_{12}$ cut.}
The locus $f_1=g_1=0$ is a union of curves
$\mathcal C_{12}^{\pm}$ and $\mathcal C_{45}^{\pm}$, 
and we work on one curve $\mathcal C_\alpha$ at a time. On it we keep
$\tau_1$ as the coordinate and solve for
$\tau_2=\tau_2^\alpha(\tau_1)$ and $\tau_3=\tau_3^\alpha(\tau_1)$.
Taking the residue in the two directions transverse to the curve leaves a
one-form in $\tau_1$,
\begin{equation}\label{eq:KK5-D121-line}
 \rho_\alpha(\tau_1)\,d\tau_1
 =\left.
 \frac{E^6\langle45\rangle N_0^3}
 {\ell_2\,\ell_4\,
  \det\!\left[\dfrac{\partial(f_1,g_1)}{\partial(\tau_2,\tau_3)}\right]}
 \right|_{\mathcal C_\alpha} d\tau_1 .
\end{equation}
The remaining $\tau_1$ integral is a sum of residues of $\rho_\alpha$.
These poles are of two kinds.
\begin{itemize}
 \item \emph{Where $\ell_2$ or $\ell_4$ vanishes on the curve.} We need
 $R_{L_2}$, the residue of $\rho$ at $\ell_2=0$ on $\mathcal C_{12}^{-}$, and
 $R_{L_4}$, the residue of $\rho$ at $\ell_4=0$ on $\mathcal C_{45}^{-}$.
 \item \emph{Where two curves cross.} At
 $X_\pm=\mathcal C_{12}^{+}\cap\mathcal C_{45}^{\pm}$ the Jacobian
 $\det[\partial(f_1,g_1)/\partial(\tau_2,\tau_3)]$ vanishes, so the
 isolated-point formula does not apply. Instead we take the residue
 $R_{X_\pm}$ of the one-form $\rho$ along $\mathcal C_{12}^{+}$.
\end{itemize}

\medskip\noindent\textbf{(b) Poles off the $D_{12}$ cut.}
The triple $g_1=\ell_2=\ell_4=0$ has one nonzero solution $P_T$ apart from the $\tau=0$ intersection. 
At $P_T$ the three factors vanish, so the ordinary
Grothendieck residue \eqref{eq:grothendieckresnz} applies:
\begin{align}
 R_T
 &=\left.
 \frac{E^6\langle45\rangle N_0^3}
 {f_1\,
  \det\!\left[\dfrac{\partial(g_1,\ell_2,\ell_4)}
                    {\partial(\tau_1,\tau_2,\tau_3)}\right]}
 \right|_{P_T}
 =\frac{(p_1+p_3+p_5-p_2-p_4)^3}
 {\langle\bar1\bar3\rangle\langle24\rangle\langle\bar3\bar5\rangle\,\langle2\bar1\rangle\langle4\bar5\rangle}.
\end{align}

\medskip\noindent\textbf{Result.}
Adding the enclosed residues with their weights, the first term gives
\begin{equation}\label{eq:KK5-D121-momentum}
 \boxed{
 \psi_{5}^{(121)}(\Lambda)
 =\frac{\delta^3\!\left(\sum_{i=1}^{5}\mathbf p_i\right)}{4}
 \left(
 -R_T-\frac25R_{L_2}+\frac{14}{5}R_{L_4}
 +\frac25R_{X_+}-\frac85R_{X_-}
 \right),}
\end{equation}
where $R_T, R_{L_2}, R_{L_4}, R_{X_+}, R_{X_-}$ are residues computed above. The weights $-1,-\tfrac25,\tfrac{14}{5},\tfrac25,-\tfrac85$ specify
the contour (which poles are enclosed, and how often). The complexity of the $\tau$ integrals is present due to many rational factor coming in front of the residues. We think this rational factors is transmitted due to the same rational factors appearing while doing the $\tau$ integrals for the 4 -point KK \cite{Arundine:2026cg}. We have discussed the reason for the presence of these rational factors as the absence of the spurious poles in momentum space in the Section \ref{subsec:absenceofspurious}.

\paragraph{\large Flat-space limit of the full KK correlator.}
We next examine the flat space limit of the full five-point KK expression \eqref{eq:five-gluon-integrand}. For a term belonging to the $i$th scalar exchange pole (D) and containing $W_{ab}$, the three surfaces passing
through the origin are ordered as
\begin{equation}
 \boldsymbol\Sigma_r(\tau)
 =
 \bigl(g_i(\tau),\ell_a(\tau),\ell_b(\tau)\bigr),
\end{equation}
where $a,b$ retain their order in that term. The remaining
denominator factors are nonzero at the origin for generic
kinematics. Although $g_i$ can contain quadratic terms, the
three surfaces vanish at $\tau=0$, and their linear parts
have a nonzero determinant at a generic point. Hence their
common zero is locally isolated and simple. 
Using the fixed volume form
$d\tau_1\wedge d\tau_2\wedge d\tau_3$, the Grothendieck residue \eqref{eq:grothendieckresnz} gives,
\begin{align}\label{eq:KK5-origin-residues}
 \mathcal \psi_{5}^{\rm KK}(\Lambda)
 &= \oint_{\tau=0} d\tau_1d\tau_2d\tau_3~ F_{5,g}^{-+-+-}(\tau)  \notag\\
 &=\frac{\delta^3\!\left(\sum_{i=1}^{5}\mathbf p_i\right) \langle45\rangle}{4}
 \sum_{r=1}^{20}
 \frac{ F_{5,g}^{-+-+-}(\tau) ~g_i(\tau) \ell_a(\tau)\ell_b(\tau)}
 {
  \det\!\left[
   \dfrac{\partial(g_i,\ell_a,\ell_b)}
         {\partial(\tau_1,\tau_2,\tau_3)}
  \right]}\Bigg|_{\tau=0} .
\end{align}
After summing the twenty contributions and
simplifying with the spinor-helicity identities, the
recorded uniform prescription has the leading total-energy
pole
\begin{equation}\label{eq:KK5-flat-pole}
 \mathcal R_{5,0}^{\rm KK}(\Lambda)
 =
 -\frac{5}{2E}\,
 \frac{\langle\bar2\bar4\rangle^4}
 {\langle\bar1\bar2\rangle\langle\bar2\bar3\rangle\langle\bar3\bar4\rangle\langle\bar4\bar5\rangle\langle\bar5\bar1\rangle}\,
 \delta^3\!\left(\sum_{i=1}^{5}\mathbf p_i\right)
 +O(E^0).
\end{equation}
Consequently,
\begin{equation}\label{eq:KK5-flat-limit}
 \boxed{
 \lim_{E\to0}E\,\mathcal R_{5,0}^{\rm KK}(\Lambda)\sim -\frac52\,
 \frac{[24]^4}
 {[12][23][34][45][51]}\,.}
\end{equation}
Thus this prescription reproduces the Parke--Taylor spinor
structure, with coefficient $-5/2$ in the stated normalization.
It does not give the coefficient $1/4$ of the different
expression involving $3+2\chi_{ij}$. Finally, the sum in
\eqref{eq:KK5-origin-residues} specifies ordered local cycles
term by term. Its identification with a single physical
integration contour requires a separate contour prescription.

\subsection{Fixing the contour from the absence of spurious poles.}\label{subsec:absenceofspurious}

We illustrate how the contour prescription for the gluon
correlator can be obtained by demanding the absence of
unphysical singularities, without prior knowledge of the
explicit momentum-space answer. Consider the four-point
KK gluon correlator \eqref{eq:G4-KK} with helicity
configuration $(--++)$ and colour ordering $(1234)$,
\begin{equation}
F_{4,g}^{\rm KK}
=
\frac{c_{12}^{4}}{ST}
\left(
\frac{3}{S+T+U}
+\frac{1}{S+T-U}
-\frac{1}{-S+T+U}
-\frac{1}{S-T+U}
\right),
\label{eq:contourboot-kk}
\end{equation}
where
\begin{align}
S &= c_{13}c_{24}-c_{14}c_{23}, \nonumber\\
T &= c_{13}c_{24}-c_{12}c_{34}, \nonumber\\
U &= -c_{12}c_{34}-c_{14}c_{23}.
\end{align}
The $\tau$ parametrization on the right branch is given
by \cite{Arundine:2026cg}
\begin{equation}
c_{ij}(\tau)
=
\frac{\langle ij\rangle}{E}
+\frac{\tau}{2}\epsilon_{ijkl}
\langle\bar{k}\bar{l}\rangle,
\qquad
E=\sum_{i=1}^{4}k_i.
\label{eq:contourboot-chart}
\end{equation}
For convenience, we define
\begin{equation}
A=c_{13}c_{24},\qquad
B=c_{12}c_{34},\qquad
C=c_{14}c_{23},\qquad
q=A-B-C=-E\tau.
\end{equation}
Consequently, $S=B+q$, $T=C+q$, and the KK
correlator takes the form
\begin{equation}
F_{4,g}^{\rm KK}
=
\frac{c_{12}^{4}}{2ST}
\left(
\frac{3}{q}+\frac{1}{A}
+\frac{1}{B}+\frac{1}{C}
\right).
\label{eq:contourboot-kk-simple}
\end{equation}

It turns out that the poles in the $\tau$ plane  for the expression in \eqref{eq:contourboot-kk-simple} are located at
$\tau=0,\infty$, the two roots of $S=0$ and $T=0$,
and the zeros of $c_{ij}$. We denote the corresponding
residues of the full one-form
$F_{4,g}^{\rm KK}(\tau)d\tau$ by
$R_0,R_\infty,R_s,R_{\bar{s}},R_t,R_{\bar{t}}$
and $R_{ij}$, respectively, where \footnote{Residue about the pole $c_{12}(\tau)=0$ is zero as the presence of numerator $c_{12}^4$ cancels all the $c_{12}$ poles in the denominator.} $R_{12}=0$.
We introduce a general weighted sum of these residues,
\begin{align}
\mathcal{I}_4={}&
w_0R_0+w_\infty R_\infty
+w_sR_s+w_{\bar{s}}R_{\bar{s}}
+w_tR_t+w_{\bar{t}}R_{\bar{t}}
\nonumber\\
&+w_{13}R_{13}+w_{24}R_{24}
+w_{34}R_{34}+w_{14}R_{14}+w_{23}R_{23}.
\label{eq:contourboot-ansatz}
\end{align}
Our aim is to determine the weights $w_i$ by demanding
that the integrated correlator does not contain
spurious poles. 

Note that one can do the same procedure discussed here, for the reduced gluon correlator \eqref{eq:G4-reduced} and find these weights around the residue to be 1, to match with the 1,3 and 2,4 leg discontinuity.

\emph{Allowed poles:}
For the discontinuity $\operatorname{Disc}_{13}
\psi_4^{--++}$, the allowed partial-energy poles are
\begin{align}
s\text{-channel}:&\qquad
\pm k_1+k_2+k_s=0,\qquad
\pm k_3+k_4+k_s=0,
\nonumber\\
t\text{-channel}:&\qquad
\pm k_1+k_4+k_t=0,\qquad
k_2\pm k_3+k_t=0,
\label{eq:contourboot-allowed}
\end{align}
where $k_s=|\vec{k}_1+\vec{k}_2|$ and
$k_t=|\vec{k}_1+\vec{k}_4|$.
The allowed total-energy poles are
\begin{equation}
E=k_1+k_2+k_3+k_4=0,\qquad E-2k_1-2k_3=0.
\end{equation}
Apart from the poles listed in last two equations, all other poles are spurious and they must cancel out
\eqref{eq:contourboot-ansatz}.

\emph{Cancellation of spurious poles:}
Consider the forbidden energy pole $k_3+k_4-k_s=0$. We look for the poles which goes to zero as this energy pole goes to zero in \eqref{eq:contourboot-kk-simple}. Using the spinor-helicity identity
\begin{equation}
\langle34\rangle\langle\bar{3}\bar{4}\rangle
=(k_3+k_4+k_s)(k_3+k_4-k_s),
\end{equation}
we approach this locus along the component
$\langle34\rangle\rightarrow0$, keeping
$\langle\bar{3}\bar{4}\rangle\neq0$.
The poles which vanishes as the forbidden energy pole goes to zero is $c_{34}$ and S. In $\tau$ plane, there locations are given as,
\begin{equation}
\tau_{34}=-\frac{\langle34\rangle}
{E\langle\bar{1}\bar{2}\rangle},
\qquad
\bar{\tau}_s=
\frac{(k_1+k_2-k_s)(k_3+k_4-k_s)}
{E\langle\bar{1}\bar{2}\rangle
\langle\bar{3}\bar{4}\rangle}.
\end{equation}
As $k_3+k_4-k_s\rightarrow0$, both $\tau_{34}$
and $\bar{\tau}_s$ approach the origin.
Thus, the three poles $\{0,\bar{\tau}_s,\tau_{34}\}$
collide at $\tau=0$.

In this limit, the factors $q,B,S$ in the gluon
correlator \eqref{eq:contourboot-kk-simple}
vanish at the collision, whereas $A,C,T$ remain
generically non-zero. Expanding the vanishing
factors about $\tau=0$, we have
\begin{equation}
q=a\tau,\qquad
B=b+d\tau+\mathcal{O}(\tau^2),\qquad
S=b+(a+d)\tau+\mathcal{O}(\tau^2),
\end{equation}
where
\begin{equation}
a=-E,\qquad
b=\frac{\langle12\rangle\langle34\rangle}{E^2}.
\end{equation}
The part of the KK integrand \eqref{eq:contourboot-kk-simple} contributing to the divergent residues is then
\begin{align}
F_{4,sing}^{KK}
&=
\frac{K}{b+(a+d)\tau}
\left(\frac{3}{a\tau}+\frac{1}{b+d\tau}\right)d\tau
\nonumber\\
&=
\frac{K}{ab}
\left(
\frac{3}{\tau}
-\frac{2}{\tau+\frac{b}{a+d}}
-\frac{1}{\tau+\frac{b}{d}}
\right)d\tau,
\end{align}
where $K=(c_{12}^4/2T)|_{\tau=b=0}$ is regular
at the collision. The three terms correspond,
to leading order (in b), to the poles
$0,\bar{\tau}_s,\tau_{34}$, respectively.
Consequently, the singular part of the weighted
contour integral is
\begin{equation}
\mathcal{I}_{4,\rm sing}
=
\frac{K}{ab}
\left(3w_0-2w_{\bar{s}}-w_{34}\right).
\end{equation}
Since $\operatorname{Disc}_{13}\psi_4^{--++}$
does not contain a pole at $k_3+k_4-k_s=0$,
we demand its cancellation, which gives
\begin{equation}
\boxed{3w_0-2w_{\bar{s}}-w_{34}=0.}
\label{eq:contourboot-firstcondition}
\end{equation}

Similarly, by considering other forbidden singularities
and examining the corresponding collisions of poles
in the $\tau$ plane, including those at infinity
(using the coordinate $1/\tau$), we obtain the
following constraints:
\begin{equation}
\renewcommand{\arraystretch}{1.5}
\begin{array}{c|c|c}
\text{Forbidden locus}
&\text{Colliding poles}
&\text{Constraint}\\ \hline
k_3+k_4-k_s=0,\ \langle34\rangle=0
&0,\bar{s},34
&3w_0-2w_{\bar{s}}-w_{34}=0\\
k_1+k_4-k_t=0,\ \langle14\rangle=0
&0,\bar{t},14
&3w_0-2w_{\bar{t}}-w_{14}=0\\
k_2+k_3-k_t=0,\ \langle23\rangle=0
&0,\bar{t},23
&3w_0-2w_{\bar{t}}-w_{23}=0\\
k_1+k_2-k_s=0,\ \langle\bar{1}\bar{2}\rangle=0
&\infty,s,34
&3w_\infty-2w_s-w_{34}=0\\
k_1+k_4-k_t=0,\ \langle\bar{1}\bar{4}\rangle=0
&\infty,t,23
&3w_\infty-2w_t-w_{23}=0\\
k_1-k_2+k_s=0,\ \langle1\bar{2}\rangle=0
&\bar{s},13,14
&2w_{\bar{s}}-w_{13}-w_{14}=0\\
k_1-k_2+k_s=0,\ \langle2\bar{1}\rangle=0
&s,24,23
&2w_s-w_{24}-w_{23}=0
\end{array}
\label{eq:contourboot-constraints}
\end{equation}

Furthermore, the residues satisfy the global residue
theorem and two additional residue identities,
\begin{align}
&R_0+R_\infty+R_s+R_{\bar{s}}+R_t+R_{\bar{t}}
+R_{13}+R_{24}+R_{34}+R_{14}+R_{23}=0,
\nonumber\\
&R_s+R_{\bar{s}}+2R_{13}+2R_{24}-2R_{34}=0,
\nonumber\\
&R_t+R_{\bar{t}}+2R_{13}+2R_{24}
-2R_{14}-2R_{23}=0.
\label{eq:contourboot-identities}
\end{align}
The last two identities follow from applying the
residue theorem to differences of the three reduced
four-point gluon integrands associated with the
$S,T,U$ channels.

Solving the constraints
\eqref{eq:contourboot-constraints} for the weighted
sum \eqref{eq:contourboot-ansatz}, modulo the
identities \eqref{eq:contourboot-identities},
fixes the result up to an overall normalization.
Choosing the equivalent contour representative
$w_\infty=w_{34}=w_{14}=0$, we obtain
\begin{equation}
\boxed{
\mathcal{I}_4
=
w_0\left(
R_0+\frac{3}{2}R_{\bar{s}}
+\frac{3}{2}R_{\bar{t}}+3R_{13}
\right).
}
\end{equation}
The overall normalization is fixed by the flat-space
limit,
\begin{equation}
R_0=
\frac{3}{2E}
\frac{\langle12\rangle^4}
{\langle12\rangle\langle23\rangle
\langle34\rangle\langle41\rangle},
\end{equation}
which requires $w_0=2/3$ in the normalization
$\lim_{E\rightarrow0}E\mathcal{I}_4=\mathcal{M}_4$.
Hence, we obtain the contour prescription
\begin{equation}
\boxed{
\mathcal{I}_{13}
=
\frac{2}{3}R_0+R_{\bar{s}}+R_{\bar{t}}+2R_{13}
\ \propto\
\operatorname{Disc}_{13}\psi_4^{--++}.
}
\label{eq:contourboot-disc13}
\end{equation}
This agrees with the momentum space discontinuity of the gluon correlator given in \cite{Arundine:2026cg}. Thus, the relative weights of the residues are determined by demanding the absence of spurious poles, without using the explicit momentum-space expression of the correlator. 

The four-point analysis in Section~\ref{subsec:absenceofspurious}
provides a systematic prescription for choosing the contour
by demanding the absence of spurious momentum-space
singularities. We follow the same prescription at five
points, where the ordinary residues in the $\tau$ plane
are replaced by Grothendieck and iterated residues in the
three-dimensional $\tau$ space. By demanding the absence
of poles that are not allowed in the three-leg discontinuity
$\mathrm{Disc}_{135}\psi_5^{-+-+-}$, we obtain constraints
on the relative weights of the residues. Together with the
correct flat-space normalization, this provides a contour
prescription for converting the five-point Grassmannian
correlator to momentum space, without using the explicit
momentum-space expression as an input.

\subsection{$\mathrm{Disc}_{135}$ 5 gluon correlator to momentum space}
\label{sec:disc135-momentum}

We now convert the extended correlator \eqref{eq:extendedgluon5} to momentum space, following the same steps as in Section~\ref{sec:KKgluon5pointtomomentum}: we use the left-branch $\tau$ parametrization \eqref{eq:tauparaleftbr} with Jacobian $J_{5,L}=\langle45\rangle$, and evaluate the $\tau$ integrals as a weighted sum of Grothendieck residues \eqref{eq:grothendieckresnz}. The poles lie at $\tau=0$, on the lines in $\tau$ space where both factors of an exchange block vanish, at the points where these lines cross, and at a few isolated points coming from the contact term.

Let us comment that the rational factors in front of the residues are much simpler here than for the KK correlator, where weights such as $-\tfrac25,\tfrac{14}{5},-\tfrac85$ appeared, see \eqref{eq:KK5-D121-momentum}. For \eqref{eq:extendedgluon5} the only rational factors we encounter are
\begin{equation}
 \pm1,\qquad 2,\qquad \pm\tfrac23,\qquad \tfrac13 ,
\end{equation}
and their positions on each cut line are fixed by one common rule. We believe that the reason for using the rational factors while taking residues is coming due to the input of KK 4-point gluon correlator as input, which has also the similar factors while its conversion to momentum space. We leave it to understand it further in future.

Adding all the residues of the exchange terms and the contact terms, we find
\begin{equation}
 \boxed{-\frac18\oint_{\Gamma_{135}}d\tau_1\,d\tau_2\,d\tau_3\;\langle45\rangle\,F^{\rm ext}_{5,g}(\tau)=\frac{1}{32}\,\mathrm{Disc}_{k_1^2,k_3^2,k_5^2}\,\psi_5^{-+-+-},}
 \label{eq:disc135-result}
\end{equation}
where $\mathrm{Disc}_{k_1^2,k_3^2,k_5^2}\,\psi_5^{-+-+-}$ is the three leg discontinuity of the momentum-space five-gluon correlator given in \cite{Albayrak:2018tam, He:2026bwn}. We have verified \eqref{eq:disc135-result} numerically, to high precision, at many kinematic points. The details of the contour has been chosen with the physical requirement of the absence of spurious poles as was discussed in the Section \ref{subsec:absenceofspurious}.

\paragraph{Flat space limit.} The flat space limit is obtained from the Grothendieck residue at $\tau=0$, with one fixed ordering of the surfaces for all the terms. In this limit the exchange terms of \eqref{eq:extendedgluon5} cancel among themselves, and the leading total energy pole comes entirely from the contact term \eqref{eq:reduced5-contact}. It reproduces the Parke--Taylor amplitude and fixes the normalization $1/32$ in \eqref{eq:disc135-result}.

Here we have only stated the matching with the discontinuity of the momentum-space gluon correlator, without the technical details. The details of the analytic calculation will be presented in a Mathematica notebook in a future version.

\subsection{A channel-specific BCFW bridge at five points}\label{sec:BCFWbridge}
The BCFW bridge provides a systematic way to extend lower-point factorization data away from the factorization locus and reconstruct higher-point Grassmannian correlators. At four points, this locus has co-dimension one on Grassmannian and a single bridge parameter \cite{Bala:2026lvw} is enough to move away from it. We have obtained various four point correlators including the graviton 4 point correlator \cite{Bala:2026lvw} using this bridge. However, the five-point construction is more subtle. Cutting 5 point correlator lands onto a co-dimension 2 surface, see discussion near \eqref{eq:factoconstraintsformula}. As a result usual BCFW construction does not work. In this section we develop a BCFW like construction which reproduces results in \eqref{eq:Grassgluon5point} exactly under certain conditions as will be clear below.  

 \paragraph{Two parameter Bridge for 5 point:} Let us consider the Grassmannian correlator at the cut ($12|345$), which is obtained by taking discontinuity of the exchange leg $p_{12}$ and is given by eq \eqref{eq:upliftedCRRintegral},
 \begin{equation}
 {\operatorname{Disc}_{k_{12}^2}[\psi_5]
 =\int dC_5\,
 \delta(G_1^{(12)})\delta(G_2^{(12)})
 \delta^{10}(C_{5}\cdot\Lambda_5)\,\sum_{h=\pm1}F^{+h}_3 F^{-h}_4 ,}
\end{equation}
where, $G_1^{(12)}=c_{13}c_{24}-c_{14}c_{23},~~G_2^{(12)}=c_{13}c_{25}-c_{15}c_{23}$, are the support of two constraints and hence gives a co-dimension-2 locus on Grassmannian. We now introduce the deformation bridge to go away from the cut. Let us consider the Grassmannian representation of the 5 point correlators eq \eqref{eq:general-cosmological-grassmannian}, 
\begin{align}
    &\psi_5^{h_1,h_2,h_3,h_4,h_5}(\Lambda) = \int \frac{dC_5}{Vol(GL(5))} ~\delta(C_5\cdot\Lambda_5) \delta(C_5\cdot Q\cdot C_5^T) {F^{h_1,h_2,h_3,h_4,h_5}_5(C_5)}. 
\end{align}
Now, we introduce a deformation matrix $B^{-1}(z_1,z_2)$ on the external data $\Lambda_5$, and then reabsorb into the Grassmannian C by redefining it i.e.,
\begin{align}
    \Lambda\xrightarrow{} B^{-1}\cdot\Lambda, ~~C\xrightarrow{}C\cdot B, ~~\text{such that}~ C\cdot \Lambda \xrightarrow{}  C\cdot \Lambda ~~\text{and}\\~ C\cdot Q\cdot C^T\xrightarrow{} C\cdot B\cdot Q\cdot B^T\cdot C^T = C\cdot Q\cdot C^T\notag, 
\end{align}
which implies that the deformation B $\in O(n,n)$. So, the Grassmannian integral becomes,
\begin{align}
    &\psi_5^{h_1,h_2,h_3,h_4,h_5}(\hat\Lambda(z_1,z_2)) = \int \frac{dC_5}{Vol(GL(5))} ~\delta(C_5\cdot\Lambda_5) \delta(C_5\cdot Q\cdot C_5^T) {F^{h_1,h_2,h_3,h_4,h_5}_5\big(C_5(z_1,z_2)\big)}. 
\end{align}
To get to the undeformed correlator, we take out the residue about $z_1=z_2=0$,
 \begin{align}\label{eq:BCFWmultiplebridge}
    &\psi_5^{h_1,h_2,h_3,h_4,h_5}(\Lambda(z=0))\notag\\ &=\oint_{z_1,z_2=0} \frac{dz_1}{z_1}\frac{dz_2}{z_2} \psi_5(\Lambda(z_1,z_2)) \notag \\&=\oint_{z_1,z_2=0} \frac{dz_1}{z_1}\frac{dz_2}{z_2} \int dC_5 ~\delta(C_5\cdot\Lambda_5) {F^{h_1,h_2,h_3,h_4,h_5}_5(z_1, z_2)},\notag \\
    &=\int dC_5~\delta(C_5\cdot\Lambda_5)\bigg(\sum_{I}Res_{z_2=z^*_{2,I}}Res_{z_1=z^*_{1,I}} \frac{F^{h_1,h_2,h_3,h_4,h_5}_5(z_1,z_2)}{z_1 z_2 \text{Det}\big[\frac{\partial(\hat G_1^{I},\hat G_2^{I})}{\partial(z_1,z_2)}\big]} + B_{\infty}\bigg) \notag \\ 
    &=\int dC_5~\delta(C_5\cdot\Lambda_5)\bigg(\sum_{I}\sum_{h=\pm 1} \frac{F_3^{h_1,h_2,h}(z^*_{1,I},z^*_{2,I})F_4^{h_3,h_4,h_5,-h}(z^*_{1,I},z^*_{2,I})}{z^*_{1,I} z^*_{2,I} \text{Det}\big[\frac{\partial(\hat G_1^{I},\hat G_2^{I})}{\partial(z_1,z_2)}\big]\big|_{z_1=z^*_{1,I},z_2=z^*_{2,I}}} + B_{\infty}\bigg),
\end{align}
where, the integrals are done by using the Grothendieck residue, see Appendix \ref{app:Grothendieck} and~\cite{Griffiths:1978,Sogaard:2015dba} for a discussion. The residue is taken as usual at the deformed factorization point    $z^*_{1,I},z^*_{2,I}$ where the deformed surfaces ($\hat G_1^{I}, \hat G_2^{I}$)  intersect. The expression $\text{Det}\big[\frac{\partial(\hat G_1^I,\hat G_2^I)}{\partial(z_1,z_2)}\big]$ is the Jacobian to go from $z_1, z_2$ variables to $G_1, G_2$ variables.  Note that the deformation matrix should be chosen such that it deforms the two constraints of factorizations.

\paragraph{5 point gluon using the two parameter bridge:} We use the above discussed formalism to get the 5 point gluon correlator.  There  are two very important things to note, which will be useful, before we proceed to do calculation. First, the gluing procedure determines the factorization locus in the five-point Grassmannian associated with each cut, as discussed in Section~\ref{sec:facandglue}. Second, for each exchange diagram, one must identify the Grassmannian pole that vanishes on the corresponding factorization locus. The scalar analysis of Section~\ref{sec:scalarGrass} is particularly useful in this regard:
the Grassmannian representation of each scalar exchange diagram
provides precisely the diagram-dependent pole required for the gluon
correlator.

Now, let us look at the $(12|345)$ cut and gluing in the Appendix \ref{app:right-rightgluing5point}. Equation \eqref{eq:upliftedCRRintegral} represents the locus of factorization in the Grassmannian,
      \begin{align}\label{eq:12|345factorizationlocus}
          G_1^{(12)}=c_{13}c_{24}-c_{14}c_{23},~~G_2^{(12)}=c_{13}c_{25}-c_{15}c_{23}.
      \end{align}
The gauged fixed Grassmannian matrix \eqref{eq:ambient-RR-chart} is given by, 
\begin{equation}\label{eq:BCFWundeformedchart}
 C_{5}=
 \begin{pmatrix}
1&0&c_{13}&c_{14}&c_{15}&0&c_{12}&0&0&0\\
 0&1&c_{23}&c_{24}&c_{25}&-c_{12}&0&0&0&0\\
 0&0&0&-c_{34}&-c_{35}&-c_{13}&-c_{23}&1&0&0\\
 0&0&c_{34}&0&-c_{45}&-c_{14}&-c_{24}&0&1&0\\
 0&0&c_{35}&c_{45}&0&-c_{15}&-c_{25}&0&0&1
 \end{pmatrix},
\end{equation}
where $C_5$ is represented by labeling its columns as $\{\bar1 \bar2\bar3\bar4\bar512345\}.$

From the exercise of scalar 5 point in Section \ref{sec:scalarGrass}, we found that at cut $(12|345)$, both $D_{12}$ and $D_{34}$ goes to zero as a result of $\{G_1^{(12)}, G_2^{(12)}\}=0$, representing two different diagrams. 
However here we focus on $D_{34}$ channel by introducing deformation parameters $z_1,z_2$, such that  $ G_{1}^{(12)}$,  $G_{2}^{(12)}$ and $D_{34}$ gets deformed, sharing the same location in the ($z_1$-$z_2$) plane. 
    Let us define a deformation matrix, 
         \begin{align}
             B(z_1,z_2)\equiv\begin{pmatrix}
                 A &&0_{5\times5} \\
                 0_{5\times5} && (A^{-1})^T
             \end{pmatrix}, ~~~\text{where}~~ A= \mathbf 1_{5\times 5}+z_1 E_{53}+z_2 E_{25}, ~~(E_{ij})_{kl}= \delta_{ik}\delta_{jl}.
         \end{align}
$(E_{ij})_{kl}$ are the matrix elements of the matrix $E_{ij}$ with $\{i,j,k,l\}=1,2,3,4,5.$ The action of B on $C_5$ and $\Lambda_5$ is given as $C_5\xrightarrow{} C_5\cdot B(z_1,z_2)$ and $\Lambda_5\xrightarrow{}  B^{-1}(z_1,z_2)\cdot\Lambda_5$. The action of the deformation B, on the columns of the matrix C is given by,
 \begin{align}
     (\bar3) \xrightarrow{} (\bar3)+z_1 (\bar5),~~ (\bar5) \xrightarrow{} (\bar5) + z_2 (\bar2), (5) \xrightarrow{} (5)-z_1 (3),~~ (2) \xrightarrow{} (2) - z_2 (5)+z_1 z_2 (3). 
 \end{align}
Therefore, the deformed Grassmannian matrix \footnote{Applying deformation B, takes the C out of the chart \eqref{eq:BCFWundeformedchart}. We can apply a row operation $R=\mathbf 1_{5\times5}+z_1 E_{35}$, with det[R]=1, such that $R\cdot \hat C(z_1,z_2)$ brings it to the current chart. } is given by,
\begin{align}
\hat{C}_5=
\left(
\begin{array}{cccccccccc}
1&0&c_{13}+c_{15}z_1&c_{14}&c_{15}
 &0&c_{12}&0&0&0\\
0&1&c_{23}+c_{25}z_1&c_{24}&c_{25}+z_2
 &-c_{12}&0&0&0&0\\
0&0&0&-(c_{34}-c_{45}z_1)&-c_{35}
 &-(c_{13}+c_{15}z_1)&-(c_{23}+c_{25}z_1)&1&0&0\\
0&0&c_{34}-c_{45}z_1&0&-c_{45}
 &-c_{14}&-c_{24}&0&1&0\\
0&0&c_{35}&c_{45}&0
 &-c_{15}&-(c_{25}+z_2)&0&0&1
\end{array}
\right).
\end{align}
The action of deformation on G's and $D_{34}$ are given by,
 \begin{align}
     &\hat G_1^{(12)}(z)= G_{1}^{(12)} + (c_{15}c_{24}-c_{14}c_{25})z_1, ~~\hat G_2^{(12)}(z)=G_{2}^{(12)} + (c_{13}z_2+c_{15} z_1z_2), \notag \\
     &\hat D_{34}=(\bar3 \bar4345)(z)(\bar3 \bar434\bar5)(z)=[(\bar3 \bar4345)+(c_{24}c_{15}-c_{14}c_{25})z_1] \notag \\
     &\qquad\qquad\qquad\qquad\qquad\qquad\qquad[(\bar3 \bar434\bar5)+z_2(c_{14}c_{35}-c_{13}c_{45})-c_{15}c_{45}z_1z_2].
 \end{align}
Note that the location of zeroes of  $G_1, G_2$ and the simultaneous zeros of the two factors of the exchange pole ($D_{34}$) are the same
and is given by , 
    \begin{align}
        z_1^*=\frac{-c_{14}c_{23}+c_{13}c_{24}}{-c_{15}c_{24}+c_{14}c_{25}}, ~~z_{2}^*= \frac{c_{15}c_{24}-c_{14}c_{25}}{c_{14}}.
    \end{align}
At the factorization the lower point gluon correlators for the channel $D_{34}$ are given by,
 \begin{equation}
  F_{3,\text{gluon}}(1^-,2^+,s^-) = \frac{(1\,\bar2\,s)^2}
  {(1\,\bar1\,2)(\bar2\,s\,\bar s)},
  \qquad
  F_{3,\text{gluon}}(1^-,2^+,s^+) =\frac{(1\,\bar2\,\bar s)^2}
  {(1\,\bar1\,2)(\bar2\,s\,\bar s)} ,
\end{equation}
and
\begin{equation}
  F_{4,gluon}(3^-,4^+,5^-,s^\pm) = \frac{H_{4,\pm}^2}
  {(S+T+U)(S+T-U)}
  \left(\frac{1}{S}
  \right),
\end{equation}
where, \begin{equation}
  H_{4,+}=(3~\bar4~ 5~ \bar s),~ H_{4,-}=(3~\bar4~ 5~ s),~ S=(\bar3\,\bar4\,3\,4),~
  T=(\bar3\,\bar s\,3\,s),
  ~ U=(\bar3\,\bar5\,3\,5).
\end{equation}

Hence, using the eq \eqref{eq:BCFWmultiplebridge}, the gluon correlator in terms of the lower point correlators is given by,
   \begin{align}
       &F_{5,\text{gluon}}^{(12)-5-(34)} \notag \\&= \frac{(\hat F_{3}^{-+-}\hat F_{4}^{-+-+}+ \hat F_{3}^{-++}\hat F_{4}^{-+--})}{z_1 z_2 Det\big[\frac{\partial(\hat F_1,\hat F_2)}{\partial(z_1,z_2)}\big]} \Bigg|_{z_1=z_1^*,z_2=z_2^*} \notag \\ 
       &=
\frac{
-c_{14}^{\,2}\bigl(c_{13}+c_{15}z_1\bigr)^2
}{
4 z_1 z_2c_{12}
\bigl(c_{15}c_{23}-c_{13}c_{25}\bigr)c_{35}
\bigl(c_{15}c_{34}-c_{14}c_{35}+c_{13}c_{45}\bigr)
\bigl(c_{23}+c_{25}z_1\bigr)
\bigl(-c_{14}c_{35}+c_{15}(c_{34}-c_{45}z_1)\bigr)
}\Bigg|_{z_i=z_i^*}\notag\\
&=
\frac{-c_{14}^{\,3}}
{
4c_{12}
\bigl(-c_{15}c_{24}+c_{14}c_{25}\bigr)c_{35}
\bigl(
c_{15}c_{23}c_{34}
-c_{13}c_{25}c_{34}
-c_{14}c_{23}c_{35}
+c_{13}c_{24}c_{35}
\bigr)
\bigl(
c_{25}c_{34}
-c_{24}c_{35}
+c_{23}c_{45}
\bigr)
}.
\end{align}
 The obtained expression exactly matches with the channel $D_{34}$ of the gluon correlator eq \eqref{eq:Grassgluon5point}
 \begin{align}
     \frac{(1\bar23\bar45)^2}{4 D_{34} W_{41}}.
 \end{align}
Hence, the deformation is able to reproduce the $D_{34}$ channel of the 5 point gluon correlator and rest of the terms can be obtained by cyclicity to give, 
\begin{align}
   F_{5,gluon}^{-+-+-}=
  \frac{(1\bar23\bar45)^2}{4}
  \bigg(\frac{1}{D_{12} W_{24}}+\frac{1}{D_{23} W_{35}}+\frac{1}{D_{34} W_{41}}+\frac{1}{D_{45}W_{52}}+\frac{1}{D_{51} W_{13}}  \bigg), 
\end{align}
which matches with the eq \eqref{eq:Grassgluon5point}, which has been obtained by gluing with demanding the different cut consistency.
   
We obtained the gluon correlator by doing a local deformation, capturing one pole at a time. It would be interesting to find a global deformation, which would capture all the poles. We leave this to understand it better in future work.   

\subsection{Correlators from Supersymmetry}
We use the $\mathcal{N}=2$ supersymmetry in the orthogonal Grassmannian \cite{Bala:2026hdm,Bala:2026bdx}, to get the color ordered correlators involving external scalars and gluons with the gluon exchange $F_5^{\bar OO\bar OOJ^-}$ using $F_5^{J^-J^+J^-J^+J^-}$ in the Grassmannian.

The supersymmetric correlators ($\Psi_n$) in $\mathcal N=2$, involving integer spin super currents \cite{Bala:2026bdx}, in terms of orthogonal Grassmannian is represented as,  
\begin{align}\label{SuperGrassmannianN}
\mathbf{\Psi}_n^{h_1\cdots h_n}=\int \frac{d^{n\times 2n}C}{\text{Vol}(\mathbb{GL}(n))}&\delta(C\cdot Q\cdot C^T)\delta(C\cdot\Lambda) \notag \\ &\Big[\hat{\delta}(C\cdot\Bar{\Xi}^{h_1\cdots h_n}) \mathcal{F}^{h_1\cdots h_n}(C)+\hat{\mathcal{U}}(C,\Bar{\Xi}^{h_1\cdots h_n}) \mathcal{G}^{h_1\cdots h_n}(C)\Big],  
\end{align}
where $\Xi$ is the $2n \times 2$ Grassmann phase space vectors containing $\xi$ and $\frac{\partial}{\partial\xi}$. The super correlator is a combination of two independent Grassmann valued objects $\delta(C\cdot \bar\Xi^{h_1\cdots h_n})$ and $\mathcal U(C, \bar\Xi^{h_1\cdots h_n})$, each ensures super-conformal symmetry. In the Grassmann coordinate expansion, each of these 2 blocks, contains coefficients of Grassmannian minors. Either of them is supported in the left or right branch.

One can show that the supersymmetric Grassmannian constraint
$\mathcal U(C\cdot\Xi^{-+-+-})$ in the $\mathcal N=2$ theory
\cite{Bala:2026bdx} is supported on the left branch. Since
$F_{J^-J^+J^-J^+J^-}$ is also supported on this branch,
the supersymmetric constraint relates the component correlators
$J^-J^+J^-J^+J^-$ and $\bar O O\bar O OJ^-$. The relation is given by,
\begin{equation}
F_{5,O}^{\bar O O\bar O OJ^-}(C)=
\mathcal P_O(C)\,
F_{5,g}^{-+-+-}(C),
\end{equation}
where, $ \mathcal P_O(C) ={(\bar1\,2\,\bar3\,4\,5)}/{(1\,\bar2\,3\,\bar4\,5)}.$

To obtain $F_{OOOOJ^-}$, let us use the gluon 5 point correlator \eqref{eq:5-gluongrassflatextended},
\begin{align}
     F_5^{\bar OO\bar OOJ^-}=\mathcal P_O(C) F_{5,g}^{-+-+-}&= \frac{(\bar1 2\bar345)}{(1\bar2 3\bar4 5)}\frac{(1\bar23\bar45)^2}{20} \sum_{i=1}^{5}
\frac{1}{D_{i,i+1}}
\left(
\frac{3}{W_{i+1,i+3}}
+\frac{2~W_{i,i+4}}{W_{i,i+3}\,W_{i+1,i+4}}
\right) , \notag\\
    &= \frac{(1 \bar23\bar45)(\bar12\bar34 5)}{20} \sum_{i=1}^{5}
\frac{1}{D_{i,i+1}}
\left(
\frac{3}{W_{i+1,i+3}}
+\frac{2~W_{i,i+4}}{W_{i,i+3}\,W_{i+1,i+4}}
\right).
\end{align}
One can check that the above obtained correlator is cut consistent to produce the correct lower point correlators. This is a nontrivial check of the obtained expression of the gluon correlator, as the inputs of the gluon 5 point and OOOOJ are completely different \footnote{$F_{OOOOJ}$ at the $12|345$ cut produce $F_{OOJ} \times F_{OOJJ}$, where the OOJJ expression has been obtained using the N=2 SUSY \cite{Bala:2026bdx}, for the four point.}. The above obtained correlator also gives the correct flat space limit after enclosing the $\tau=0$ pole using the Grothendieck residue, which is given by,
\begin{align}
    \text{Res}_{\tau=0}(F_5^{\bar OO\bar O OJ^-})= -\frac{1}{4}\frac{[13]^2[24]^2}{E[12][23][34][45][51]}.
\end{align}
The similar exercise can be performed for the KK gluon correlator \eqref{eq:five-gluon-integrand} as the input.
\section{Spinning Six Points}\label{sec:spinning6points}
We now follow the same procedure at six points as that of the five point. The scalar analysis in Section~3 gives the exchange poles for both the caterpillar and snowflake diagrams. We
use these poles to write the six-gluon correlator from gluing the lower point correlators and then organize its numerators using a six-point auxiliary potential.

\subsection{Six-point gluon correlator}
\label{sec:six-gluon}
In this section we discuss colour-ordered six-gluon correlator
with helicities $(1^-2^-3^-4^+5^-6^+)$ by gluing lower point correlators. The result below, reproduces the
correct lower-point correlators at every cut. The result is also flat space consistent, that is it produces appropriate MHV amplitude at the in the flat spacae limit. 

\paragraph{Result:}
The correlator is a sum over the fourteen exchange graphs of
Section~\ref{sec:six-point-scalar}. Six point correlator includes six caterpillars of type A, three each of
types B and B$'$, and two snowflakes,
\begin{equation}
 \boxed{\displaystyle
 F^{---+-+}_{6,\mathrm g}=\frac{(1\,2\,3\,\bar4\,5\,\bar6)^2}{8}
 \left[\sum_{i=1}^{6}\frac{A_i}{D_{A,i}}
 +\sum_{i=1}^{3}\left(\frac{B_i}{D_{B,i}}+\frac{B'_i}{D_{B',i}}\right)
 +\sum_{i=1}^{2}\frac{S_i}{D_{S,i}}\right],}.
 \label{eq:six-gluon-correlator}
\end{equation}
For simplicity let us introduce following notation for the legs representing each diagram: $(a,b,c,d,e,f)=(i,i+1,\ldots,i+5)$ with modulo six for each label.  The
poles are the scalar ones of Section~\ref{sec:six-point-scalar},
\begin{equation}
\begin{aligned}
 D_{A,i}
 &= (\bar a\,\bar b\,a\,b\,\bar c\,d)
    (\bar a\,\bar b\,a\,b\,c\,\bar d)
    (\bar a\,\bar b\,\bar c\,a\,b\,c),\\
 D_{B,i}
 &= (\bar a\,\bar b\,a\,b\,\bar c\,\bar f)
    (\bar a\,\bar b\,a\,b\,f\,c)
    (\bar a\,\bar b\,\bar c\,a\,b\,c),\\
 D_{B',i}
 &= (\bar a\,\bar b\,a\,b\,f\,c)
    (\bar a\,\bar b\,a\,b\,\bar c\,\bar f)
    (\bar f\,\bar a\,\bar b\,f\,a\,b),\\
 D_{S,i}
 &= \frac{
    (\bar c\,\bar d\,\bar e\,\bar f\,d\,c)
    (\bar c\,\bar d\,\bar e\,\bar f\,e\,f)
    (\bar a\,\bar b\,\bar e\,\bar f\,e\,f)}
    {(\bar a\,\bar b\,\bar c\,\bar d\,\bar e\,\bar f)^2}
    \\[-2pt]
 &\quad\times
 \Bigl\{
 (\bar a\,\bar b\,\bar c\,\bar d\,\bar e\,\bar f)
 \bigl[
   (\bar a\,\bar b\,\bar c\,a\,b\,c)
  +(\bar a\,\bar b\,\bar d\,a\,b\,d)
 \bigr] -2\,(\bar a\,\bar b\,\bar d\,\bar e\,\bar f\,d)
      (\bar c\,\bar d\,\bar e\,\bar f\,e\,f)
 \Bigr\}.
\end{aligned}
\label{eq:six-gluon-denominators}
\end{equation}

\paragraph{Building blocks:} We now write the numerators explicitly. Let us again introduce some notations: define $U=(1,\ldots,6)$ and $V=(\bar1,\ldots,\bar6)$, let $j\mapsto x$
denote putting column label $x$ in column $j$. The numerators are built from
\begin{equation}
\begin{aligned}
 W_{ij}
 &= \bigl(U[j\mapsto\bar i]\bigr)
    \bigl(V[\bar j\mapsto i]\bigr),
 \qquad i<j,\qquad W_{ji}=W_{ij},\\
 e_{ij}
 &= \bigl(U[i\mapsto\bar j]\bigr),
 \qquad i<j,\qquad e_{ji}=-e_{ij},
 \qquad e_{ii}=0,\\
 Q_{abcd}
 &= e_{ab}e_{cd}-e_{ac}e_{bd}+e_{ad}e_{bc},\\
 Y_{ab|cd|ef}
 &= \frac{e_{ab}e_{cd}e_{ef}}
 {(1\,2\,3\,4\,5\,6)^4}
 \Bigl(
 e_{ab}Q_{cdef}
 -e_{ac}Q_{bdef}
 +e_{ad}Q_{bcef}
 -e_{ae}Q_{bcdf}
 +e_{af}Q_{bcde}
 \Bigr).
\end{aligned}
\label{eq:six-gluon-blocks}
\end{equation}
For example, $W_{23}=(1\,2\,\bar2\,4\,5\,6)(\bar1\,\bar2\,2\,\bar4\,\bar5\,\bar6)$
and $e_{23}=(\bar1\,\bar 3\,3\,\bar4\,\bar5\,\bar6)$. The $W_{ij}$ are the
six-point versions of the five-point products \eqref{eq:five-gluon-blocks}.
Let us note that, each $Y$ is labelled by splitting the six legs into three pairs,
$\mathfrak m=ab|cd|ef$. The order of the pairs, and of the two labels in a
pair, does not matter. For example, fix one pair, say $(12)$. The remaining legs
$3,4,5,6$ can be paired in three ways, so exactly three $Y$'s contain
$(12)$, namely $Y_{12|34|56}$, $Y_{12|35|46}$ and $Y_{12|36|45}$. Their sum
gives $W_{12}$:
\begin{equation}
 Y_{12|34|56}+Y_{12|35|46}+Y_{12|36|45}=-W_{12},
 \qquad\text{and in general}\qquad
 \sum_{\mathfrak m\ni ij}Y_{\mathfrak m}=-W_{ij}.
 \label{eq:six-gluon-Xi}
\end{equation}
Thus each $W_{ij}$ splits into three pieces, one for each way of pairing the
other four legs, just as $\Sigma=\Delta_S+\Delta_T+\Delta_U$ splits into
three channels at four points. 
\paragraph{Numerators.}
For the caterpillars and snowflakes,
\begin{equation}
\begin{aligned}
 A_i&=-\frac{1}{W_{ae}}+\frac{1}{W_{af}}+\frac{1}{W_{be}}-\frac{1}{W_{bf}}
 -\frac{1}{Y_{ac|be|df}}+\frac{1}{Y_{ac|bf|de}}+\frac{1}{Y_{ae|bc|df}}
 -\frac{1}{Y_{af|bc|de}},\\
 B_i&=\frac{1}{W_{ad}}-\frac{1}{W_{ae}}-\frac{1}{W_{bd}}+\frac{1}{W_{be}}
 -\frac{1}{Y_{ad|bc|ef}}+\frac{1}{Y_{ae|bc|df}}+\frac{1}{Y_{ac|bd|ef}}
 -\frac{1}{Y_{ac|be|df}},\\
 B'_i&=\frac{1}{W_{ad}}-\frac{1}{W_{ae}}-\frac{1}{W_{bd}}+\frac{1}{W_{be}}
 -\frac{1}{Y_{ad|bf|ce}}+\frac{1}{Y_{ae|bf|cd}}+\frac{1}{Y_{af|bd|ce}}
 -\frac{1}{Y_{af|be|cd}},\\
 S_i&=-\frac{1}{Y_{ac|be|df}}+\frac{1}{Y_{ac|bf|de}}
 +\frac{1}{Y_{ad|be|cf}}-\frac{1}{Y_{ad|bf|ce}}
 +\frac{1}{Y_{ae|bc|df}}-\frac{1}{Y_{ae|bd|cf}}
 -\frac{1}{Y_{af|bc|de}}+\frac{1}{Y_{af|bd|ce}}.
\end{aligned}
\label{eq:six-gluon-numerators}
\end{equation}
Note that the introduction of Y poles, apart from W poles are necessary to get the correct lower point correlators at factorization. For example, let us do a $12|3456$ cut check of the $D_{A,1}$ pole using the left-right gluing \ref{app:left-rightgluing6point}, 
 \begin{align}\label{eq:A1termatcut12|3456}
     \frac{(123\bar 45\bar6)^2}{8}\frac{A_1}{D_{A,1}}\bigg|_{12|3456} &= F_g(1^-,2^-,s^-) F^{(s3)-4-(56)}_g(3^-,4^+,5^-,6^+,s^+) \notag \\
     & = \frac{F_g(1^-,2^-,s^-)}{4} \frac{(3\bar45\bar6\bar s)^2}{D_{s3}}\bigg[\frac{1}{W^{(5)}_{5s}}-\frac{1}{W^{(5)}_{6s}}+\frac{1}{W^{(5)}_{35}}-\frac{1}{W^{(5)}_{36}} \bigg], 
 \end{align}
where, $D_{s3}=(\bar s\bar3 s 3 4)(\bar s\bar3 s 3 \bar4)$ and $W^{(5)}$ is represented by the definition given in eq \eqref{eq:five-gluon-blocks} for the ordering $\{3,4,5,6,s\}$. The first two $W^{(5)}$'s in \eqref{eq:A1termatcut12|3456} is reproduced by 4 of the 6-point $W^{(6)}$'s in $A_1$ and the next two $W^{(5)}$'s is obtained by the four Y terms. One can show that, using any of the W term is not sufficient to produce all the W terms of the 5 point gluon correlator at the factorization.
\paragraph{Color--kinematics duality.}
In flat space, color--kinematics duality requires the kinematic numerators to obey the same Jacobi identities as the color factors~\cite{Bern:2008qj,Bern:2019prr}. All numerators in \eqref{eq:six-gluon-numerators} can also be generated by a single caterpillar
function using the color Jacobi identity. In order to show that, we setup the following notations. 

For labels $(a,b,c,d,e,f)= (i,i+1,\cdots,i+5)$, define
\begin{equation}
\begin{aligned}
N(ab|c|d|ef) \;= -\frac{1}{W_{ae}}+\frac{1}{W_{af}}+\frac{1}{W_{be}}-\frac{1}{W_{bf}}-\frac{1}{Y_{ac|be|df}}+\frac{1}{Y_{ac|bf|de}}+\frac{1}{Y_{ae|bc|df}}-\frac{1}{Y_{af|bc|de}}\,,
\end{aligned}
\label{eq:six-gluon-Ncat}
\end{equation}
which is the numerator of the caterpillar $(ab)$--$c$--$d$--$(ef)$. $N$ obeys some of the identities
\begin{align}
&N(ba|c|d|ef)=-N(ab|c|d|ef)\,, N(ab|c|d|fe)=-N(ab|c|d|ef)\,,
N(ef|d|c|ab)=N(ab|c|d|ef)\,, \label{eq:ck-sym}\\
&N(ab|c|d|ef)+N(bc|a|d|ef)+N(ca|b|d|ef)=0\,, \label{eq:ck-jac-outer}\\
&N(ab|c|d|ef)-N(ab|d|c|ef)=S(ab|cd|ef).
\label{eq:ck-jac-inner}
\end{align}
Here $S(ab|cd|ef)$ is the snowflake numerator,
\begin{equation}
\begin{aligned}
S(ab|cd|ef)=&-\frac{1}{Y_{ac|be|df}}+\frac{1}{Y_{ac|bf|de}}+\frac{1}{Y_{ad|be|cf}}-\frac{1}{Y_{ad|bf|ce}}\\&+\frac{1}{Y_{ae|bc|df}}-\frac{1}{Y_{ae|bd|cf}}-\frac{1}{Y_{af|bc|de}}+\frac{1}{Y_{af|bd|ce}}.
\end{aligned}
\end{equation}
Note that the snowflakes numerator obtained from the caterpillar numerator is a result of satisfying the color Jacobi identity which has been discussed below. 

Let us observe the identities followed by the 6 point color factors,
\begin{equation}
c(ab|c|d|ef)=f^{abx}f^{xcy}f^{ydz}f^{zef}\,,\qquad
c_S(ab|cd|ef)=f^{abx}f^{cdy}f^{efz}f^{xyz}\,.
\end{equation}
One can show that, the Jacobi identity on the line joining the cherry $(ab)$ to $c$, $f^{abx}f^{xcy}+f^{bcx}f^{xay}+f^{cax}f^{xby}=0$, is the color version of \eqref{eq:ck-jac-outer}. On the middle line joining c to d it reads $f^{xcy}f^{ydz}-f^{xdy}f^{ycz}=f^{cdw}f^{xwz}$, so that
\begin{equation}
c(ab|c|d|ef)-c(ab|d|c|ef)=c_S(ab|cd|ef)\,,
\end{equation}
is the color version of \eqref{eq:ck-jac-inner}. 
Hence the kinematic numerators satisfy the same algebra as the color factors, as for the cosmological correlators of~\cite{bala2026color}.

\paragraph{Auxiliary potential:} It is interesting to note that, as at five points, all numerators follow from one potential, a similar case holds true for the 6 point case as well. Let
$\Xi_{ij}=\sum_{\mathfrak m\ni ij}Y_{\mathfrak m}$, so that
$\Xi_{ij}=-W_{ij}$ by \eqref{eq:six-gluon-Xi}, and define
\begin{equation}
 \Phi_6=-\frac18\Bigl(\sum_{\mathfrak m}\log Y_{\mathfrak m}
 +\sum_{i<j}\log\Xi_{ij}\Bigr),
 \qquad
 \frac{\partial\Phi_6}{\partial Y_{\mathfrak m}}
 =\frac18\Bigl(\sum_{ij\in\mathfrak m}\frac{1}{W_{ij}}
 -\frac{1}{Y_{\mathfrak m}}\Bigr),
 \label{eq:six-gluon-potential}
\end{equation}
treating the fifteen $Y_{\mathfrak m}$ as independent. Up to a constant,
$\Phi_6$ is $-\frac18$ times the logarithm of the product of all fifteen
$Y_{\mathfrak m}$ and all fifteen $W_{ij}$. To the caterpillar
$(ab)$--$c$--$d$--$(ef)$ we associate
\begin{equation}
 \mathcal D_{abcdef}
 =-\partial_{Y_{ae|bc|df}}+\partial_{Y_{af|bc|de}}
  +\partial_{Y_{be|ac|df}}-\partial_{Y_{bf|ac|de}} .
 \label{eq:six-gluon-derivative}
\end{equation}
Then
\begin{equation}
 A_i=8\,\mathcal D_{abcdef}\Phi_6,\quad
 B_i=-8\,\mathcal D_{abcfde}\Phi_6,\quad
 B'_i=-8\,\mathcal D_{abfcde}\Phi_6,\quad
 S_i=8\bigl(\mathcal D_{abcdef}-\mathcal D_{abdcef}\bigr)\Phi_6 .
 \label{eq:six-gluon-from-potential}
\end{equation}
So, each numerator is the derivative of $\Phi_6.$ 

Unlike at five points, these derivatives are still formal. The fifteen $Y_{\mathfrak m}$ obey algebraic relations on the Grassmannian, and the directions $\mathcal D$ do not preserve them, so the derivatives depend on writing $\Phi_6$ in terms of the $Y_{\mathfrak m}$. Finding coordinates in which they become genuine directions, as the loops are at five points, is left for future work.
\section{Pfaffian variables and an $n$-point auxiliary potential conjecture}
\label{sec:pfaffian-potential-npoint}

Aim of this section is to figure out a n-point version of the auxiliary potential.
Although the potentials in terms of the maximal minors, at four \cite{Bala:2026jsj}, five \eqref{eq:five-gluon-potential} and six points \eqref{eq:six-gluon-potential} look different, in a suitable language there is an interesting pattern which one can exploit to make a conjecture for the n-point case. 

For simplicity let us work in the chart
$C=(c\,|\,I_n)$ with $c^{\mathsf T}=-c.$ The Pfaffians of the matrix c are defined by,
\begin{equation}
 Pf(c) =\{ 1, \{p_{ab}\}, \{p_{abcd}\}, \cdots, \{p_S\} \},
\end{equation}
where $p_{ab}$ and $p_{abcd}$ represent the Pfaffians of the two and four set of the columns of the matrix c, while $p_S$ represent n or n-1 even set of the columns of the matrix c, depending on whether n is even or odd respectively. One can write the scalar potential for n=4, n=5 and n=6 using the Pfaffians as the building blocks,
\begin{equation}
\begin{aligned}
 n=4: &\quad W_{ab}=\pm p_{abcd}p_{ab}p_{cd},\\
 n=5:&\quad W_{ab}=\mp\,p_{ab}\,p_{\hat a}\,p_{\hat b},
            \qquad p_{\hat a}\equiv p_{\{1,\ldots,5\}\setminus a},\\
 n=6:&\quad W_{ij}=p_{ij}\,p_{klmn}\,p_{ijklmn}~~\forall~ i<j,\qquad
   Y_{ab|cd|ef}=p_{ab}\,p_{cd}\,p_{ef} \;p_{abcdef}.
\end{aligned}
\label{eq:pfaffian-dictionary}
\end{equation}
Let us note that,  for each of the Pfaffian blocks defined in \eqref{eq:pfaffian-dictionary}, each column appears twice \footnote{For four labels $K=\{k,l,m,n\}$ and the complementary set
$A$, the Pfaffian Plucker relations are
\begin{align}
 p_Ap_{A\cup K}
 &=p_{A\cup\{k,l\}}p_{A\cup\{m,n\}}
   -p_{A\cup\{k,m\}}p_{A\cup\{l,n\}}
   +p_{A\cup\{k,n\}}p_{A\cup\{l,m\}}, && n\ \text{even},\\
 p_{A\cup\{k\}}p_{A\cup\{l,m,n\}}
 &-p_{A\cup\{l\}}p_{A\cup\{k,m,n\}}
  +p_{A\cup\{m\}}p_{A\cup\{k,l,n\}}
  -p_{A\cup\{n\}}p_{A\cup\{k,l,m\}}=0, && n\ \text{odd}.
\end{align}
Multiplying each relation by $p_K$ results into equations which contains every external label exactly twice. Hence, this way it can be shown that there are linear constraints among the Pfaffian blocks. It is easy to show that 
for n-point correlator $\frac{n(n-3)}{2}+1$  of independent such Pfaffian blocks can appear.}. Below we'll be constructing auxiliary potential in terms of  Pfaffian blocks defined in \eqref{eq:pfaffian-dictionary}.

\paragraph{Four points:} At four point there are 3 such Pfaffian blocks given by
\begin{equation}
 \begin{gathered}
 P_S=p_{1234}p_{12}p_{34},\qquad P_T=p_{1234}p_{14}p_{23},\qquad
 P_U=-p_{1234}p_{13}p_{24},
 \end{gathered}
 \label{eq:pfaffian-three-point-blocks}
\end{equation}
one can define the potential \cite{Bala:2026jsj}, 
\begin{align}
    \Phi_4= -\frac{1}{2} \sum_{I=S,T,U} \text{log}~ |P_I|.
\end{align}
It is easy to find the gluon four point function using this potential using derivatives as was done in \cite{Bala:2026jsj}. In these variables, the derivatives are defined as
$D_S=4P_0(\partial_{P_T}-\partial_{P_U})$, with $D_T$ and $D_U$ obtained by
cycling the labels, where $P_0 \equiv P_S+P_T+P_U= p_{1234}^2$. The directional derivatives are defined to hold $P_0$ fixed and are thus defined on a 2-d surface rather than 3-d surface, as was the case for \cite{Bala:2026jsj}. We can as well, following our previous work~\cite{Bala:2026jsj}, use $u_I=P_I/P_0$.
Then $u_S+u_T+u_U=1$, and $\Phi_4=-\tfrac12\log|u_Su_Tu_U|$ lives on the
two-dimensional projective slice.

\paragraph{Five points.}
Given the ten Pfaffian blocks,
\begin{equation}
 W_{ab}=(-1)^{a+b+1}p_{ab}p_{\hat a}p_{\hat b},
 \qquad a<b,\qquad
 \hat a=\{1,\ldots,5\}\setminus\{a\},
 \qquad W_{ba}=-W_{ab},
 \label{eq:pfaffian-five-point-blocks}
\end{equation}
one can define the potential \eqref{eq:five-gluon-potential},
\begin{equation}
 \Phi_5=-\frac14\sum_{a<b}\log|W_{ab}|.
 \label{eq:pfaffian-five-point-potential}
\end{equation}
The Pfaffian blocks satisfy the linear constraints,
\begin{equation}
 \sum_{b\ne a}W_{ab}=0,\qquad a=1,\ldots,5.
 \label{eq:pfaffian-five-point-constraints}
\end{equation}
Only four of these equations are independent, since their sum vanishes by anti symmetry. 
Thus the potential $\Phi_5$ lives on a block space of dimension $10-4=6$.

\paragraph{Six points.}
Given the fifteen $W$ blocks and the fifteen $Y$ blocks,
\begin{align}
 W_{ij}&=(-1)^{i+j}p_{ij}p_{klmn}p_{ijklmn}, \qquad  \forall i<j,\\
 Y_{ab|cd|ef}&=p_{abcd}p_{abef}p_{cdef},
 \label{eq:pfaffian-six-point-blocks}
\end{align}
one can define the potential \eqref{eq:six-gluon-potential},
\begin{equation}
 \Phi_6=-\frac18\left[
 \sum_{i<j}\log|W_{ij}|+
 \sum_{\mathfrak m}\log|Y_{\mathfrak m}|
 \right],
 \label{eq:pfaffian-six-point-potential}
\end{equation}
where the second sum is over the fifteen pairings.

The linear constraints express each $W_{ij}$ in terms of three $Y$ blocks.
With $k<l<m<n$ the complementary labels and all Pfaffian labels sorted,
they are
\begin{equation}
 -W_{ij}
 =Y_{ij|kl|mn}+Y_{ij|km|ln}+Y_{ij|kn|lm}.
 \label{eq:pfaffian-six-point-linear-constraints}
\end{equation}
There are fifteen independent equations of this form, one for each pair
$ij$. For example, the equation for $ij=12$ is
$-W_{12}=Y_{12|34|56}-Y_{12|35|46}+Y_{12|36|45}$.

There are also five independent product relations among the Y-blocks, which allow us to solve for $Y_9,Y_{11},Y_{12},Y_{14},Y_{15}$ in terms of
the other ten. Thus $\Phi_6$ lives on a Pfaffian block space of dimension $30-15-5=10$. 

\paragraph{The $n$-point conjecture.}
Observing the pattern at the level of the lower point auxiliary potential, we can conjecture the general structure of the n-point auxiliary potential. 

We choose the set $\mathcal X_n$ of Pfaffian blocks, each a product of three Pfaffians in which every leg appears twice. The lower-point pattern suggests
\begin{equation}
 \boxed{\displaystyle \Phi_n=-2^{3-n}\sum_{X\in\mathcal X_n}\log|X|} 
 \label{eq:n-point-potential-conjecture}
\end{equation}where $X$ contains all possible Pfaffians as in  \eqref{eq:pfaffian-dictionary} for $n-$point function. Using this scalar potential to get the higher point correlators, along with understanding the structure of directional derivatives and its closure and perform various consistency checks is left for the future work.
\section{Discussion}\label{sec:discussion}
This work takes a first step toward an all-multiplicity cosmological Parke–Taylor formula. Various structural lessons emerge from our higher-point analysis. First, lower-point sewing still fixes the pole geometry, even though the  cuts localize on higher-codimension loci. Second, the spinning numerators follow from a single scalar potential. The kinematic Jacobi identities hold at the level of numerators, and the  full Kleiss–Kuijf symmetry holds upto some orientation issue. At the same time, six-point snowflakes and NMHV gluons open up key geometric subtleties. We believe if we can resolve the six point subtlety, it would be easy to get to n-point functions. Resolving these bottlenecks opens several concrete directions for future work

\paragraph{BCFW:}
At four points a single deformation \cite{Bala:2026lvw} moves the correlator off its codimension-one factorization locus and reconstructs it from residues. At five points the locus has codimension-two, and we have constructed two-parameter deformations that reproduce each channel separately. What is missing is a single global deformation whose residues capture all channels at once, which would turn the bridge into a genuine recursion relation.

\paragraph{Auxiliary potential at $n$ points:}
We gave a natural conjecture of an auxiliary potential \eqref{eq:n-point-potential-conjecture} for $n$ points in terms of the logarithm of the product Pfaffians. The next direction is to do various checks on it reproducibility of the higher point correlators ($n\geq6$) along with MHV and NMHV sectors, with verifying various properties like, color kinematic Jacobi identity, double copy, the closure of the directional derivatives, matching with various factorization cuts, flat space limits, exact matching with the momentum space expression etc.

\paragraph{Geometry:}
At three and four points the gluon correlators has been shown to have a positive geometry description \cite{Bala:2026lvw, Arundine:2026qqg}. In earlier works, we also found a positive geometry description of the auxiliary potential for the four points on a projective triangle, which produced the gluon, graviton and spin-s correlator. Finding such geometrical interpretation of the gluon correlators and for the auxiliary potential would be very interesting to get to the higher point correlators.

\paragraph{Loops:}
 Cosmological cutting rules have been derived for loops in~\cite{Melville:2021lst}.  Using these in Grassmannian, one may start to glue two legs of the six-point correlator, with opposite spinors and an integral over them, should give a one-loop four-point integrand. Unlike tree-level sewing, the glued legs now belong to the same Grassmannian. There have been several works on loop integrands in flat-space Grassmannians, both in four dimensions~\cite{Arkani-Hamed:2010zjl} and for the orthogonal Grassmannian of ABJM theory~\cite{Huang:2014xza}. 

\paragraph{Momentum space and the integration contour:}
For the five-gluon expression, the specified weighted residue
prescription reproduces the all-leg discontinuity of the
momentum-space result. A derivation of the physical contour
remains necessary. The disc-diagram expansion of~\cite{Nabavi:2026zyk}, whose terms are expected to correspond to Grassmannian residues, may provide a guide. It should explain the relative residue
weights, determine whether they are universal, and clarify
which additional information is needed to reconstruct the
full momentum-space correlator.

\paragraph{Double copy:}
The corrected five-graviton numerator is quadratic in the
building blocks entering the gluon numerators, with the square
terms canceling to leave only cross terms. This suggests a
possible double-copy structure. An important question is whether it can be organized into a Grassmannian analogue of the double copy~\cite{Bern:2008qj,Bern:2019prr} or of the KLT relations~\cite{Kawai:1985xq}, with a kernel that combines gluon orderings and accounts for the orientation of exchange poles. For (A)dS correlators, double-copy structures have been discussed in~\cite{Armstrong:2020woi,Albayrak:2020fyp,Herderschee:2022ntr,Jain:2021qcl,CarrilloGonzalez:2026phk}.

\paragraph{Solving Casimir equation:}
Our scalar construction concerns the homogeneous sector with
external conformally coupled scalars of dimension $\Delta=2$.
Extending it to the full inhomogeneous Casimir equation requires the contact sources and boundary conditions to be included. This can introduce logarithmic contributions and would allow a study of more general external fields and massive exchanges, building on the four-point analysis
\cite{Arundine:2026myr}. Extending this treatment to spinning
correlators is another natural direction.

\paragraph{Supersymmetry and higher spin:}
We have shown how super-Grassmannian relates the five-gluon correlator to correlators with lower-spin external fields. Extending this to all helicity sectors, along with $\mathcal N=4$ with different components of the multiplet remains to be found. It would be interesting to use the $\mathcal{N}=4$ super-Grassmannian to connect with tree and loop level  supergluon correlators on AdS$_4$ with half-BPS Dirichlet boundary conditions \cite{Nocchi:2026ir}. Generalising the Grassmannian to higher dimensions would also allow contact with the  supergluon amplitude in AdS$_5$ \cite{Alday:2023six}.

For spin $s\geq3$ there is no flat-space amplitude to provide the input to fix the Grassmannian correlators while gluing. Whether the auxiliary potential, together with conformal invariance, determines these correlators uniquely, and how they relate to theories with an infinite tower of spins \cite{De:2026shn,De:2026stn}, remains to be understood.

\section*{Acknowledgment}

AB acknowledges a UGC-SRF fellowship. We would like to thank V. Sri Siddarthan and Vibhor Singh for useful discussions. We would like to acknowledge our debt to the people of India for their steady support of research in the basic sciences.

\section*{AI usage}During the preparation of this work, the authors used Claude Opus 5.5 and ChatGPT to improve English phrasing, refine the presentation of arguments, and cross-check calculations. All equations, derivations, and physical conclusions were independently verified by the authors, who take full responsibility for the content of this paper.

\appendix
\section*{\Large Appendix}

\section{Gluing for 5 point and 6 point Grassmannian}\label{app:GluinginOGr}

For the 5 point correlators, we can glue two lower point correlators in two ways, either a three-point to a four-point correlator, or a four-point to a three-point Grassmannian correlator.
For the 6 point we make the choice of gluing three-point $\times$ five point correlator. For gluing 5 point gluon we choose to glue the right and the right branch support for the lower point correlators. For gluing gluon 6 point, we choose the left-right branch gluing.

\subsection{Right-Right gluing, 5 point}\label{app:right-rightgluing5point}
For the JJJJJ and OOOOJ we glue a three-point right-branch cell to a four-point right-branch cell.  
\paragraph{$\textbf{(12}|\textbf{345)}$ cut:} We first work in the $(12|345)$ channel.  The lower-point matrices are
\begin{equation}
 C_{3}^{12s}=
 \begin{pmatrix}
 1&0&0&0&c_{12}&c_{1s}\\
 0&1&0&-c_{12}&0&c_{2s}\\
 0&0&1&-c_{1s}&-c_{2s}&0
 \end{pmatrix} \text{and}~ C_{4}^{345s}=
 \begin{pmatrix}
 0&-c_{34}&-c_{35}&-c_{3\bar s}&1&0&0&0\\
 c_{34}&0&-c_{45}&-c_{4\bar s}&0&1&0&0\\
 c_{35}&c_{45}&0&-c_{5\bar s}&0&0&1&0\\
 c_{3\bar s}&c_{4\bar s}&c_{5\bar s}&0&0&0&0&1
 \end{pmatrix},
\end{equation}
where the columns are labelled by $C_{3,LR}$= $\{\bar 1,\bar 2,\bar s,1,2,s\}$ and $C_{4,RR}$= $\{\bar 3,\bar 4,\bar5,\bar s,3,4,5,s\}$. 
Carrying out the internal spinor integral eq \eqref{eq:exchangespint}
\begin{align}
 \operatorname{Disc}_{k_{12}^2}[\psi_5]
 =\int\frac{\dd^9 C_{RR}}{\operatorname{vol}GL(1)}
 \delta^{10}(C_{5,RR}^{12|345}\cdot\Lambda_5) ~F(C_{RR}),
 \label{eq:RR-glued-integral}
\end{align}
where,
\begin{equation}
 C_{5,RR}^{12|345}=
 \begin{pmatrix}
 1&0&c_{1s}c_{3\bar s}&c_{1s}c_{4\bar s}&c_{1s}c_{5\bar s}&0&c_{12}&0&0&0\\
 0&1&c_{2s}c_{3\bar s}&c_{2s}c_{4\bar s}&c_{2s}c_{5\bar s}&-c_{12}&0&0&0&0\\
 0&0&0&-c_{34}&-c_{35}&-c_{1s}c_{3\bar s}&-c_{2s}c_{3\bar s}&1&0&0\\
 0&0&c_{34}&0&-c_{45}&-c_{1s}c_{4\bar s}&-c_{2s}c_{4\bar s}&0&1&0\\
 0&0&c_{35}&c_{45}&0&-c_{1s}c_{5\bar s}&-c_{2s}c_{5\bar s}&0&0&1
 \end{pmatrix}.
\end{equation}
Consequently, the natural
ambient chart for the right--right gluing is
\begin{equation}
 C_{5,RR}=
 \begin{pmatrix}
1&0&c_{13}&c_{14}&c_{15}&0&c_{12}&0&0&0\\
 0&1&c_{23}&c_{24}&c_{25}&-c_{12}&0&0&0&0\\
 0&0&0&-c_{34}&-c_{35}&-c_{13}&-c_{23}&1&0&0\\
 0&0&c_{34}&0&-c_{45}&-c_{14}&-c_{24}&0&1&0\\
 0&0&c_{35}&c_{45}&0&-c_{15}&-c_{25}&0&0&1
 \end{pmatrix}.
 \label{eq:ambient-RR-chart}
\end{equation}

To embed the sewn cell into this ambient chart, insert in
Eq.~\eqref{eq:RR-glued-integral}
\begin{align}\label{cstocijRR}
 1={}&\int\dd c_{13}\,\dd c_{14}\,\dd c_{15}\, \dd c_{23}\,\dd c_{24}\,\dd c_{25} \delta(c_{13}-c_{1s}c_{3\bar s})
 \delta(c_{14}-c_{1s}c_{4\bar s})
 \delta(c_{15}-c_{1s}c_{5\bar s})\notag\\
 &\quad\times
 \delta(c_{23}-c_{2s}c_{3\bar s})
 \delta(c_{24}-c_{2s}c_{4\bar s})
 \delta(c_{25}-c_{2s}c_{5\bar s}).
\end{align}
On the patch \(c_{3\bar s}\neq0\), fix the sewing \(GL(1)\) by
\(c_{3\bar s}=1\). After performing the auxiliary c integrals, the uplifted delta-supported integral is
\begin{equation}\label{eq:upliftedCRRintegral}
 {
 \operatorname{Disc}_{k_{12}^2}[\psi_5]
 =\int\dd^{10}c\,
 \delta(G_1^{(12)})\delta(G_2^{(12)})
 \delta^{10}(C_{5,RR}\cdot\Lambda_5)\,F(C_{5,RR}),}
\end{equation}
where,
\begin{equation}
 G_1^{(12)}=c_{13}c_{24}-c_{14}c_{23},
 \qquad
 G_2^{(12)}=c_{13}c_{25}-c_{15}c_{23}.
\end{equation}
We choose some normal coordinates around
this support:
\begin{equation}\label{eq:cijtonormal12|345}
 \begin{gathered}
 c_{12}=q,\quad c_{13}=x,\quad c_{14}=a,\quad c_{15}=b,
 \quad c_{23}=t,\\
 c_{24}=\frac{at}{x}+\nu_{12},\qquad
 c_{25}=\frac{bt}{x}+\mu_{12},\qquad
 c_{34}=\sigma,\quad c_{35}=\tau,\quad c_{45}=v.
 \end{gathered}
\end{equation}
Then
\begin{equation}
 C_{5,LR}=
 \begin{pmatrix}
 1&0&x&a&b&0&q&0&0&0\\
 0&1&t&at/x+\nu_{12}&bt/x+\mu_{12}&-q&0&0&0&0\\
 0&0&0&-\sigma&-\tau&-x&-t&1&0&0\\
 0&0&\sigma&0&-v&-a&-at/x-\nu_{12}&0&1&0\\
 0&0&\tau&v&0&-b&-bt/x-\mu_{12}&0&0&1
 \end{pmatrix}
\end{equation}
and 
\begin{equation}
 F_1^{(12)}=x\nu_{12},\qquad F_2^{(12)}=x\mu_{12}.
\end{equation} 
So, eq \eqref{eq:upliftedCRRintegral} becomes,
\begin{align}\label{eq:upliftintegralinnormalcoorRR}
 \boxed{Disc_{k_{12}^2}[\psi_5]=
 \int{\dd q\,\dd x\cdots\dd\sigma\,\dd\tau\,\dd v}~
 \delta(\nu_{12})\delta(\mu_{12})
 \delta^{10}(C_{5,RR}\cdot\Lambda_5)~J_{norm} F(C_{RR}),}
\end{align}
where $J_{norm}$ = $\frac{1}{x^2}$ is the Jacobian resulting from going to normal coordinates.
Thus, the $(12|345)$ right--right sewn cell is precisely the codimension-two locus \(F_1^{(12)}=F_2^{(12)}=0\) in the common ambient chart.

\paragraph{$\textbf{(123}|\textbf{45)}$ cut:}
Similarly, one more cut that will be useful to us is the $(123|45)$ cut in order to test the uplifted correlator. The lower-point matrices with column labels       
$C_{4,LR}^{123s}
 =\{\bar1,\bar2,\bar3,\bar s,1,2,3,s\},~
 C_{3,RR}^{45s}
 =\{\bar4,\bar5,\bar s,4,5,s\},$ are
\begin{equation}
 C_{4,LR}^{123s} =
 \begin{pmatrix}
 0&-c_{12}&-c_{13}&-c_{1\bar s}&1&0&0&0\\
 c_{12}&0&-c_{23}&-c_{2\bar s}&0&1&0&0\\
 c_{13}&c_{23}&0&-c_{3\bar s}&0&0&1&0\\
 c_{1\bar s}&c_{2\bar s}&c_{3\bar s}&0&0&0&0&1
 \end{pmatrix},
 \qquad
 C_{3,RR}^{45s}
 =\begin{pmatrix}
 1&0&0&0&c_{45}&c_{4s}\\
 0&1&0&-c_{45}&0&c_{5s}\\
 0&0&1&-c_{4s}&-c_{5s}&0
 \end{pmatrix}.
 \label{eq:lower-point-matrices for 45 cut}
\end{equation}
Keeping the fixed global column order $(\bar1,\bar2,\bar3,\bar4,\bar5,1,2,3,4,5)$, the glued matrix can be written as
\begin{equation}
 C_{5,RR}^{123|45} =
 \begin{pmatrix}
 0&-c_{12}&-c_{13}&0&0&1&0&0&-c_{4s}c_{1\bar s}&-c_{5s}c_{1\bar s}\\
 c_{12}&0&-c_{23}&0&0&0&1&0&-c_{4s}c_{2\bar s}&-c_{5s}c_{2\bar s}\\
 c_{13}&c_{23}&0&0&0&0&0&1&-c_{4s}c_{3\bar s}&-c_{5s}c_{3\bar s}\\
c_{4s}c_{1\bar s}&c_{4s}c_{2\bar s}&c_{4s}c_{3\bar s}&1&0&0&0&0&0&c_{45}\\
c_{5s}c_{1\bar s}&c_{5s}c_{2\bar s}&c_{5s}c_{3\bar s}&0&1&0&0&0&-c_{45}&0
 \end{pmatrix}.
 \label{eq:global-glued-matrix123|45}
\end{equation}
It obeys the orthogonality condition
\(C_{5,RR}^{123|45}Q_5(C_{5,RR}^{123|45})^T=0\). The embedding into the ambient five-point chart is implemented by inserting an identity,
\begin{align}
1=&\int\prod_{i=1}^{3}dc_{i4}\,dc_{i5}\,
 \delta(c_{i4}-c_{4s}c_{i\bar s})
 \delta(c_{i5}-c_{5s}c_{i\bar s}).
 \label{eq:embedding-identity}
\end{align}
After using the $GL(1,\mathbb R)$ gauge fixing $c_{1\bar s}=1$, doing the integration of $c_{i\bar s}, c_{4s} and c_{5s}$, one gets a Jacobian of x/a. The support of two minors at the support of factorization,
\begin{equation}
 G_1^{(123)}
 =c_{24}c_{35}-c_{25}c_{34}=0,
 \qquad
 G_2^{(123)}
 =c_{15}c_{24}-c_{14}c_{25}=0.
 \label{eq:123|45 common-chart-constraints}
\end{equation}
We now introduce normal coordinates around this support:
\begin{equation}
 \begin{gathered}
 c_{12}=q, c_{13}=z, c_{14}=a,
 c_{23}=y, c_{24}=x, c_{34}=g, c_{45}=j,
 c_{25}=\tau, \\ c_{15}=\frac{\tau}{x} a + \nu_{45},
 c_{35}=\frac{\tau}{x} g+\mu_{45}.
 \end{gathered}
 \label{eq:normal-coordinates}
\end{equation}
The support minors then reduce to
\begin{equation}
 G_1^{(123)}=x~\mu_{123},
 \qquad
 G_2^{(123)}=x~\nu_{123}.
 \label{eq:normal-support}
\end{equation}
So, the Grassmannian integral becomes,
\begin{align}\label{eq:upliftintegralinnormalcoor123|45}
 \boxed{Disc_{k_{123}^2}[\psi_5]=
 \int{d q\,d x\cdots d j\,d\tau d_{\nu_{123}}d_{\mu_{123}}}~
\delta(\nu_{123})\delta(\mu_{123})\delta^{10}(C_{5,RR}^{123|45}\cdot\Lambda_5)~J_{\text{norm}} F(C_{5,RR}^{123|45}),}
\end{align}
where $J_{\text{norm}}$ = $\frac{1}{x a}$ is the Jacobian, resulting from going to normal coordinates.
\subsection{Right-Left gluing, 5 point}\label{app:right-leftgluing5point}

\paragraph{$\textbf{(12}|\textbf{345)}$ cut:} In the \(12|345\) channel, the lower-point matrices are
\begin{equation}
  C_{3}^{12s}=
  \begin{pmatrix}
  1&0&0&0&-c_{12}&-c_{1s}\\
  0&1&0&c_{12}&0&-c_{2s}\\
  0&0&1&c_{1s}&c_{2s}&0
  \end{pmatrix}  \text{and}~  C_{4}^{^{345s}}=
  \begin{pmatrix}
  1&0&0&-c_{3\bar s}&0&-c_{34}&-c_{35}&0\\
  0&1&0&-c_{4\bar s}&c_{34}&0&-c_{45}&0\\
  0&0&1&-c_{5\bar s}&c_{35}&c_{45}&0&0\\
  0&0&0&0&c_{3\bar s}&c_{4\bar s}&c_{5\bar s}&1
  \end{pmatrix},
\end{equation}
where the columns are labeled by $C_{3,RR}$= $\{\bar 1,\bar 2,\bar s,1,2,s\}$ and $C_{4,RR}$= $\{\bar 3,\bar 4,\bar5,\bar s,3,4,5,s\}$.
Multiplying the two lower-point delta-functions and carrying out the
internal spinor integral eq \eqref{eq:exchangespint} gives
\begin{align}\label{Gluedintegral}
  Disc_{k_{12}^2}[\psi_5]= \int \frac{d^9C_{LR}}{GL(1,\mathbb R)} \delta^{10}(C_{5,RL}^{12|345}\cdot\Lambda_5) F(C_{LR}),
\end{align}
where, 
\begin{equation}
  C_{5,LR}^{12|345}=
  \begin{pmatrix}
  1&0&0&0&0&0&-c_{12}&-c_{1s}c_{3\bar s}&-c_{1s}c_{4\bar s}&-c_{1s}c_{5\bar s}\\
  0&1&0&0&0&c_{12}&0&-c_{2s}c_{3\bar s}&-c_{2s}c_{4\bar s}&-c_{2s}c_{5\bar s}\\
  0&0&1&0&0&c_{1s}c_{3\bar s}&c_{2s}c_{3\bar s}&0&-c_{34}&-c_{35}\\
  0&0&0&1&0&c_{1s}c_{4\bar s}&c_{2s}c_{4\bar s}&c_{34}&0&-c_{45}\\
  0&0&0&0&1&c_{1s}c_{5\bar s}&c_{2s}c_{5\bar s}&c_{35}&c_{45}&0
  \end{pmatrix},
\end{equation}
which also satisfy the orthogonality condition.

Now we need to embed this matrix into the ambient five-point chart, by inserting the identity in the \eqref{Gluedintegral},
\begin{align}\label{cstocijRL}
  1 =&\int \dd c_{13}\dd c_{14}\dd c_{15}\dd c_{23}\dd c_{24}\dd c_{25}\,
  \delta(c_{13}-c_{1s}c_{3\bar s})
  \delta(c_{14}-c_{1s}c_{4\bar s})
  \delta(c_{15}-c_{1s}c_{5\bar s})        \notag \\
  &\hspace{1.0cm}\times
  \delta(c_{23}-c_{2s}c_{3\bar s})
  \delta(c_{24}-c_{2s}c_{4\bar s})
  \delta(c_{25}-c_{2s}c_{5\bar s}).
\end{align}
In the patch \(c_{3\bar s}\neq0\), the remaining sewing \(GL(1,\mathbb R)\)
is fixed by \(c_{3\bar s}=1\).
After doing the auxiliary integrations, one obtains
\begin{align}\label{eq:upliftedCLRintegral}
  { Disc_{k_{12}^2}[\psi_5]=\int d^{10}c\,
  \delta(c_{13}c_{24}-c_{14}c_{23})\,
  \delta(c_{13}c_{25}-c_{15}c_{23})\,
  \delta^{10}(C_{5}\cdot\Lambda_5) F(C_{LR}), }
\end{align}
where $C_5= \{\mathds{1}_{5\times 5}, c_{5\times5} \}$ with $c_{5\times 5}=c_{ij}=-c_{ji}$.
Thus, the $(12|345)$ sewn cell is supported on
\begin{align}
  F_1^{(12)}=c_{13}c_{24}-c_{14}c_{23}=0,
  \qquad
  F_2^{(12)}=c_{13}c_{25}-c_{15}c_{23}=0.
\end{align}

We choose to go to different coordinates around this support:
\begin{align}\label{cijtonormalRL}
  c_{12}=q,
  \quad c_{13}=x,
  \quad c_{14}=a,
  \quad c_{15}&=b,
  \quad c_{23}=t,
  \quad c_{34}=\sigma,
  \quad c_{35}=\tau,
  \quad c_{45}=v \notag \\
  c_{24}&= a \frac{t}{x} +\nu_{12}, \qquad c_{25}= b \frac{t}{x}+\mu_{12}.
\end{align}
Then
\begin{equation*}
  C_{5,LR}^{12|345} 
  =\begin{pmatrix}
  1&0&0&0&0&0&q&x&a&b\\
  0&1&0&0&0&-q&0&t&a\frac{t}{x}+\nu_{12}&b\frac{t}{x}+\mu_{12}\\
  0&0&1&0&0&-x&-t&0&\sigma&\tau\\
  0&0&0&1&0&-a&-a\frac{t}{x}-\nu_{12}&-\sigma&0&v\\
  0&0&0&0&1&-b&-b\frac{t}{x}-\mu_{12}&-\tau&-v&0
  \end{pmatrix},
\end{equation*}
and also, support functions become $F_1^{(12)}=x\nu_{12}, 
  F_2^{(12)}=x\mu_{12}$. So, eq\eqref{eq:upliftedCLRintegral} becomes
\begin{align}\label{eq:upliftintegralinnormalcoorLR}
  \boxed{Disc_{k_{12}^2}[\psi_5]= \int  {dq~ dx\cdots \dd t\,\dd\nu\,\dd\mu}\,
  \delta(\nu_{12})\delta(\mu_{12}) \delta^{10}(C_5\cdot\Lambda_5) ~J F(C_{LR}),}
\end{align}
where J = $\frac{1}{x^2}$ is the Jacobian resulting from transitioning into normal coordinates.
\subsection{Left-Right gluing, 6 point}\label{app:left-rightgluing6point}

\paragraph{$\textbf{(12}|\textbf{3456)}$ cut:}

The lower point Grassmannian correlators in the left-right gluing are,
\begin{equation}\label{eq:app-lowerpointOGr}
 C_{3}^{(12s)}=\begin{pmatrix}
 0&-c_{12}&-c_{1s}&1&0&0\\
 c_{12}&0&-c_{2s}&0&1&0\\
 c_{1s}&c_{2s}&0&0&0&1
 \end{pmatrix},\quad C_{5}^{(3456s)}=\left(\mathbb I_5\,\middle|\,
 \begin{array}{ccccc}
 0&-c_{34}&-c_{35}&-c_{36}&-c_{3\bar s}\\
 c_{34}&0&-c_{45}&-c_{46}&-c_{4\bar s}\\
 c_{35}&c_{45}&0&-c_{56}&-c_{5\bar s}\\
 c_{36}&c_{46}&c_{56}&0&-c_{6\bar s}\\
 c_{3\bar s}&c_{4\bar s}&c_{5\bar s}&c_{6\bar s}&0
 \end{array}\right).
\end{equation}
After performing the exchange spinor integral eq \eqref{eq:exchangespint}, the sewn matrix is
\begin{equation}
C_{6}^{12|3456}=\left(\begin{array}{cccccccccccc}
 0&-c_{12}&0&0&0&0&1&0&-c_{1s}c_{3\bar s}&-c_{1s}c_{4\bar s}&-c_{1s}c_{5\bar s}&-c_{1s}c_{6\bar s}\\
 c_{12}&0&0&0&0&0&0&1&-c_{2s}c_{3\bar s}&-c_{2s}c_{4\bar s}&-c_{2s}c_{5\bar s}&-c_{2s}c_{6\bar s}\\
 c_{1s}c_{3\bar s}&c_{2s}c_{3\bar s}&1&0&0&0&0&0&0&-c_{34}&-c_{35}&-c_{36}\\
 c_{1s}c_{4\bar s}&c_{2s}c_{4\bar s}&0&1&0&0&0&0&c_{34}&0&-c_{45}&-c_{46}\\
 c_{1s}c_{5\bar s}&c_{2s}c_{5\bar s}&0&0&1&0&0&0&c_{35}&c_{45}&0&-c_{56}\\
 c_{1s}c_{6\bar s}&c_{2s}c_{6\bar s}&0&0&0&1&0&0&c_{36}&c_{46}&c_{56}&0
 \end{array}\right).
\end{equation}
Similarly, introducing the identity,
\begin{align}\label{eq:app-identity12|3456}
 1=&\int \prod_{a=3}^{6} dc_{1a} dc_{2a}\delta(c_{1a}-c_{1s}c_{a\bar s})
 \delta(c_{2a}-c_{2s}c_{a\bar s}),
\end{align}
 and gauge fixing $c_{3\bar s}=1$ and uplifting into a general gauged fixed Grassmannian gives, 
\begin{align}\label{eq:Upliftedcuttingrule12|3456}
    Disc_{k_{12}^2}[\psi_6]= \int d^{15}c ~\delta(c_{24} c_{13}-c_{23}c_{14})\delta(c_{25} c_{13}-c_{23}c_{15})\delta(c_{13} c_{26}-c_{23}c_{16}) \delta(C_{6}\cdot\Lambda_6)F(C_{6}),
\end{align}
\begin{equation}
\text{where,}~~~ C_6=\left(\begin{array}{cccccccccccc}
 0&-c_{12}&0&0&0&0&1&0&-c_{13}&-c_{14}&-c_{15}&-c_{16}\\
 c_{12}&0&0&0&0&0&0&1&-c_{23}&-c_{24}&-c_{25}&-c_{26}\\
 c_{13}&c_{23}&1&0&0&0&0&0&0&-c_{34}&-c_{35}&-c_{36}\\
 c_{14}&c_{24}&0&1&0&0&0&0&c_{34}&0&-c_{45}&-c_{46}\\
 c_{15}&c_{25}&0&0&1&0&0&0&c_{35}&c_{45}&0&-c_{56}\\
c_{16}&c_{26}&0&0&0&1&0&0&c_{36}&c_{46}&c_{56}&0
 \end{array}\right).
\end{equation} 
In the normal coordinates,
\begin{equation}
 \label{eq:app-12|3456-normal}
 c_{13}=x,\ c_{14}=a,\ c_{15}=b,\ c_{16}=d,\ c_{23}=t,c_{24}=\frac{ta}{x}+\nu_1,c_{25}=\frac{tb}{x}+\nu_2,
 c_{26}=\frac{td}{x}+\nu_3,
\end{equation}
the eq \eqref{eq:Upliftedcuttingrule12|3456} becomes,
\begin{align}\label{eq:upliftintegralinnormalcoor123|45}
  \boxed{Disc_{k_{12}^2}[\psi_6]= \int  {dx~ da~ db\cdots d t\,d\nu_1\,d\nu_2d\nu_3}\,
\delta(\nu_{1})\delta(\nu_{2})\delta(\nu_{3}) \delta^{10}(C_5^{123|45}\cdot\Lambda_6) ~J_{\text{norm}} F(C_{6}),}
\end{align}
where $J_{\text{norm}}$ = $\frac{1}{x^3}$ is the Jacobian resulting from transitioning into normal coordinates.

\paragraph{$\boldsymbol{(123|456)}$ cut:}
The lower-point Grassmannian matrices, with column orders
$(\bar1,\bar2,\bar3,\bar s\mid1,2,3,s)$ and
$(\bar4,\bar5,\bar6,\bar s\mid4,5,6,s)$, are
\begin{align}
C_{4}^{(123s)}
=
\left(
\begin{array}{cccccccc}
1&0&0&0&0&-\ell_{12}&-\ell_{13}&-\ell_{1s}\\
0&1&0&0&\ell_{12}&0&-\ell_{23}&-\ell_{2s}\\
0&0&1&0&\ell_{13}&\ell_{23}&0&-\ell_{3s}\\
0&0&0&1&\ell_{1s}&\ell_{2s}&\ell_{3s}&0
\end{array}
\right),
\qquad
C_{4}^{(456s)}
=
\left(
\begin{array}{cccccccc}
0&-r_{45}&-r_{46}&-r_{4\bar s}&1&0&0&0\\
r_{45}&0&-r_{56}&-r_{5\bar s}&0&1&0&0\\
r_{46}&r_{56}&0&-r_{6\bar s}&0&0&1&0\\
r_{4\bar s}&r_{5\bar s}&r_{6\bar s}&0&0&0&0&1
\end{array}
\right).
\end{align}
Performing the exchange-spinor integral gives the sewed matrix,
\begin{align}
C_{6,\mathrm{sew}}^{123|456}
=
\left(
\begin{array}{cccccccccccc}
0&-\ell_{12}&-\ell_{13}&0&0&0
 &1&0&0&\ell_{1s}r_{4\bar s}&\ell_{1s}r_{5\bar s}&\ell_{1s}r_{6\bar s}\\
\ell_{12}&0&-\ell_{23}&0&0&0
 &0&1&0&\ell_{2s}r_{4\bar s}&\ell_{2s}r_{5\bar s}&\ell_{2s}r_{6\bar s}\\
\ell_{13}&\ell_{23}&0&0&0&0
 &0&0&1&\ell_{3s}r_{4\bar s}&\ell_{3s}r_{5\bar s}&\ell_{3s}r_{6\bar s}\\
-\ell_{1s}r_{4\bar s}&-\ell_{2s}r_{4\bar s}&-\ell_{3s}r_{4\bar s}&1&0&0
 &0&0&0&0&-r_{45}&-r_{46}\\
-\ell_{1s}r_{5\bar s}&-\ell_{2s}r_{5\bar s}&-\ell_{3s}r_{5\bar s}&0&1&0
 &0&0&0&r_{45}&0&-r_{56}\\
-\ell_{1s}r_{6\bar s}&-\ell_{2s}r_{6\bar s}&-\ell_{3s}r_{6\bar s}&0&0&1
 &0&0&0&r_{46}&r_{56}&0
\end{array}
\right).
\end{align}
We uplift the above matrix to a general gauged matrix, by inserting the identity
\begin{align}
1=
\int\prod_{i=1}^{3}\prod_{a=4}^{6}dc_{ia}\,
\delta\!\left(c_{ia}-\ell_{is}r_{a\bar s}\right).   
\end{align}
Choose the $GL(1,\mathbb R)$ gauge $r_{4\bar s}=1$. 
Then $\ell_{1s}=c_{14},
~\ell_{2s}=c_{24},
~\ell_{3s}=c_{34},
~r_{5\bar s}={c_{15}}/{c_{14}},
~r_{6\bar s}={c_{16}}/{c_{14}}.$
After performing the auxiliary c-variables integrals, the cutting rule is
\begin{align}\label{eq:123|456cutintegralglued}
\operatorname{Disc}_{k_{123}^{2}}[\psi_6] = \int d^{15}c\;c_{14}^{\,2}
\prod_{\alpha=1}^{4}\delta\!\left(G_{\alpha}^{123}\right)
\delta^{12}\!\left(C_{6}^{123|456}\cdot\Lambda_6\right)
F\!\left(C_{6}^{123|456}\right),
\end{align}
with the four independent factorization constraints are,
\begin{align}
G_{1}^{(123)}=c_{14}c_{25}-c_{15}c_{24},~
G_{2}^{(123)}=c_{14}c_{26}-c_{16}c_{24},\\
G_{3}^{(123)}=c_{14}c_{35}-c_{15}c_{34},~
G_{4}^{(123)}=c_{14}c_{36}-c_{16}c_{34}.
\end{align}
Here the general gauged fixed matrix is
\begin{align}
C_{6}^{123|456}
=
\left(
\begin{array}{cccccccccccc}
0&-c_{12}&-c_{13}&0&0&0&1&0&0&c_{14}&c_{15}&c_{16}\\
c_{12}&0&-c_{23}&0&0&0&0&1&0&c_{24}&c_{25}&c_{26}\\
c_{13}&c_{23}&0&0&0&0&0&0&1&c_{34}&c_{35}&c_{36}\\
-c_{14}&-c_{24}&-c_{34}&1&0&0&0&0&0&0&-c_{45}&-c_{46}\\
-c_{15}&-c_{25}&-c_{35}&0&1&0&0&0&0&c_{45}&0&-c_{56}\\
-c_{16}&-c_{26}&-c_{36}&0&0&1&0&0&0&c_{46}&c_{56}&0
\end{array}
\right).
\end{align}
A convenient system of normal coordinates is
\begin{align}
\begin{gathered}
c_{14}=x, c_{15}=a, c_{16}=b,
c_{24}=t, c_{34}=u,
c_{25}=\frac{ta}{x}+\nu_1,
c_{26}=\frac{tb}{x}+\nu_2,\\
c_{35}=\frac{ua}{x}+\nu_3,
c_{36}=\frac{ub}{x}+\nu_4.
\end{gathered}
\end{align}
Consequently,
$ G_{1}^{(123)}=x\nu_1,\qquad
G_{2}^{(123)}=x\nu_2,\qquad
G_{3}^{(123)}=x\nu_3,\qquad
G_{4}^{(123)}=x\nu_4 $.
Finally, the eq \eqref{eq:123|456cutintegralglued} becomes,
\begin{align}\label{eq:upliftintegralinnormalcoor123|456}
  \boxed{Disc_{k_{123}^2}[\psi_6]= \int  {dx~da\cdots d t\,d\nu_1\,d\nu_2d\nu_3}\,
\delta(\nu_{1})\delta(\nu_{2})\delta(\nu_{3}) \delta^{10}(C_5^{123|45}\cdot\Lambda_6) ~J_{\text{norm}} F(C_{6}),}
\end{align}
where $J_{\text{norm}}$ = $\frac{1}{x^3}$ is the Jacobian resulting from transitioning into normal coordinates.

Since the uplifted measure \eqref{eq:123|456cutintegralglued} contains $c_{14}^{2}=x^{2}$, the constraints are given by,
\[
c_{14}^{2}\prod_{\alpha=1}^{4}\delta(G_{\alpha}^{123})
=
\frac{1}{x^{2}}
\prod_{\alpha=1}^{4}\delta(\nu_\alpha)= J_{\text{norm}} \prod_{\alpha=1}^{4}\delta(\nu_\alpha),
\]
where, $J_{\text{norm}}=\frac{1}{x^{2}}.$

\paragraph{$\boldsymbol{(1234|56)}$ cut:}

The lower-point matrices, with column orders
$(\bar1,\bar2,\bar3,\bar4,\bar s\mid1,2,3,4,s)$ and
$(\bar5,\bar6,\bar s\mid5,6,s)$, are
\[
C_{5}^{(1234s)}
=
\left(
\begin{array}{cccccccccc}
1&0&0&0&0&0&-\ell_{12}&-\ell_{13}&-\ell_{14}&-\ell_{1s}\\
0&1&0&0&0&\ell_{12}&0&-\ell_{23}&-\ell_{24}&-\ell_{2s}\\
0&0&1&0&0&\ell_{13}&\ell_{23}&0&-\ell_{34}&-\ell_{3s}\\
0&0&0&1&0&\ell_{14}&\ell_{24}&\ell_{34}&0&-\ell_{4s}\\
0&0&0&0&1&\ell_{1s}&\ell_{2s}&\ell_{3s}&\ell_{4s}&0
\end{array}
\right),
\quad
C_{3}^{(56s)}
=
\left(
\begin{array}{cccccc}
0&-r_{56}&-r_{5\bar s}&1&0&0\\
r_{56}&0&-r_{6\bar s}&0&1&0\\
r_{5\bar s}&r_{6\bar s}&0&0&0&1
\end{array}
\right).
\]
After integrating out the exchange spinors, the sewn matrix is
\[
C_{6,\mathrm{sew}}^{1234|56}
=
\left(
\begin{array}{cccccccccccc}
0&-\ell_{12}&-\ell_{13}&-\ell_{14}&0&0
 &1&0&0&0&\ell_{1s}r_{5\bar s}&\ell_{1s}r_{6\bar s}\\
\ell_{12}&0&-\ell_{23}&-\ell_{24}&0&0
 &0&1&0&0&\ell_{2s}r_{5\bar s}&\ell_{2s}r_{6\bar s}\\
\ell_{13}&\ell_{23}&0&-\ell_{34}&0&0
 &0&0&1&0&\ell_{3s}r_{5\bar s}&\ell_{3s}r_{6\bar s}\\
\ell_{14}&\ell_{24}&\ell_{34}&0&0&0
 &0&0&0&1&\ell_{4s}r_{5\bar s}&\ell_{4s}r_{6\bar s}\\
-\ell_{1s}r_{5\bar s}&-\ell_{2s}r_{5\bar s}&-\ell_{3s}r_{5\bar s}
 &-\ell_{4s}r_{5\bar s}&1&0&0&0&0&0&0&-r_{56}\\
-\ell_{1s}r_{6\bar s}&-\ell_{2s}r_{6\bar s}&-\ell_{3s}r_{6\bar s}
 &-\ell_{4s}r_{6\bar s}&0&1&0&0&0&0&r_{56}&0
\end{array}
\right).
\]
Introduce the ambient variables by inserting
\[
1=
\int\prod_{i=1}^{4}\prod_{a=5}^{6}dc_{ia}\,
\delta\!\left(c_{ia}-\ell_{is}r_{a\bar s}\right),
\]
and choose
\[
r_{5\bar s}=1.
\]
It follows that
\[
\ell_{1s}=c_{15},\qquad
\ell_{2s}=c_{25},\qquad
\ell_{3s}=c_{35},\qquad
\ell_{4s}=c_{45},\qquad
r_{6\bar s}=\frac{c_{16}}{c_{15}}.
\]
The three independent factorization constraints are
\[
G_{1}^{1234}=c_{15}c_{26}-c_{16}c_{25},\qquad
G_{2}^{1234}=c_{15}c_{36}-c_{16}c_{35},\qquad
G_{3}^{1234}=c_{15}c_{46}-c_{16}c_{45}.
\]
The uplifted cutting rule is therefore
\[
\operatorname{Disc}_{k_{1234}^{2}}[\psi_6]
=
\int d^{15}c\;c_{15}^{\,2}
\prod_{\alpha=1}^{3}\delta\!\left(G_{\alpha}^{1234}\right)
\delta^{12}\!\left(C_{6}^{1234|56}\cdot\Lambda_6\right)
F\!\left(C_{6}^{1234|56}\right),
\]
where
\[
C_{6}^{1234|56}
=
\left(
\begin{array}{cccccccccccc}
0&-c_{12}&-c_{13}&-c_{14}&0&0&1&0&0&0&c_{15}&c_{16}\\
c_{12}&0&-c_{23}&-c_{24}&0&0&0&1&0&0&c_{25}&c_{26}\\
c_{13}&c_{23}&0&-c_{34}&0&0&0&0&1&0&c_{35}&c_{36}\\
c_{14}&c_{24}&c_{34}&0&0&0&0&0&0&1&c_{45}&c_{46}\\
-c_{15}&-c_{25}&-c_{35}&-c_{45}&1&0&0&0&0&0&0&-c_{56}\\
-c_{16}&-c_{26}&-c_{36}&-c_{46}&0&1&0&0&0&0&c_{56}&0
\end{array}
\right).
\]

Take the normal coordinates
\[
\begin{gathered}
c_{15}=x,\qquad c_{16}=a,\qquad
c_{25}=t,\qquad c_{35}=u,\qquad c_{45}=v,\\
c_{26}=\frac{ta}{x}+\nu_1,\qquad
c_{36}=\frac{ua}{x}+\nu_2,\qquad
c_{46}=\frac{va}{x}+\nu_3 .
\end{gathered}
\]
Then
\[
G_{1}^{1234}=x\nu_1,\qquad
G_{2}^{1234}=x\nu_2,\qquad
G_{3}^{1234}=x\nu_3.
\]
Using the prefactor $c_{15}^{2}=x^{2}$, the constraints in normal coordinates are given by,
\[
c_{15}^{2}\prod_{\alpha=1}^{3}\delta(G_{\alpha}^{1234})
=
\frac{1}{x}\prod_{\alpha=1}^{3}\delta(\nu_\alpha).
\]
Therefore,
\[
\boxed{J_{\text{norm}}=\frac{1}{x}.}
\]

\section{Grothendieck residues and the global residue theorem}\label{app:Grothendieck}

In multi-dimensional complex variables, poles lie on complex hypersurfaces.
A local residue can be associated with an isolated intersection
of these hypersurfaces \cite{Griffiths:1978,ArkaniHamed2009,RietkerkLarsen2017}.
Let us take the case of two complex variables. Consider the meromorphic function,
\begin{equation}
 \omega_2=
 \frac{g(z_1,z_2)}
 {f_1(z_1,z_2)f_2(z_1,z_2)},
 \qquad
 f_1(z^\star)=f_2(z^\star)=0,
\end{equation}
where $g,f_1,f_2$ are holomorphic near the isolated common zero,
$z^\star=\{z_1^\star,z_2^\star\}$.
The Grothendieck residue about z$^*$ is defined by,
\begin{equation}
 \operatorname{Res}_{\{z_1,z_2\}=\{z_1^*,z_2^*\}}(\omega_2) =\frac{1}{(2\pi i)^2}\oint_{\Gamma}\,dz_1\wedge dz_2\frac{g(z_1,z_2)}
 {f_1(z_1,z_2)f_2(z_1,z_2)}, \qquad \Gamma: |f_1|=\epsilon_1,\quad |f_2|=\epsilon_2,
\label{eq:grothendieck-definition}
\end{equation}
where $\{\epsilon_1, \epsilon_2\} \xrightarrow{} 0^+ $ and the contour is the local component surrounding $z^\star$, oriented by $d\arg f_1\wedge d\arg f_2$.

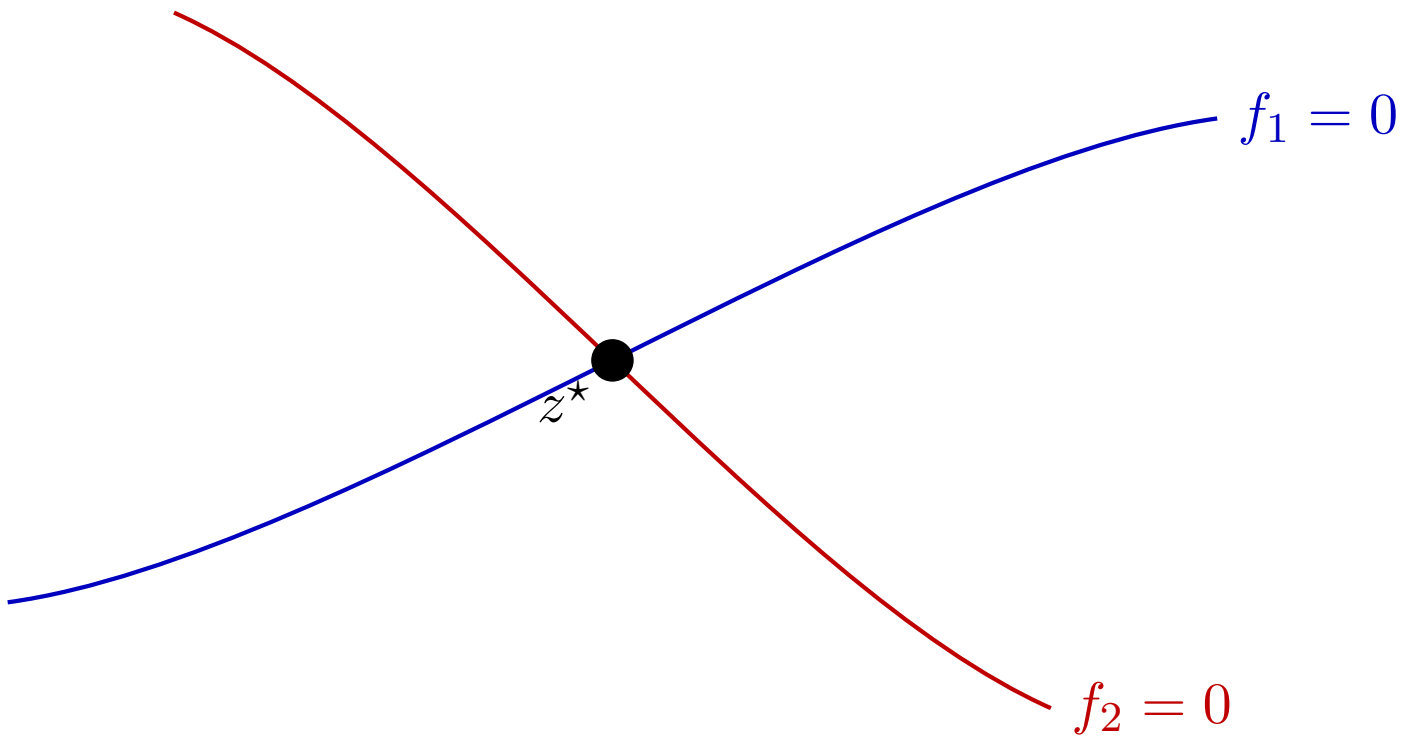
\begin{figure}[ht]
 \centering
 \begin{tikzpicture}[scale=2]
  \draw[blue!75!black,thick]
   (-2,-0.8) .. controls (-0.9,-0.65) and (0.9,0.65)
   .. (2,0.8);
  \draw[red!75!black,thick]
   (-1.45,1.15) .. controls (-0.55,0.75) and (0.55,-0.75)
   .. (1.45,-1.15);
  \fill (0,0) circle (2pt);
  \node[below left] at (0,0) {$z^\star$};
  \node[blue!75!black,right] at (2,0.8) {$f_1=0$};
  \node[red!75!black,right] at (1.45,-1.15) {$f_2=0$};
 \end{tikzpicture}
 \caption{Schematic real slice of two complex hypersurfaces
 meeting at an isolated point.}
 \label{fig:residue-intersection}
\end{figure}

Let the two surfaces intersects non-trivially and is nondegenerate i.e.,
\begin{equation}
 J(z^\star)=
 \left.
 \text{Det}\bigg[\frac{\partial(f_1,f_2)}{\partial(z_1,z_2)}\bigg]
 \right|_{z=z^\star}\neq0.
\end{equation}
So, we can do a change of variable by defining, $u=f_1(z)$ and $v=f_2(z)$ as local coordinates.
With the Jacobian, the measure becomes,
\begin{equation}
 du\wedge dv=J(z_1, z_2)\,dz_1\wedge dz_2.
\end{equation}
With this change of variable, we can treat it as complex integral over two independent complex planes. So, the residue becomes
\begin{equation}
 \operatorname{Res}_{z=z^\star}(\omega)
 =\frac{1}{(2\pi i)^2}\oint_{u=0,v=0}\frac{g\big(z(u,v)\big)}{J\big(z(u,v)\big)}
 \frac{du\wedge dv}{u~v}=\frac{g(z_1^\star,z_2^\star)}{J(z_1^\star,z_2^\star)}.
 \label{eq:grothendieckres2z}
\end{equation}
Thus the determinant in the denominator is the Jacobian of
the change from $(z_1,z_2)$ to $(f_1,f_2)$. The ordered pair $(f_1,f_2)$ is part of the residue definition: the intersection point alone does not specify the contour. 

Similarly, Grothendieck residue defined for multi variable meromorphic function $\omega_n=g(z_1,z_2, \cdots z_n)/\big( f_1(z)f_2(z)\cdots f_n(z)\big)$ about a intersection point $\Gamma: |f_1|=\epsilon_1, \cdots, |f_n|=\epsilon_n$, is given by, 
\begin{align}\label{eq:grothendieckresnz}
    \boxed{\text{Res}_{z=z^*}\big( \omega_n \big) = \frac{1}{(2\pi i)^n} \oint_\Gamma dz_1 dz_2 \cdots dz_n\frac{g(z_1,z_2,\cdots,z_n)}{f_1(z)f_2(z)\cdots f_n(z)} = \frac{g(z^*_1,z^*_2,\cdots z^*_n)}{J(z_1^*, \cdots, z_n^*)},}
\end{align}
where 
\begin{align}
    J(z_1^*, \cdots, z_n^*)= \det\bigg[\frac{\partial(f_1,f_2,\cdots,f_n)}{\partial(z_1,z_2,\cdots,z_n)}\bigg]\bigg|_{z_i=z_i^*}.
\end{align}

\paragraph{Global residue theorem.}
Let $X$ be the complex manifold $\mathbb C^n$ of complex dimension $n$, compactified to $\mathbb{CP}^n$ so that the points at infinity are included~\cite[Ch.~5]{Griffiths:1978}. Let $\omega_n$ be a meromorphic n-form whose divisors are $D_1, D_2, \cdots, D_n$, where the divisors have only finitely many
intersection points including the boundary \footnote{$p_{\infty}$ represents the set of all intersections points at infinity.}, 
    \begin{align}
D_1\cap\cdots\cap D_n = \{p_1,\ldots ,p_N, p_\infty\}.
    \end{align}
Then, the global residue theorem states that,
   \begin{align}
       \boxed{
\sum_{\alpha=1}^{N}
\operatorname*{Res}_{p_\alpha}\omega_n + \text{Res}_{p_{\infty}}~\omega_n 
=0.
}
   \end{align}
The set of residues entering this sum depends on how the denominator factors are grouped into the $n$ divisors~\cite{Sogaard:2015dba}, so the grouping must be stated whenever the theorem is used.
   
\section{5-point and 6-point scalar to Momentum-space}
\label{sec:scalar-momentum-space-direct-tau-integral}
We do here the conversion of scalar Grassmannian correlators to momentum space by doing sequentially each $\tau$ contour integrals.
\paragraph{5 point:} We evaluate the 5 point Grassmannian integral \eqref{eq:5pointscalartauint},
\begin{equation}
 \psi_5^{(12)}(\Lambda) = \delta^3(\sum_{i=1}^5 \mathbf{p}_i) \oint_{\Gamma}
 {\dd\tau_1\,\dd\tau_2\,\dd\tau_3}\,
 \frac{\langle\bar4\bar5\rangle}
 {D_{12}(c(\tau))}.
\end{equation}
The entries of c($\tau$) are those in eq \eqref{eq:taupararightbr}. Consequently,
$D_{12}(c(\tau))$ is a polynomial in the three remaining integration
variables. Note that the integral can also be evaluated as an ordered,
iterated residue for each parameter enclosing only one of the simple poles, such that it doesn't introduce branch cuts in the next plane in $\tau$ variables.

We choose to perform the $\tau_1$ integral first at fixed $\tau_2$ and $\tau_3$. We write $D_{12}$ in terms of $\tau$ and identify the poles,
\begin{align}
D_{12}(c(\tau))= (\bar1\bar2123)(\bar1\bar212\bar3)&= (-c_{15}c_{24}+c_{14}c_{25}) (c_{15}c_{23}c_{34}-c_{13}c_{25}c_{34}-c_{14}c_{23}c_{35}+c_{13}c_{24}c_{35})
 \notag \\ &=P_1(\tau_1;\tau_2,\tau_3)
  P_2(\tau_1;\tau_2,\tau_3),
\end{align}
where, $P_1=a_1(\tau_2,\tau_3)\tau_1+a_0(\tau_2,\tau_3)$, $P_2=b_2(\tau_2,\tau_3)\tau_1^2+b_1(\tau_2,\tau_3)\tau_1+b_0(\tau_2,\tau_3)$. Below we sketch our strategy very briefly. 

We enclose the simple zero of the linear
factor, $\tau_1^*=-\frac{a_0}{a_1}$, 
\begin{equation}
 \underset{\tau_1=\tau_1^*}{\Res}
 \frac{1}{P_1P_2}
 =
 \frac{1}{a_1P_2(\tau_1^*;\tau_2,\tau_3)}=\frac{1}{Q_2(\tau_2;\tau_3)}.
\end{equation}
In order to do the $\tau_2$ integral, the remaining denominator is organized as a quadratic polynomial in ($\tau_2$),
\begin{equation}
 Q_2(\tau_2;\tau_3) =a_2(\tau_3)\tau_2^2+a_3(\tau_3)\tau_2+a_4(\tau_3).
\end{equation}
Its two roots are
\begin{equation}
 \tau_{2,\pm}^*
 =\frac{-a_3(\tau_3)\pm\sqrt{a_3^2-4a_2 a_4}}{2a_2(\tau_3)},
\end{equation}
note that the discriminant $a_3^2-4a_2a_4$ doesn't depend on the parameter $\tau_3$.
We enclose one of the poles out of it, 
\begin{equation}
 \underset{\tau_2=\tau_{2,+}^*}{\Res}
 \frac{1}{Q_2(\tau_2;\tau_3)}
 =
 \frac{1}{Q_3(\tau_3)}.
\end{equation}
Substituting this root leaves a final
quadratic polynomial
\begin{equation}
Q_3(\tau_3)=b_3\tau_3^2+b_4\tau_3+b_5,
\end{equation}
and hence
\begin{equation}
 \tau_{3,\pm}^*
 =\frac{-b_4\pm\sqrt{b_4^2-4 b_3b_5}}{2b_3},
\end{equation}
choosing one of these poles will finally give the correlator in momentum space.
So the complete ordered residue is thus obtained by evaluating residue at every regular
factor $
\tau_1^*,\tau_2^*,\tau_3^*$,
\begin{align}
 \psi_5^{(12)}(\Lambda)= -\Res_{\tau_3=\tau_3^*}\Res_{\tau_2=\tau_2^*}\Res_{\tau_1=\tau_1^*}
\frac{\langle\bar4\bar5\rangle}{D_{12}(c(\tau))}=- \frac{1}{4 p_{12} p_{45}},
\end{align}
where $p_{ij}=|\mathbf{p_i}+\mathbf{p_j}|$.

Similarly, after doing the $c_{ij}$ integrals, eq \eqref{eq:scalar5poinuplift} gives 
   \begin{align}
    \boxed{\psi_5^{OOOOO}= -\frac{1}{4}\bigg(\frac{1}{p_{12}p_{45}}+\frac{1}{p_{23}p_{51}}+\frac{1}{p_{34}p_{12}}+\frac{1}{p_{45}p_{23}}+\frac{1}{p_{51}p_{34}}\bigg) \delta^{3}(\sum_{i=1}^{5} \vec{p}_{i})}.
   \end{align}

\paragraph{6-point:} Here we perform the $\tau$ integrals for the 6-point snowflake diagram \eqref{eq:snowflake2OGr} and similarly can be performed for the caterpillars diagrams. The Grassmannian integral in the $\tau$ variables using eq \eqref{eq:taupara6} is given by,
    \begin{align}
        \int dC~ \delta(C_6\cdot\Lambda) A_{6,\phi}^{(12)-(34)-(56)}(C_6)= J_{6,R} \delta^3(\sum_{i=1}^6 \mathbf p_i)\oint \tau_{12}\tau_{13}\tau_{14}\tau_{23}\tau_{24}\tau_{34} A_{6,\phi}^{(12)-(34)-(56)}(\tau_{ij}).
    \end{align}
Since, the expressions of the $\tau$ integrals are very large, we sketch the pole enclosure procedure. The idea is the same as we followed for the 5 point, we will only enclose one of the simple poles, such that it doesn't produce branch cuts in the subsequent $\tau$ planes. 

We start with the enclosing the poles in the order, $\tau_{13}\xrightarrow{}\tau_{14}\xrightarrow{}\tau_{34}\xrightarrow{}\tau_{24}\xrightarrow{}\tau_{12}\xrightarrow{}\tau_{23},$
   \begin{align}
&\tau_{13}
  &&\text{-- enclose one of the two linear poles in $\tau_{13}$},
  \notag\\
&\tau_{14}
  &&\text{-- enclose one of the four linear poles in $\tau_{14}$},
  \notag\\
&\tau_{34}
  &&\text{-- enclose one of the four linear poles in $\tau_{34}$},
  \notag\\
&\tau_{24}
  &&\text{-- enclose one of the four square-root poles after
  simplification}\footnotemark,
  \notag\\
&\tau_{12}
  &&\text{-- enclose one of the square-root poles after simplification},
  \notag\\
&\tau_{23}
  &&\text{-- enclose one of the square-root poles after simplification}.
  \notag
\end{align}
\footnotetext{At first, after performing three $\tau$ integrals, the
remaining expressions appear to contain square-root poles, suggesting
the presence of unavoidable branch cuts. However, using spinor-helicity
identities, the expressions under the square roots can be simplified to
perfect squares. Enclosing the resulting poles therefore does not
introduce branch cuts in the subsequent $\tau$-plane.}

After following the above steps, the correlator in momentum space gives, 
\begin{align}
    \psi_6^{(12)-(34)-(56)} = \frac{-1}{8 p_{12}p_{34}p_{56}}.
\end{align}
Similarly, the full scalar 6 point correlator after doing the $\tau$ parameter integrals of the Grassmannian correlator of Caterpillar A-type \eqref{eq:A-type6Ogr}, B-type \eqref{eq:B-type6Ogr} and snowflakes \eqref{eq:snowflake1OGr}, \eqref{eq:snowflake2OGr}, gives- 
\begin{align}
    \psi_6^{OOOOOO} = &-\frac{1}{8}\bigg(\frac{1}{p_{12} p_{56} p_{123}}+\frac{1}{p_{16} p_{45}p_{126}}+\frac{1}{p_{34} p_{56}p_{156}}+\frac{1}{p_{23} p_{45}p_{456}}+\frac{1}{p_{12} p_{34}p_{126}}+\frac{1}{p_{16} p_{23}p_{156}}  \bigg) \notag \\
    &-\frac{1}{8}\bigg(\frac{1}{p_{12} p_{45} p_{126}}+\frac{1}{p_{16} p_{34}p_{156}}+\frac{1}{p_{23} p_{56}p_{123}}+\frac{1}{p_{12} p_{45}p_{123}}+\frac{1}{p_{16} p_{34}p_{126}}+\frac{1}{p_{23} p_{56}p_{156}}  \bigg) \notag \\
    &-\frac{1}{8}\bigg(\frac{1}{p_{12} p_{34}p_{56}}+\frac{1}{p_{23} p_{45}p_{16}}\bigg).
\end{align}

So, the $\tau$ integrals can also be done by doing the each integral sequentially. This path is cumbersome and lengthy in comparison to Grothendieck residue about the intersection of the intersection of the divisors as hypersurfaces in complex plane.


\section{Casimir action}\label{app:Caismir}
Following \cite{Arundine:2026myr}, we derive the higher-point quadratic Casimir equation by first constructing it in the dual-twistor space in 3-d and then translating the result to the right-branch Grassmannian chart.
We consider only the exchange channel
\[
(12\,\big|\,3\cdots n).
\]
The conformal generator is given as a differential representation of the $Conf(2,1)=Sp(4,\mathbb{R})$ and its quadratic Casimir are,
\[
J_{12,AB}=J_{1,AB}+J_{2,AB},
\qquad
\mathcal C_{12}
=\frac14 J_{12,AB}J_{12}^{AB},
\]
where,
\begin{align}
J_{i,AB}=-W_{i,(A}\frac{\partial}{\partial W_i^{B)}}.
\end{align}
We use the right-branch Grassmannian chart
$C_n=(\mathbb I_n\mid c),
c_{ij}=-c_{ji},
\partial_{ij}\equiv{\partial}/{\partial c_{ij}}.$
The Schwinger representation of the cosmological correlators is given by,
\begin{align}
F(W_i\!\cdot W_j)
=
\int d^{n(n-1)/2}c\;
 F_n(c)\,
\exp\!\left[
-\frac{i}{2}
\sum_{i,j=1}^{n}c_{ij}W_i\!\cdot W_j
\right].
\end{align}
After acting on the exponential and integrating by parts, the
\(12\)-channel Casimir becomes
The quadratic Casimir acting on the \(n\)-point Grassmannian function is
\begin{align}\label{eq:C12-general-n}
\mathcal C_{12}^{(n)}[F_n]
={}&
\left[
4-2\left(\ell_1^2+\ell_2^2\right)
\right]\mathcal F_n
+n\,c_{12}\partial_{12} F_n
+c_{12}\partial_{12}
\left[
\mathcal E_{12}^{(n)} F_n
\right]-
\sum_{a=3}^{n}
c_{1a}c_{2a}\,
\partial_{1a}\partial_{2a} F_n \notag \\
&+
\sum_{3\leq a<b\leq n}
\Big[
\left(c_{1a}c_{2b}-c_{2a}c_{1b}\right)
\partial_{12}\partial_{ab}
-c_{1b}c_{2a}\,
\partial_{1a}\partial_{2b}
-c_{1a}c_{2b}\,
\partial_{1b}\partial_{2a}
\Big] F_n,
\end{align}
where,
$\large{\mathcal E_{12}^{(n)}
\equiv
c_{12}\partial_{12}
+
\sum_{a=3}^{n}
\left(
c_{1a}\partial_{1a}
+
c_{2a}\partial_{2a}
\right).}$
\paragraph{Five points:}
For 5 point correlator with 12-exchange should obey
\begin{align}
\left(
\mathcal C_{12}^{(5)}
-\lambda_{\Delta_s,J_s}
\right)
F_{5,12}^{\mathrm{exch}}
=
 F_{5}^{\mathrm{contact}},
\end{align}
where
\[
\lambda_{\Delta_s,J_s}= \Delta_s(\Delta_s-3)+J_s(J_s+1),
\] and $F_5^{contact}$ is the contact term for the scalar 5 point in the Grassmannian. $\Delta_s, J_s$ is the scaling dimension and spin of the exchange operator.
For scalar exchange, set \(J_s=0\), which implies the Casimir action as,
\begin{align}\label{eq:5pointcaismir}
[\mathcal C_{12}^{(5)}
-\Delta_s(\Delta_s-3)]
 F_{5,12}^{\mathrm{exch}}
= F_{5}^{\mathrm{contact}}.
\end{align}
\paragraph{Six points}
Similarly, for the scalar 6 point with scalar exchange ($J_s=0$), the action of Casimir is given by,
\begin{align}\label{eq:6pointcaismir}
\big(\mathcal C_{12}^{(6)}
-\Delta_s(\Delta_s-3)\big)
\mathcal F_{6,12}^{\mathrm{exch}}
=\mathcal F_{6}^{\mathrm{contact}}.
\end{align}

\section{6 point scalar Factorization checks}\label{app:6pointfactorcheck}
The figure \eqref{fig:scalar-six-point-caterpillarA} should be represented by the two lower point correlators at the $12|3456$ cut, $\langle OOO\rangle$ and $\langle OOOOO\rangle$ which are given by eq \eqref{eq:adjacentGL1Rblocks},
\begin{equation}
  F_{3,\text{scalar}}^{(12s)}=1, \qquad F_{5,\text{scalar}}^{(3456s)} =
  \frac{1}{
  (\bar s\,\bar3\,s\,3\,4)
  (\bar s\,\bar3\,s\,3\,\bar4)}.
  \label{eq:lower-five-scalar-123456}
\end{equation}
At the cut using the left-right gluing, the factorized correlators are written using the lower point Grassmannians eq \eqref{eq:app-lowerpointOGr} and then write in terms of the 6-point Grassmannian variables using the identity \eqref{eq:app-identity12|3456} and then writing it in terms of normal coordinates eq \eqref{eq:app-12|3456-normal}, which gives
\begin{align}
  F_{6,\text{scalar}}^{(12)-3-4-(56)}\bigg|_{\nu_1=0,\nu_2=0,\nu_3=0}&=J\,F_{3}(1,2,s)\,
  F_{5}^{(s3)-4-(56)}(3,4,5,6,s)\notag\\&= J \frac{1}{(\bar s\bar3 s34)(\bar s\bar3 s3\bar 4)}\\&= \frac{1}{x^3}\frac{-x^2}{(b c_{36}-c_{35}d)(a c_{36} c_{45}+b c_{34}c_{46}-a c_{35}c_{46}-c_{34}c_{45}d)}.
  \label{eq:six-scalar-required-factorization}
\end{align}
\begin{align}
\text{We make an ansatz that the uplifted 6 point correlator for this diagram is}  \frac{1}{(\bar 1\bar212\bar 34)(\bar 1\bar212\bar33)(\bar 1\bar2123\bar4)}. \notag
\end{align}
One can guess this ansatz in a similar way to that of the 5 point and come up with a GL(1,R) invariant block as a product of 3 minors, which goes to zero at the $12|3456$ cut, by writing that block using the normal coordinates,
\begin{align}
  (\bar1\,\bar2\,1\,2\,\bar3\,3)&=-b c_{36}\nu_1+c_{35}d \nu_1+a c_{36}\nu_2-c_{34} d \nu_2+bc_{34}\nu_3-ac_{35}\nu_3\notag, \notag\\
  (\bar1\,\bar2\,1\,2\,\bar3\,4)&=-b c_{46}\nu_1+c_{45}d\nu_1+ac_{46}\nu_2-a c_{45}\nu_3, \notag\\
  (\bar1\,\bar2\,1\,2\,3\,\bar4)&=x (c_{36}\nu_2-c_{35}\nu_3).
  \label{eq:six-scalar-three-minors}
\end{align}
We can check the validity of the ansatz, by taking the residue in the $\nu_1-\nu_2-\nu_3$ plane, sequentially,
\begin{align}
      Res&_{\nu_1=\frac{a c_{36}\nu_2-c_{34}d\nu_2+b c_{34}\nu_3-ac_{35}\nu_3}{b c_{36}-c_{35}d}, \nu_2=\frac{b\nu_3}{d},\nu_3=0} \frac{1}{(\bar 1\bar212\bar34)(\bar 1\bar212\bar33)(\bar 1\bar2123\bar4)}\notag \\ 
      &= \frac{1}{x^3}\frac{-x^2}{(b c_{36}-c_{35}d)(a c_{36} c_{45}+b c_{34}c_{46}-a c_{35}c_{46}-c_{34}c_{45}d)},
  \end{align}
which matches with the factorized answer as given above.
\section{Factorization checks for the gluon correlator and Helicity flipping}\label{app:helicity flippingandfactorization}

   The gluon correlator (-+-++) obtained by performing helicity flipping on the gluon correlator (-+-+-) eq \eqref{eq:5-gluongrassflatextended}, which is given by, 
   \begin{align}\label{eq:gluon5pointmpmpp}
       F_{5,g}^{-+-++} = \frac{(1\bar23\bar4\bar5)^2}{20} \sum_{i=1}^{5} \frac{1}{D_{i,i+1}}\left( \frac{3}{W_{i+1,i+3}}+\frac{2~W_{i,i+4}}{W_{i,i+3}\,W_{i+1,i+4}}\right).    
   \end{align}
We perform the cut $12|345$, for the above correlator by using the right-left gluing procedure Appendix \ref{app:right-leftgluing5point}. At the cut the lower point correlators are given by,
    \begin{align}
        F_5(1^-,2^+,3^-,4^+,5^+)|_{12|345}= F_3(1^-,2^+,s^h) F_4(s^{-h},3^-,4^+,5^-).  
    \end{align}
Please note that we choose a particular ordering of the 4 point gluon input, $F_4(s,3,4,5)$ rather than $F_4(3,4,5,s)$. This is due to the fact that the gluon 4 point correlator is not having cyclicity property in the left branch, where as in the right branch, cyclicity do hold. So, in the right-left gluing, we choose the gluon correlator to be glued with the ordering (s,3,4,5) in the left branch.
The lower-point correlators are given by,
\begin{equation}
 F_{3,g}(1^-,2^+,s^{\pm}) =\frac{(H_3^{\pm})^2}
 {(1\,\bar1\,2)(\bar2\,s\,\bar s)}, \quad
 F_{4,g}( s^{\pm},3^-,4^+,5^+)
 =\frac{(H_4^{\pm})^2}
 {(S+T+U)(S+T-U)}\bigg(\frac{1}{S}+\frac{1}{T}\bigg).
 \label{eq:appF-rl-lower-inputs}
\end{equation}
In this ordering the four-point minors are
\begin{equation}
 S=(s\,\bar3\,\bar s\,3),\qquad
 T=(s\,\bar5\,\bar s\,5),\qquad
 U=(s\,\bar4\,\bar s\,4).
\end{equation}

\paragraph{Expected factorized expression:}
The expected factorized expression for the 5 point correlator at the $12|345$ cut, using the normal coordinates \eqref{cijtonormalRL} and the lower point correlators expression given above, is given as,
\begin{align}\label{eq:expectedlowerpointmpmpp}
    F_{5,g}^{-+-++}|_{12|345} &= J \big( F_{3,g}(1^-,2^+,s^{+}) F_{4,g}(s^-,3^-,4^+,5^+) + F_{3,g}(1^-,2^+,s^{-}) F_{4,g}(s^+,3^-,4^+,5^+) \big) \notag \\
    &= \frac{x^4}{4 a qt \tau (b\sigma-a\tau)(b\sigma-a\tau+vx)} +\frac{x^4}{4 a qt \tau (vx-a\tau)(b\sigma-a\tau+vx)},
\end{align}
where the first and second term represents S and T channel term respectively.
\paragraph{Residues of the five-point expression.}
We take the residue of the 5 point expression about the $\mu=0, \nu=0$, by using the Grothendieck residue \eqref{eq:grothendieckres2z}. Only two of the poles, goes to zero at the factorization locus, i.e.
\begin{equation}
 \begin{aligned}
 D_{12}&=\Phi^{(12)}_1\Phi^{(12)}_2,
 &(\Phi^{(12)}_1,\Phi^{(12)}_2)
   &=\{-x(\sigma\mu-\tau\nu),\,a\mu-b\nu\},\\
 D_{34}&=\Phi^{(34)}_1\Phi^{(34)}_2,
 &(\Phi^{(34)}_1,\Phi^{(34)}_2)
   &=\{-(vx-a\tau)\mu-b\tau\nu,\,x\nu\}.
 \end{aligned}
 \label{eq:appF-rl-pole-minors}
\end{equation}
So, the factorized expression for the gluon correlator eq \eqref{eq:gluon5pointmpmpp} is given by taking the Grothendieck residue \eqref{eq:grothendieckres2z} as,
\begin{align}
    F_{5,g}^{-+-++}\big|_{12|345}&= \frac{F_{5,g}^{-+-++} \phi_1^{(12)} \phi_2^{(12)}}{\text{Det}\big[ \frac{\partial(\phi_1^{(12)},\partial(\phi_2^{(12)})}{\partial(\mu,~\nu)}\big]}\Bigg|_{\mu=0,\nu=0}+\frac{F_{5,g}^{-+-++} \phi_1^{(34)} \phi_2^{(34)}}{Det\big[ \frac{\partial(\phi_1^{(34)},\partial(\phi_2^{(34)})}{\partial(\mu,~\nu)}\big]}\Bigg|_{\mu=0,\nu=0}, \notag \\
    &= \frac{x^4}{4 a qt \tau (b\sigma-a\tau)(b\sigma-a\tau+vx)} +\frac{x^4}{4 a qt \tau (vx-a\tau)(b\sigma-a\tau+vx)},
\end{align}
which matches with the expected product of lower point correlators \eqref{eq:expectedlowerpointmpmpp}. Similarly, it can be shown to be cut consistent with other cuts, along with different helicity combination of the five point gluon expression.

\section{Flat space limit in Grassmannian for the gluon 5 point}\label{app:gluonflatcheck}
Here we follow the procedure of the Appendix C in \cite{Arundine:2026cg}, to take the flat space limit directly in Grassmannian, which would take us from $\mathbb R^{2,1}$ Orthogonal Grassmannian to $\mathbb R^{3,1}$ Grassmannian. The idea is to choose the gauge for the Grassmannian as,
   \begin{align}\label{app:flatspacegaugematrix}
      C=\begin{pmatrix}
         -c_{ij} &0_{k\times(n-k)}&\mathbf1_{k\times k}&-c_{iJ} \\
         -c_{Ij} &\mathbf1_{(n-k)\times(n-k)}&0_{(n-k)\times k}&-c_{IJ},
      \end{pmatrix}    
   \end{align}
where k represents the legs with -ve helicity and remaining (n-k) legs represent +ve helicity. The matrix columns $1,2,\cdots, k, \overline{k+1}, \overline{k+2},\cdots, \bar n$ is set to identity. The subscripts $i,j \in$ {-ve helicity legs} and $I,J \in$ {+ve helicity legs}.   

Following \cite{Arundine:2026cg} one can identify 4d flat space amplitude starting from \eqref{eq:general-cosmological-grassmannian} to be given by 
  \begin{align}\label{app:flatspacegrassmannint}
      M_n(\Lambda,\tilde \Lambda)= \int dc_{iJ} ~\delta(\tilde\lambda_i-c_{iJ}\tilde\lambda_J \delta(\tilde\lambda_I+c_{jI}\tilde\lambda_j) \mathcal{M}(c_{iJ},\langle ij\rangle,[IJ]),
  \end{align}
with 
\begin{align}\label{app:flatspcaelimitgrassint}
      \mathcal M_n(c_{iJ},\langle ij\rangle,[IJ])= \text{lim}_{L\xrightarrow{}\infty} \int_\Gamma dc_{ij} dc_{IJ}~~ F_n(c_{iJ},c_{ij},c_{IJ}) e^{\frac{i}{2}c_{ij}L\langle i j\rangle-\frac{i}{2}c_{IJ}L[i j]}
   \end{align}
where $L$ is the radius of (A)dS. Taking $L$ to $\infty$ isolates  leading singularity of $F_n(c_{iJ},c_{ij},c_{IJ})$ which produces the flat space amplitude as follows  
 \begin{align}\label{app:flatspcaelimitgrass}
        \mathcal M_n(c_{iJ},\langle ij\rangle,[IJ]) = \text{lim}_{c_{ij},c_{IJ}\xrightarrow{}0}\prod_{i<j, I<J} \langle ij\rangle^{n_{ij}}[ij]^{n_{IJ}} c_{ij}^{1+n_{ij}}c_{IJ}^{1+n_{IJ}} F_n(c_{iJ},c_{ij},c_{IJ}),
    \end{align}
where $n_{ij}, n_{IJ}$ are the positive parameters, depends on the choice of the correlator.
\textit{Gluon 5 point correlator:} 

To extract the flat-space limit of the five-gluon correlator
\eqref{eq:5-gluongrassflatextended} for the helicity configuration
$(-+-+-)$, we use the helicity-adapted gauge
\eqref{app:flatspacegaugematrix},
\begin{align}
\label{app:flatspacegaugematrixgluon}
C=
\left(\begin{array}{ccccc|ccccc}
0      & 0 & -c_{13} & 0 & -c_{15} & 1 & -c_{12} & 0 & -c_{14} & 0 \\
c_{13} & 0 & 0 & 0 & -c_{35} & 0 & c_{23} & 1 & -c_{34} & 0 \\
c_{15} & 0 & c_{35} & 0 & 0 & 0 & c_{25} & 0 & c_{45} & 1 \\\hline
c_{12} & 1 & -c_{23} & 0 & -c_{25} & 0 & 0 & 0 & -c_{24} & 0 \\
c_{14} & 0 & c_{34} & 1 & -c_{45} & 0 & c_{24} & 0 & 0 & 0
\end{array}\right).
\end{align}
In this gauge, the flat-space locus is $c_{13}=c_{15}=c_{35}=c_{24}=0,$ near which the correlator has the leading behavior,
\begin{equation}
 F_{5,\text{gluon}}^{-+-+-}
\sim
\frac{\mathcal M_{5,gluon}^{-+-+-}}
{c_{13}c_{15}c_{35}c_{24}}.
\end{equation}
The flat-space amplitude is therefore obtained from
\eqref{app:flatspcaelimitgrassint} by taking the Grothendieck
residue at this codimension-four locus, which extracts the
coefficient $\mathcal M_{5,gluon}^{-+-+-}$ of the leading singularity. So, the integral \eqref{app:flatspcaelimitgrassint} is given by, 
   \begin{align}\label{app:flatspacegrassintsteps}
      & =\oint_\Gamma dc_{ij}dc_{IJ} \sum_{\{\alpha\beta\} \in cyclic} \bigg(\frac{H_5^2(1+\chi_{\alpha\beta}(c_{ij},c_{IJ}))}{\phi_{1}^{(\alpha\beta)}(c_{ij},c_{IJ})\phi_{2}^{(\alpha\beta)}(c_{ij},c_{IJ}) \mathbb E_{\alpha\beta}^-(c_{ij},c_{IJ}) \mathbb A_{\alpha\beta}^+(c_{ij},c_{IJ})}\bigg)  e^{\frac{i}{2}c_{ij}L\langle i j\rangle-\frac{i}{2}c_{IJ}L[i j]}, \notag \\ 
     &= \oint_\Gamma dc_{ij}dc_{IJ} \sum_{\{\alpha\beta\} \in cyclic} \bigg(\frac{H_5^2(1+\chi_{\alpha\beta}(c_{ij},c_{IJ}))}{\phi_{1}^{(\alpha\beta)}(c_{ij},c_{IJ})\Sigma_1^{(\alpha\beta)}\Sigma_2^{(\alpha\beta)}\Sigma_3^{(\alpha\beta)}\Sigma_4^{(\alpha\beta)}  }\bigg)  e^{\frac{i}{2}c_{ij}L\langle i j\rangle-\frac{i}{2}c_{IJ}L[i j]}, \notag \\ 
     &= (-1)^4 \sum_{\{\alpha\beta\} \in cyclic} \bigg(\frac{H_5^2(1+\chi_{\alpha\beta}(c_{ij},c_{IJ}))}{\phi_{1}^{(\alpha\beta)}(c_{ij},c_{IJ})\text{Det}\big[\frac{\partial(\Sigma_1^{(\alpha\beta)},\Sigma_2^{(\alpha\beta)},\Sigma_3^{(\alpha\beta)},\Sigma_4^{(\alpha\beta)})}{\partial(c_{13},c_{35},c_{15},c_{24})}\big]  }\bigg)  e^{\frac{i}{2}c_{ij}L\langle i j\rangle-\frac{i}{2}c_{IJ}L[i j]}\bigg|_{\{c_{13},c_{35},c_{15},c_{24}\}\xrightarrow{}0},
   \end{align}
where, $\Sigma_1, \Sigma_2= c_{24}, \Sigma_3$ and $\Sigma_4$ are the hypersurfaces from $\phi_2$, $\mathbb A^+$ (both $\Sigma_2$ and $\Sigma_3$) and $\mathbb E^-$ respectively in the Grassmannian. Evaluating the above result  \eqref{app:flatspacegrassintsteps} gives,
    \begin{align}
        \mathcal M_{n}^{-+-+-}(c_{iJ})&= \frac{1}{4 c_{14}c_{23}c_{25}c_{34}(c_{14}c_{25}-c_{12}c_{45})} \notag  \\
        &= \frac{(135)^4}{4 (123)(234)(345)(451)(512)},
    \end{align}
where (ijk) are the minors of the flat space Grassmannian $C_{5,\text{flat}}$ in eq \eqref{app:flatspacegaugematrixgluon},
   \begin{align}
      C_{5,\text{flat}} = \begin{pmatrix}
                        1 & -c_{12} & 0 & -c_{14} & 0 \\
0 & c_{23} & 1 & -c_{34} & 0 \\
0 & c_{25} & 0 & c_{45} & 1
                 \end{pmatrix}.
   \end{align}
One can find out doing the remaining $c_{iJ}$ integral \eqref{app:flatspacegrassmannint} in flat space using \cite{Arkani-Hamed:2009ljj}, to find the correct flat space limit, 
     \begin{align}
         \frac{1}{4}\frac{[\bar2\bar4]^4}{[\bar1\bar2][\bar2\bar3][\bar3\bar4][\bar4\bar5][\bar5\bar1]}.
     \end{align}

\bibliographystyle{JHEP}

\bibliography{biblio}

\end{document}